\documentclass{SCIS_arxiv}

\usepackage{array}
\usepackage{textcomp}
\usepackage{stfloats}
\usepackage{verbatim}
\usepackage{rotating}
\usepackage{needspace}
\usepackage{setspace}
\allowdisplaybreaks[4] 
\usepackage{xcolor}
\usepackage{threeparttable}
\theoremstyle{definition}

\usepackage{makecell}
\usepackage{arydshln}

\newcommand{\cmark}{{\color{green}\ding{51}}}
\newcommand{\xmark}{{\color{red}\ding{55}}}
\newcommand{\unk}{{\color{blue}$\blacktriangle$}}
\newcolumntype{Y}{>{\raggedright\arraybackslash}X}

\DeclareCaptionFont{preprintsubfigfont}{\picsize\Times}
\begin{document}
\ArticleType{REVIEW}
\Year{2027}
\Month{January}
\Vol{70}
\No{1}
\DOI{}
\ArtNo{}
\ReceiveDate{}
\ReviseDate{}
\AcceptDate{}
\OnlineDate{}
\AuthorMark{}
\AuthorCitation{}

\title{6G TURING Wireless Networks: A Digital-Twin-Enabled Trinity of Communication, Perception, and Jamming for Low-Altitude Economy}{6G TURING Wireless Networks: A Digital-Twin-Enabled Trinity of Communication, Perception, and Jamming for Low-Altitude Economy}

\author[1,7,12]{Zhuoran LI}{}
\author[1,6,8,9,10,11]{Zhen GAO}{{gaozhen16@bit.edu.cn}}
\author[1]{Chun HU}{}
\author[1]{Xiao LIANG}{}
\author[2]{Zhongliang ZHAO}{}
\author[3]{\protect\\Yu SU}{}
\author[4]{Xiaomei WU}{}
\author[5]{Sheng CHEN}{}
\author[1,7]{Dezhi ZHENG}{}
\author[1,6]{Jun ZHANG}{}

\address[1]{Beijing Institute of Technology, Beijing 100081, China}
\address[2]{Beihang University, Beijing 100191, China}
\address[3]{China Mobile Chengdu Institute of Research and Development, Chengdu 610000, China}
\address[4]{China Tower Corporation Limited, No.9 Dongran North Street, Haidian District, Beijing 100089, China}
\address[5]{School of Electronics and Computer Science, University of Southampton, Southampton SO17 1BJ, U.K.}
\address[6]{The State Key Laboratory of CNS/ATM, Beijing 100081, China}
\address[7]{State Key Laboratory of Environment Characteristics and Effects for Near-space, Beijing 100081, China}
\address[8]{Advanced Technology Research
Institute, BIT, Jinan 250307, China}
\address[9]{Yangtze Delta Region
Academy, BIT, Jiaxing 314019, China}
\address[10]{\hspace*{0.4em}Zhengzhou Research Institute,
BIT, Zhengzhou 450000, China}
\address[11]{\hspace*{0.4em}Chongqing Innovation
Center, BIT, Chongqing 401100, China}
\address[12]{\hspace*{0.4em}MIIT Key Laboratory of Complex-Field Intelligent
Sensing, Beijing 100081, China}

\abstract{With the rapid development of the low-altitude economy, base stations (BSs) are expected to evolve from single-function communication nodes into multi-functional infrastructure that can simultaneously support legitimate uncrewed aerial vehicle (UAV) communications, perceive aerial targets, and suppress unauthorized UAVs. 
	This paper presents the paradigm of Trinity of commUnication, peRceptIon, aNd jamminG (TURING) for low-altitude wireless networks, and positions it against existing integrated sensing and communication (ISAC) and joint communication and jamming (JCJ) frameworks. 
	We first review representative TURING-related studies together with publicly available datasets and platforms, showing that current progress remains fragmented across partial functional integration, limited multi-band compatibility, and insufficient realistic data support. 
	{We then introduce a differentiable/neural ray-tracing (DRT/NeRT)-enabled wireless digital twin: a computational representation of the radio environment that is updated from measurements and used to predict channels and echoes. Inverse DRT/NeRT infers scene and UAV states, while forward DRT/NeRT supports communication and countermeasure design.}
	On this basis, we discuss key challenges from both system-level and digital-twin perspectives. 
	A wideband-antenna-enabled case study with a simplified model of {a} small TURING system further reveals the coupling among the three functions.
	Finally, we identify future research directions across the system, DRT/NeRT-specific, and supporting-infrastructure levels.
	This review aims to provide a unified reference for developing practical, secure, and intelligent TURING systems in next-generation low-altitude wireless networks.
	Simulation codes are provided to reproduce the results in this paper: \href{https://github.com/LiZhuoRan0/2027-\%53\%43\%49\%53-TURING}{GitHub}.}


\PreprintNote{Preprint --- Author's manuscript.}

\maketitle

\section{Introduction} 

As communication frequencies climb and antenna arrays grow denser, traditional base stations (BSs), historically designed solely for communication, are expected to evolve into multi-functional infrastructure networks for the low-altitude economy (LAE) ~\cite{ref_CJE,ref_LXH}. These networks must support diverse legitimate uncrewed aerial vehicle (UAV) applications, such as logistics, inspection, and surveillance, while also ensuring the safety of sensitive regions.
{\color{black}{At the same time, this creates a practical tension in low-altitude airspace. The same infrastructure that supports legitimate UAV operations must also detect and suppress illegal, malicious, or unauthorized UAVs. Traditional sixth-generation (6G) integrated sensing and communication (ISAC) frameworks unify communication and perception, but do not by themselves provide a countermeasure function~\cite{ref_LZR_JSTSP}. Existing anti-drone systems often emphasize jamming or spoofing and may be deployed as dedicated devices~\cite{ref_AESM_CounterUAV}. This motivates studying how communication, perception, and authorized countermeasures can be coordinated at a cellular BS.}}
To address these diverse requirements, BSs can be broadly viewed as evolving through three stages of capability, namely ISAC BSs, joint communication and jamming (JCJ) BSs~\cite{ref_LZR_IoTJ}, and ultimately Trinity of commUnication, peRceptIon, aNd jamminG (TURING) BSs.

\subsection{Integrated Sensing and Communication} 

ISAC is a critical feature anticipated in 6G networks, aiming to unify wireless infrastructure for efficient communication and precise sensing.
{ISAC can enhance spectral and energy efficiency while reducing hardware and signaling costs.}
The key advantage of ISAC lies in the synergy between communication and sensing.
Communication supports more accurate sensing, while sensing improves communication reliability and effectiveness, leading to optimized system performance through shared resources and coordinated operations~\cite{ref_WC}. {A recent ISAC survey examines these shared-resource designs~\cite{ref_SCIS_Zhang_ISAC}.}

However, existing ISAC systems, while capable of detecting and identifying targets, currently lack the capability to neutralize threats posed by illegal, unauthorized, or maliciously operated UAVs.
To support the growth of LAE, it is crucial to ensure effective countermeasures against such unauthorized UAVs. 
Although current ISAC systems alone cannot fully address these threats, their advanced detection and identification capabilities provide a foundational technology that can evolve into TURING BSs. 
{An appropriately authorized TURING BS could combine target detection with selective countermeasures, subject to {perception} uncertainty, interference constraints, and operational oversight.}

\subsection{Joint Communication and Jamming} 

In scenarios where unauthorized UAVs enter restricted airspace, four common jamming methods are typically employed~\cite{refCST}. 
{The first method transmits noise-like interference to lower the signal-to-interference-plus-noise ratio (SINR) of unauthorized UAVs,} cutting off their control link and forcing them to land.
The second method involves transmitting deceptive global navigation satellite system (GNSS) signals to mislead UAVs out of the restricted area.
The third method involves exploiting vulnerabilities in the unauthorized UAV's communication protocol to inject fraudulent commands, effectively driving it away from the restricted area.
The fourth method employs passive jamming, using passive devices to manipulate the wireless environment and to create destructive interference at the unauthorized UAV's receiver, similar to the effect of the first method.

To effectively integrate these countermeasures without compromising legitimate communications, the JCJ framework has been proposed~\cite{ref_LZR_IoTJ}.
JCJ leverages existing multiple-input multiple-output (MIMO) BS infrastructures, enabling simultaneous communication and targeted jamming within a unified system. 
{Compared with separate designs, JCJ can coordinate communication and targeted interference within one system to improve spectrum utilization and resource efficiency while supporting the protection of restricted airspace~\cite{ref_LZR_IoTJ}. This coordinated design provides a basis for adding perception in the TURING framework discussed next.}

\subsection{Trinity of Communication, Perception, and Jamming} 

Building upon the sensing strengths of ISAC systems, as well as the targeted jamming capability of JCJ frameworks, TURING BSs integrate communication, perception, and jamming into a unified architecture, providing comprehensive solutions for airspace security and efficient LAE operations.
{As summarized in Table~\ref{tab:functional_scope}, TURING serves legitimate cellular users, especially UAVs; UAV service and low-altitude security are the focus of this review. Its organizing principle is the intelligent coordination of communication, perception, and jamming through computation and a wireless digital twin.}

{A wireless digital twin is a computational representation of the physical radio environment, including target and scatterer geometry, material responses, and transceiver characteristics. It is calibrated and updated using measurements to predict radio-frequency (RF) channels and echoes under candidate operating conditions. Maintaining this representation and solving the associated inverse and forward problems can require substantial computation.}

{The name TURING pays tribute to Alan Turing, a pioneer of computing and machine intelligence. It expresses a vision in which intelligence is reflected in goal-directed decisions and computation provides the means for perception, prediction, and control. A future TURING BS can be viewed as an embodied wireless agent: its observation interfaces acquire information about the environment, its computing resources update the twin and select actions, and its antenna and RF systems act through probing beams, communication, and authorized countermeasures~\cite{ref_CJE}. Differentiable ray tracing (DRT) and neural ray tracing (NeRT) provide a computational interface between scene inference and predictive propagation modeling within this loop~\cite{ref_RFDT}.}

\begin{table*}[t]
\centering\small
\setlength{\tabcolsep}{5pt}
\caption{Functional scope of ISAC, JCJ, and TURING for low-altitude wireless networks.}
\label{tab:functional_scope}
\renewcommand{\arraystretch}{1.15}
\setlength{\dashlinedash}{1.2pt}
\setlength{\dashlinegap}{1.2pt}
\begin{tabularx}{\textwidth}{@{}>{\raggedright\arraybackslash}p{1.6cm} >{\raggedright\arraybackslash}p{3.4cm} >{\raggedright\arraybackslash}X >{\raggedright\arraybackslash}X@{}}
\toprule
Concept & \mbox{Intended communication} & Perception and countermeasure scope & Distinguishing emphasis \\
\midrule
ISAC & Legitimate user links & Sensing; countermeasures outside its basic scope & Shared communication and sensing resources~\cite{ref_WC}. \\
\hdashline
JCJ & Legitimate user links & Targeted jamming; perception is not its defining function & Joint communication and jamming design at a BS~\cite{ref_LZR_IoTJ}. \\
\hdashline
TURING & Legitimate cellular users, especially UAVs & Aerial-target perception and selective, authorized countermeasures & Computation and wireless digital twins for intelligent coordination; DRT/NeRT connects scene inference and channel rendering. \\
\bottomrule
\end{tabularx}
\end{table*}

Some preliminary work has already considered implementing communication, perception, and jamming within a single system.
For example, the method proposed in~\cite{ref_TWC_NanChiSu} enables simultaneous communication and jamming within the same frequency band.
It counters illegal users by minimizing their SINR while maintaining the SINR requirements of legitimate users.
Moreover, by addressing the uncertainties in target location and the errors in channel state information (CSI), this method significantly improves the robustness of the beamforming design.
The openness of wireless channels presents challenges for ISAC systems, particularly in hostile environments where information security and transmission stability are vulnerable.
To address these challenges, a cognitive framework for joint jamming, sensing, and communication, termed ``cognitive joint jamming, sensing, and communication'', was introduced in~\cite{ref_ChinaComm_ICAJ}.
This framework enhances traditional systems by integrating intelligent capabilities, enabling precise {perception}, reliable communication, and effective jamming in real time operational scenarios.
However, the authors in~\cite{ref_TWC_NanChiSu, ref_ChinaComm_ICAJ} assumed that communication and jamming occur within the same band, which is not always the case in practical LAE scenarios.

\begin{figure*}[!t]
	\centering
	\color{black}
	\includegraphics[width=7in]{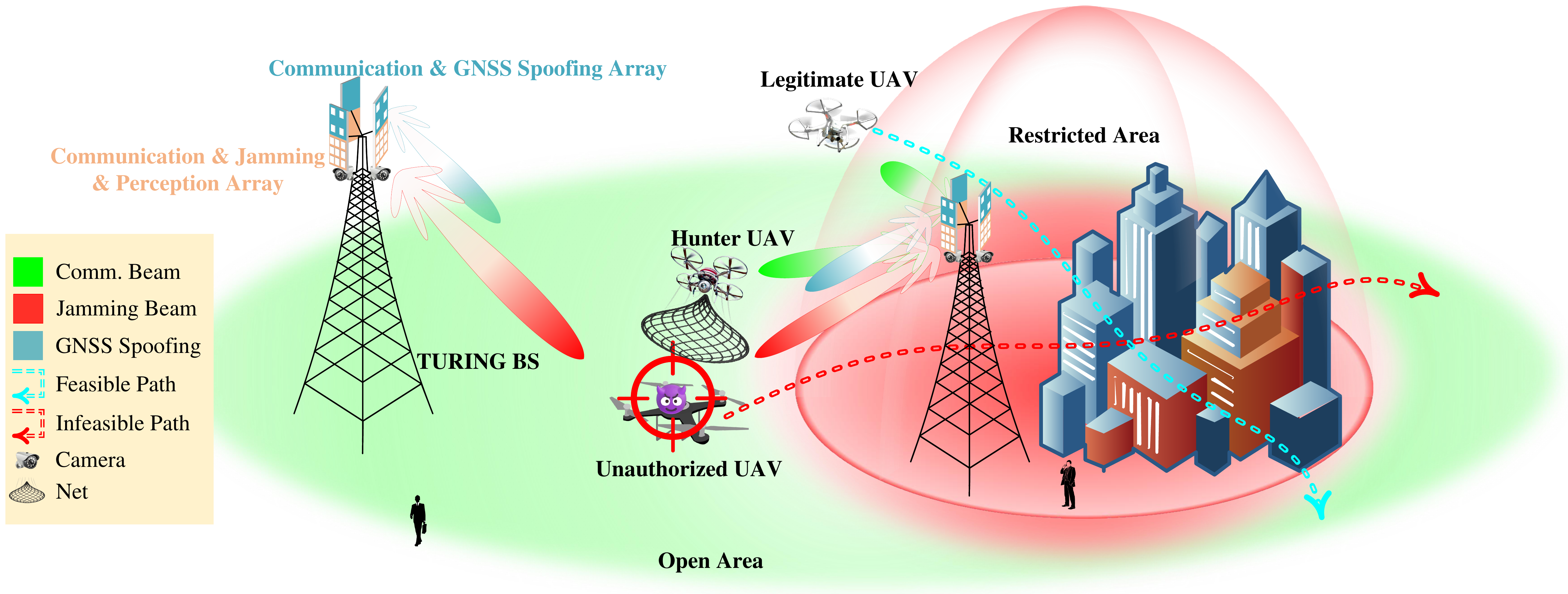}
	\caption{Scenario of trinity of communication, perception, and jamming in MIMO systems for low-altitude economy.
		Unauthorized UAVs are prohibited from entering restricted areas, while nearby base stations empowered with jamming capability can continuously track and jam them.}
	\label{fig_scene} 
\end{figure*}

Figure~\ref{fig_scene} depicts a scenario showcasing TURING BSs' application in the LAE, highlighting their potential to achieve seamless and secure airspace management.
Unauthorized UAVs are prevented from entering restricted areas, and nearby BSs equipped with jamming capability can continuously detect, track, and jam them.
Moreover, BSs can be equipped with GNSS spoofing equipment to deceive unauthorized UAVs and misdirect them away from restricted areas.
	{A suitable wideband antenna may accommodate both communication and countermeasure carriers at a BS~\cite{ref_23_APM_WidebandAnte,ref_20_APM_WidebandAnte}. This shares the radiating aperture, while the band-specific RF chains and their integration require separate design; Section~\ref{sec_scheme} discusses those constraints.}
For example, the existing GNSS frequencies are mostly between 1~GHz and 2~GHz, so the spoofing RF chain can share the antenna with the fifth-generation (5G) n1 band (centered at 2.1~GHz).
The downlink communication links of existing pilot-controlled UAVs operate in the 5.8~GHz band of the industrial, scientific, and medical (ISM) spectrum.
Therefore, the jamming RF chain can share the same wideband antenna with the U6G band (ranging from 5.925~GHz to 7.125~GHz).

To enhance {perception} capability and improve communication efficiency, BSs can be equipped with optical sensors, such as cameras, to supplement traditional {RF-based channel estimation}.
S. Yuan \textit{et al.} in~\cite{ref_ICRA} released a comprehensive multi-sensor anti-UAV dataset that lays the foundation for algorithm development in next generation multi-functional BSs. 
Moreover, D. H. Paek \textit{et al.} in~\cite{ref_k_radar} and L. Yang \textit{et al.} in~\cite{yang2024v2x} demonstrated that integrated vision and radar sensing schemes provide superior performance compared to using either vision or radar alone.
Consequently, future TURING BSs are expected to be endowed with multi-modal {perception} capability.
Furthermore, as an additional layer of defense, a hunter UAV can be deployed and controlled by a TURING BS to physically intercept or capture the targeted unauthorized UAV.

{\color{black}
	Beyond the system-level integration of communication, perception, and jamming, this paper also highlights a differentiable ray-tracing/neural ray-tracing (DRT/NeRT)-enabled wireless digital-twin route for TURING. In this route, inverse NeRT is used to infer scene/UAV states from real RF measurements and thus serves as an upstream perception and initialization module, while forward NeRT renders beamforming-related channels and echoes from the digital twin to support downstream communication and countermeasure design. This perspective complements the system-level TURING framework by connecting perception, digital-twin updating, and subsequent beamforming optimization in a closed loop.
	
	\subsection{Main Contributions and Organization of This Paper} 
	
	The main contributions of this paper are summarized as follows.
	\begin{itemize}
		\item First, this paper presents the TURING paradigm for low-altitude wireless networks, and provides a unified discussion of representative TURING-related literature, relevant datasets/platforms, key challenges, and future research directions.
		
		\item Second, this paper {investigates DRT/NeRT as a prospective enabling approach for wireless digital twinning in TURING and formulates its forward and inverse modeling interfaces.} In particular, inverse NeRT is {intended} for perception and scene/state inference, while forward NeRT is {intended} for channel/echo rendering to support downstream communication and countermeasure design.
		
		\item Third, this paper presents a wideband-antenna-enabled TURING case study and further develops a simplified model for {a} small TURING system{,} thereby obtaining several insights into the coupling and trade-off among communication, perception, and jamming.
	\end{itemize}
	
	{The three contributions guide the organization of the paper. Section~\ref{sec_TURING_work_data} identifies the functional-integration and data gaps that motivate the TURING framework. Section~\ref{sec_NeRT} develops its wireless digital-twin methodology through forward prediction and inverse state inference. Section~\ref{sec_challenge} examines the resulting system and modeling challenges. Section~\ref{sec_scheme} provides a simplified case study that quantifies communication-perception-jamming coupling. Section~\ref{sec_future} maps the challenges to future research directions and supporting technologies, and Section~\ref{sec_Conclusion} concludes the paper.}
	A glossary is given in the Appendix.
	Figure~\ref{fig_structure} shows the structure of this paper.
}

	\begin{figure*}[!t]
	\centering
	\color{black}
	\includegraphics[width=6.5in]{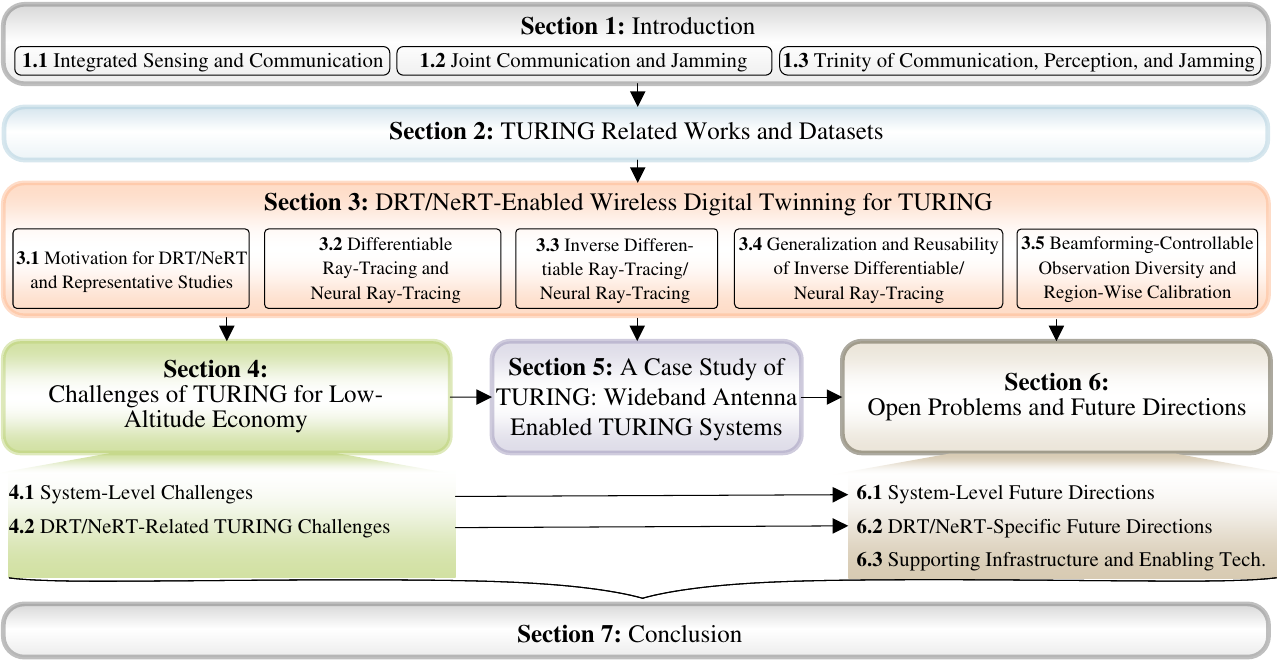}
	\caption{Structure of this paper. The system-level and DRT/NeRT challenges in Section~\ref{sec_challenge} motivate corresponding themes in the first two subsections of Section~\ref{sec_future}; the supporting-infrastructure directions cut across both themes.}
	\label{fig_structure} 
\end{figure*}

{\color{black}
	\section{TURING Related Works and Datasets}\label{sec_TURING_work_data} 
{This section reviews studies and datasets relevant to TURING. The studies contribute communication, perception, and countermeasure methods or partial integrations, while the datasets provide evidence for evaluating them. The reviewed studies have not implemented the measurement-updated wireless digital twin proposed for TURING. Tables~\ref{tab:related_work_comparison} and~\ref{tab:uav_datasets} organize the literature and data resources that inform the system design and evaluation needs discussed below.}
	\begin{table*}[!t]
		\centering
		\color{black}
		\caption{Representative studies relevant to TURING's communication, perception, and countermeasure functions.}
		\label{tab:related_work_comparison} 
		\renewcommand{\arraystretch}{0.9}
		\setlength{\tabcolsep}{4.5pt}
		\begin{tabular}{l c|c c c|c|l}
			\hline
			\hspace{-1mm}\textbf{Ref.} \hspace{-1mm}& \hspace{-3mm}{\begin{tabular}[c]{@{}c@{}}\textbf{Paper}\\ \textbf{Type} \end{tabular}}\hspace{-3mm}&\hspace{-3mm} \textbf{C} & \textbf{P}& \textbf{J} \hspace{-3mm}&\hspace{-3mm}\textbf{J Category}\hspace{-3mm} & \textbf{Contribution} \\
			\hline
			\cite{ref_LZR_IoTJ}         & \ding{172}\ding{173}\ding{174}      & \cmark & \xmark     & \cmark & \ding{182}$\blacktriangle$& \multicolumn{1}{l}{\begin{tabular}[c]{@{}l@{}}\small Proposes a JCJ scheme that thwarts unauthorized UAVs without dedicated\\\small jamming streams. \end{tabular}}\\ \hdashline
			\cite{ref_AESM_CounterUAV}        & \ding{172}                & \xmark     & \cmark & \cmark &\ding{182}\ding{183}\ding{186}\ding{187}$\blacksquare$$\bigstar$ & \multicolumn{1}{l}{\begin{tabular}[c]{@{}l@{}}\small Surveys counter-UAV detection and mitigation methods, identifies challenges,\\\small and outlines future trends for safer airspace integration. \end{tabular}} \\ \hdashline
			\cite{ref_CJE}          & \ding{173}   & \cmark & \cmark & \cmark& \ding{182}\ding{186}$\blacklozenge$ &\small Proposes a next generation BS framework. \\ \hdashline
			\cite{ref_ChinaComm_ICAJ}        & \ding{173}   & \cmark & \cmark & \cmark &\ding{182}\ding{185}\ding{186}$\blacklozenge$ &\multicolumn{1}{l}{\begin{tabular}[c]{@{}l@{}}\small Proposes a generalized cognitive framework that integrates sensing,communi-\\\small cation, and jamming with cognition/learning for antagonistic environments. \end{tabular}} \\ \hdashline
			\cite{ref_CM_ICAJ}         & \ding{173}   & \cmark & \xmark     & \cmark & \ding{182}\ding{183}\ding{184}\ding{185}\ding{186}$\blacktriangle$$\blacklozenge$&\multicolumn{1}{l}{\begin{tabular}[c]{@{}l@{}}\small Proposes an integrated communications and jamming framework that jointly\\\small optimizes sensing, waveform design, and transmission for superior performance. \end{tabular}} \\ \hdashline		
			\cite{ref_TWC_NanChiSu} & \ding{174}      & \cmark & \xmark  & \cmark &\ding{182}$\blacktriangle$ &\multicolumn{1}{l}{\begin{tabular}[c]{@{}l@{}}\small Proposes robust noise beamforming for secure ISAC, minimizing eavesdropping\\\small SNR under target uncertainty and imperfect CSI. \end{tabular}}\\ \hdashline
			\cite{ref_SAJA}         & \ding{174}      & \xmark     & \cmark & \cmark &\ding{182}$\blacksquare$ &\multicolumn{1}{l}{\begin{tabular}[c]{@{}l@{}}\small Proposes sensing assisted directional jamming that jointly optimizes beam scan-\\\small ning and robust beamforming to disable single or multiple intruders efficiently. \end{tabular}} \\ \hdashline
			\cite{ref_RSMA_GuoruDing}         & \ding{174}      & \cmark     & \cmark & \cmark &\ding{185}\ding{186}$\blacktriangle$ &\multicolumn{1}{l}{\begin{tabular}[c]{@{}l@{}}\small Proposes collaborative jamming induction to infer hidden link parameters and\\\small   accurately evaluate SINR degradation in cognitive UAV jamming. \end{tabular}} \\ \hdashline
			\cite{ref_Lure_GuoruDing}         & \ding{174}      & \xmark     & \cmark & \cmark &\ding{186}\ding{187}$\blacktriangle$& \multicolumn{1}{l}{\begin{tabular}[c]{@{}l@{}}\small Proposes collaborative cognitive jamming to infer hidden link parameters and\\\small  accurately estimate UAV communication link SINR degradation. \end{tabular}} \\ \hdashline
			\cite{ref_Stoica_TSP}         & \ding{174}      & \cmark     & \cmark & \cmark &\ding{182}$\blacktriangle$ & \multicolumn{1}{l}{\begin{tabular}[c]{@{}l@{}}\small Optimizes MIMO shared waveforms for simultaneous radar detection, friendly\\\small communications, and directional noise like jamming against hostile receivers. \end{tabular}} \\ \hdashline
			\cite{ref_JammingResourceAllocation}         & \ding{174}      & \xmark     & \xmark & \cmark &\ding{184}\ding{186}$\blacksquare$$\blacklozenge$ & \multicolumn{1}{l}{\begin{tabular}[c]{@{}l@{}}\small Proposes TRPO and meta-TRPO to optimize adaptive partial band barrage\\\small jamming against FHSS, enabling faster convergence and rapid task adaptation.\end{tabular}} \\ \hdashline
			\cite{ref_robust_ICAJ_GuoruDing}         & \ding{174}      & \cmark     & \cmark & \cmark &\ding{186}$\blacklozenge$ & \multicolumn{1}{l}{\begin{tabular}[c]{@{}l@{}}\small Proposes sensing assisted ICAJ with robust joint beamforming to selectively\\\small jam active suspicious links under CSI uncertainty.\end{tabular}} \\ \hdashline
			\cite{ref_CL_XinyiWang}         & \ding{174}      & \cmark     & \xmark & \cmark & \ding{182}$\blacktriangle$& \multicolumn{1}{l}{\begin{tabular}[c]{@{}l@{}}\small Proposes sensing assisted full duplex beamforming to jointly localize and\\\small intelligently jam aerial eavesdroppers for improved uplink secrecy. \end{tabular}} \\ \hdashline
			\cite{ref_TVT_PengLiu}         & \ding{174}      & \cmark     & \cmark & \cmark & \ding{182}$\blacktriangle$& \multicolumn{1}{l}{\begin{tabular}[c]{@{}l@{}}\small Proposes sensing assisted optimization jointly designing radar and beamforming\\\small to track and jam aerial eavesdroppers, improving uplink secrecy performance. \end{tabular}} \\ \hdashline
			\cite{ref_WCL_PengLiu}         & \ding{174}      & \cmark     & \cmark & \cmark & \ding{182}$\blacktriangle$& \multicolumn{1}{l}{\begin{tabular}[c]{@{}l@{}}\small Jointly optimizes sensing, jamming, offloading, and computing resources to\\\small minimize secure MEC latency against aerial eavesdroppers. \end{tabular}} \\ \hdashline
			\cite{ref_ICMCIS}         & \ding{174}\ding{175}      & \cmark     & \xmark & \cmark & \ding{183}\ding{186}$\blacksquare$& \multicolumn{1}{l}{\begin{tabular}[c]{@{}l@{}}\small Designs and implements an SDR based protocol aware jammer that\\\small disables UAV control links more efficiently and with less WLAN interference. \end{tabular}} \\ \hdashline
			\cite{ref_DAV_SmartDroneNeutralization}         & \ding{174}\ding{175}      & \xmark     & \cmark & \cmark & \ding{186}\ding{187}$\blacksquare$& \multicolumn{1}{l}{\begin{tabular}[c]{@{}l@{}}\small Proposes a deep learning model to detect modulation schemes, and an effective\\\small jamming strategy applied to counter unauthorized UAVs in real-world settings. \end{tabular}} \\ \hdashline
			\cite{ref_MAPCON}         & \ding{175}      & \xmark     & \cmark & \cmark & \ding{184}\ding{186}\ding{187}$\blacksquare$$\bigstar$& \multicolumn{1}{l}{\begin{tabular}[c]{@{}l@{}}\small Proposes an SDR based anti-UAV system integrates FMCW detection, RF\\\small control jamming, and GPS spoofing to detect, divert, or capture UAV. \end{tabular}} \\ \hdashline
			\cite{ref_JATM}         & \ding{175}      & \xmark     & \xmark & \cmark & \ding{182}$\bigstar$& \multicolumn{1}{l}{\begin{tabular}[c]{@{}l@{}}\small Implements and validates an SDR based GPS jammer for anti-UAV protection,\\\small quantifying receiver sensitivity and real outdoor disruption range. \end{tabular}} \\ \hdashline
			\cite{ref_MDPI_Sensors_SDR}         & \ding{175}      & \xmark     & \cmark & \cmark & \ding{184}\ding{186}\ding{187}$\blacksquare$$\bigstar$$\blacklozenge$& \multicolumn{1}{l}{\begin{tabular}[c]{@{}l@{}}\small Designs portable SDR anti-UAV system combining target localization, control-\\\small link jamming, and GPS spoofing to divert and safely land unauthorized drones. \end{tabular}} \\ \hdashline
			\cite{ref_SDR}          & \ding{175} & \xmark     & \cmark & \cmark & \ding{182}\ding{184}$\blacktriangle$$\blacklozenge$ & \multicolumn{1}{l}{\begin{tabular}[c]{@{}l@{}}\small Proposes an SDR based counter-UAS system passively detects drones,\\\small localizes RF signals, and directionally jams 2.4/5.8 GHz video links. \end{tabular}} \\ \hdashline
			\cite{ref_SDR_2}        & \ding{175} & \cmark & \xmark     & \cmark  &\ding{182}\ding{183}\ding{184}\ding{186}$\blacktriangle$ & \multicolumn{1}{l}{\begin{tabular}[c]{@{}l@{}}\small Experimental 5G airfield study showing targeted SSB/PBCH jamming degrades\\\small UAV-borne UE links, while higher UAV speed partly mitigates outages. \end{tabular}} \\ \hdashline
			\cite{ref_SDR_3}        & \ding{175} & \xmark     & \xmark     & \cmark &\ding{184}\ding{187}$\blacksquare$$\bigstar$$\blacktriangle$$\blacklozenge$& \multicolumn{1}{l}{\begin{tabular}[c]{@{}l@{}}\small Develops a low cost SDR counter-drone system that disrupts GNSS, remote \\\small control, and video links using barrage jamming and GPS spoofing. \end{tabular}} \\ 
			\hline
		\end{tabular}
		\footnotesize{
			\begin{itemize}
				\item C: Communication, P: Perception, J: Jamming.
				
				\item \ding{172}: Review/Survey,
				\ding{173}: Architecture Design, \ding{174}: Algorithm Design, \ding{175}: System Implementation.
				
				\item \ding{182}: Spot Jamming,
				\ding{183}: Sweep Jamming,
				\ding{184}: Barrage Jamming,
				\ding{185}: Reactive Jamming,
				\ding{186}: Protocol Aware / Intelligent Jamming,
				\ding{187}: Deceptive Jamming.
				
				\item $\blacksquare$: Command and Control Link Jamming, $\bigstar$: GNSS Jamming, $\blacktriangle$: Video/Payload Data Link Jamming, $\blacklozenge$: Multi-Band or Combined Jamming.
				\item SNR: signal-to-noise ratio, TRPO: trust region policy optimization, FHSS: frequency-hopping
spread spectrum, MEC: mobile edge computing, FMCW: frequency-modulated continuous-wave, GPS: global positioning system, SSB: synchronization signal block, PBCH: physical broadcast channel.
		\end{itemize}}
	\end{table*}
	
	\begin{table*}[t]
		\centering
		\color{black}
		\caption{\color{black}Summary of representative datasets and platforms relevant to TURING for low-altitude wireless networks.}
		\label{tab:uav_datasets} 
		\resizebox{\textwidth}{!}{%
			\begin{tabular}{lcc|cccc|c}
				\hline
				\multirow{2}{*}{\textbf{Ref.}} & \multirow{2}{*}{\textbf{Measured}} & \multirow{2}{*}{\textbf{Simulated}} & \multicolumn{4}{|c|}{\textbf{Modalities}} & \multirow{2}{*}{\textbf{Application Scenario}} \\
				\cline{4-7}
				&  &  & RF Band & Vision & LiDAR & Others &  \\
				\hline
				\cite{ref_ICRA} & \cmark & \xmark & 77\,GHz & \cmark & \cmark & Audio & UAV Detection \\ \hdashline
				\cite{ref_24_JEIT_DroneRFa} & \cmark & \xmark & 915\,MHz, 2.4\,GHz, 5.8\,GHz & \xmark & \xmark & \xmark & UAV Detection/Recognition \\ \hdashline
				\cite{ref_DroneRFb} & \cmark & \xmark & 2.4{-}2.48\,GHz & \xmark & \xmark & \xmark & Non-cooperative UAV Individual Recognition \\ \hdashline
				\cite{ref_RFSig} & \cmark & \xmark & 2.4\,GHz & \xmark & \xmark & \xmark & UAV Signal Detection/Localization \\ \hdashline
				\cite{ref_RFUAV} & \cmark & \xmark & 2.4\,GHz + 5.8\,GHz & \xmark & \xmark & \xmark & UAV Detection and Identification Benchmark \\ \hdashline	
				\cite{ref_USCDroneChannelData} & \cmark & \xmark & 3.5\,GHz & \xmark & \xmark & GPS & Channel Measurement \\ \hdashline
				\cite{ref_MaMIMOUAVCSI} & \cmark & \xmark & 2.61\,GHz & \xmark & \xmark & GPS & Channel Measurement \\ \hdashline
				\cite{ref_LSSKu10} & \cmark & \xmark & Ku band & \xmark & \xmark & \xmark & \multicolumn{1}{c}{\begin{tabular}[c]{@{}c@{}}LSS UAV Detection under Ground\\ Clutter in Jungle/Grassland\end{tabular}}  \\ \hdashline
				\cite{ref_LSSFMCWR20} & \cmark & \xmark & L band + K band & \xmark & \xmark & \xmark & \multicolumn{1}{c}{\begin{tabular}[c]{@{}c@{}}LSS UAV Detection/Micro Doppler/\\ Recognition (Including Birds Data)\end{tabular}}  \\ 
				\hdashline
				\cite{ref_Unreal} & \xmark & \cmark & Not stated & \cmark & \cmark & \xmark & Low-Altitude UAV Multi-modal ISAC \\ \hdashline
				\cite{ref_LAMBDA} & \xmark & \cmark & 4.9~GHz & \cmark & \cmark & {\begin{tabular}[c]{@{}c@{}}IMU;\\Depth Map \end{tabular}} & Low-Altitude UAV Multi-modal ISAC \\
				\hdashline
				\cite{ref_AERPAW} & \cmark & \cmark & \multicolumn{1}{c}{\begin{tabular}[c]{@{}c@{}}2.4\,GHz, 3.3\,GHz, 4G LTE,\\ 5G NR, 60\,GHz, 87\,MHz{-}6\,GHz,\\ LoRa\end{tabular}} & \xmark & \xmark & \xmark & UAV Detection \\ \hdashline
				\cite{ref_DeepSense} & \cmark & \cmark & 60\,GHz, 62.64\,GHz, 76{-}81\,GHz & \cmark & \cmark & GPS & \multicolumn{1}{c}{\begin{tabular}[c]{@{}c@{}}6G UAV Communication;\\ Beam Prediction/Tracking\end{tabular}}  \\
				\hline
		\end{tabular}}
		\footnotesize{
			\begin{itemize}
				\item IMU: inertial measurement unit; {LiDAR: light detection and ranging.}
			\end{itemize}}
	\end{table*}
	
	\subsection{Representative TURING Related Literature} 
	
	{Table~\ref{tab:related_work_comparison} groups representative studies into reviews and visions, architectures, algorithms, and implementations. Together, they show progress from individual wireless functions toward integrated systems.

Reviews and visions (\ding{172}) describe UAV detection and mitigation mechanisms and the evolution of BS capabilities~\cite{ref_AESM_CounterUAV,ref_LZR_IoTJ}. Architecture studies (\ding{173}) include integrated communication-jamming systems and cognitive architectures that jointly support jamming, sensing, and communication~\cite{ref_CM_ICAJ,ref_ChinaComm_ICAJ}. The large-model-enabled BS agent of Z. Li \textit{et al.}~\cite{ref_CJE} further links multi-modal perception, cognition, and execution, with low-altitude UAV safety as an application. Cooperative low-altitude ISAC beamforming has also been studied for serving and sensing UAVs~\cite{ref_SCIS_Li_Coop}; that communication-and-sensing setting does not itself include the selective countermeasure function considered here. These architectures contribute shared-hardware and coordinated-control ideas, while different band assumptions and hardware requirements remain important when applying them to cellular BSs.

Algorithm studies (\ding{174}) address robust beamforming, perception-assisted jamming, secure uplink transmission, and adaptive interference control~\cite{ref_TWC_NanChiSu,ref_SAJA,ref_TVT_PengLiu,ref_JammingResourceAllocation}. Their different channel, echo, and target assumptions make it difficult to compare end-to-end behavior under common clutter, uncertainty, and multi-band conditions. Implementations (\ding{175}) demonstrate protocol-aware jamming, RF localization, spoofing, and integrated detection/countermeasure pipelines. Many are dedicated anti-UAV systems, so simultaneous cellular service, persistent state estimation, and integration into BS hardware remain additional requirements.

Table~\ref{tab:related_work_comparison} shows that prior studies address various combinations of communication, perception, and jamming. Taken together, however, the reviewed studies do not provide a single measurement-updated loop that links target and scene estimation, band-specific channel prediction, and subsequent BS decisions. For a cellular BS serving legitimate users while responding to unauthorized UAVs, the central challenge is to coordinate these functions as targets and propagation conditions change. TURING organizes this coordination around a measurement-updated target and scene state: RF observations refine the state, the wireless digital twin predicts band-specific channels and echoes, and those predictions guide beamforming, power allocation, and authorized countermeasures. New observations then update the state for the next decision.}
	
	\Needspace{6\baselineskip}
	\subsection{Datasets for TURING} 
	
	{Table~\ref{tab:uav_datasets} groups the available resources into measured datasets, simulation datasets, and hybrid platforms. Measured resources provide complementary evidence: multi-sensor datasets support UAV detection and localization~\cite{ref_ICRA}, RF datasets support signal detection and identification~\cite{ref_24_JEIT_DroneRFa,ref_DroneRFb,ref_RFSig,ref_RFUAV}, channel measurements support propagation and beamforming studies~\cite{ref_USCDroneChannelData,ref_MaMIMOUAVCSI}, and radar datasets address targets, birds, and clutter~\cite{ref_LSSKu10,ref_LSSFMCWR20}. Their detailed bands and modalities are listed in the table.

Simulation platforms support controlled changes to scenes, targets, and observations~\cite{ref_Unreal,ref_LAMBDA}. Hybrid platforms connect experiments and simulation, while resources such as AERPAW and DeepSense 6G support wireless and multi-modal studies~\cite{ref_AERPAW,ref_DeepSense}. Such resources help evaluate individual modules and transfer between simulated and measured environments.

Joint TURING evaluation requires these observations to be aligned with the decisions they support: communication channels and service demand, target echoes and trajectories, scene and antenna calibration, and countermeasure outcomes must share timing and scenario descriptions. The reviewed datasets provide subsets of these measurements and annotations, while public data covering UAVs, birds, clutter, multiple bands, and authorized countermeasure outcomes together remain limited. A dataset suitable for signal identification alone cannot quantify how a localization error changes beam placement or interference to other users.

The literature and data review therefore identifies two connected gaps: a common measurement-to-state-to-action interface for functional integration, and aligned data for evaluating that interface. The wireless digital-twin methodology in Section~\ref{sec_NeRT} addresses the first as a modeling route. The simplified case study in Section~\ref{sec_scheme} examines communication-perception-jamming coupling, and the benchmark proposal in Section~\ref{sec_future} specifies data and metrics for broader validation.}
	
	\begin{table*}[t]
		\centering
		\color{black}
		\caption{Representative DRT/NeRT tools and studies for RF modeling and inverse perception.}
		\label{tab:related_work}
		\resizebox{\textwidth}{!}{
			\begin{tabular}{c c c|c|c|c:c:c|c|c|c}
				\hline
				\multirow{2}{*}{\textbf{Ref.}} & \multirow{2}{*}{\begin{tabular}[c]{@{}c@{}} \textbf{Method}\\ \textbf{Name}\end{tabular}} & \multirow{2}{*}{\textbf{Organization}} & \multirow{2}{*}{\textbf{Open-source}} & \multirow{2}{*}{\textbf{Measured}} & \multicolumn{3}{c|}{\textbf{Platform}} & \multirow{2}{*}{\textbf{Vision}} & \multirow{2}{*}{\begin{tabular}[c]{@{}c@{}} {\textbf{Inverse}}\\ {\textbf{RF fit}}\end{tabular}}  & \multirow{2}{*}{\textbf{Task} }\\
				\cline{6-8}
				& & & & & \multicolumn{1}{c:}{\textbf{Blender}} & \textbf{Dr.JIT+Mitsuba} & \textbf{Others} & & & \\
				\hline
				\cite{ref_WiNeRT}      & WiNeRT         & Qualcomm & \xmark & \xmark & \unk   & \unk   & PT, WI              & \xmark & \cmark & \begin{tabular}[c]{@{}c@{}} Signal Coverage Prediction,\\ Localization\end{tabular}  \\ \hdashline
				\cite{ref_NVIDIA_TMLCN}     & Null           & Nvidia   & \cmark & \cmark & \cmark & \cmark & Sionna              & \xmark & \cmark & \begin{tabular}[c]{@{}c@{}} Material Calibration,\\Antenna Pattern Learning\end{tabular}  \\ \hdashline
				\cite{ref_DiffeRT} & {DiffeRT} & {UCLouvain} & \cmark & \unk & \unk & \xmark & {JAX} & \xmark & \xmark & {Network optimization} \\ \hdashline
				\cite{ref_GeNeRT}     & GeNeRT         & SJTU     & \xmark & \xmark & \unk   & \unk   & WI                  & \xmark & \xmark & Channel Modeling \\ \hdashline
				\cite{ref_RFCanvas}    &  RFCanvas      & UCSD     & \xmark & \cmark & \unk   & \unk   & PT                  & \cmark & \cmark & \begin{tabular}[c]{@{}c@{}} Material Calibration,\\Signal Coverage Prediction\end{tabular} \\ \hdashline			
				\cite{ref_RFScape}    & RFScape       & UCSD     & \xmark & \cmark & \unk   & \unk   & \unk                  & \cmark & \xmark & \begin{tabular}[c]{@{}c@{}}3D Object Neural Construc-\\tion, Material Calibration,\\Signal Coverage Prediction\end{tabular} \\ \hdashline
				\cite{ref_RayLoc}     & RayLoc         & SUSTech     & \xmark & \cmark & \cmark & \cmark & TF                  & \xmark & \cmark & Localization \\ \hdashline
				\cite{ref_StereoFi} & {Stereo-Fi} & {SUSTech} & {\xmark} & \cmark & \unk & {\cmark} & {Custom RF renderer} & \xmark & \cmark & {Free-form 3D reconstruction} \\ \hdashline
				\cite{ref_InverTwin}     & InverTwin      & UCSD     & \xmark & \cmark & \unk   & \cmark & PT, Optix           & \xmark & \cmark & Environment Reconstruction \\ \hdashline
				\cite{ref_LWDT}      & LWDT           & ASU      & \cmark & \xmark & \cmark & \unk   & TF                  & \xmark & \cmark & \begin{tabular}[c]{@{}c@{}} Material Calibration,\\Channel Estimation,\\Signal Coverage Prediction\end{tabular}   \\ \hdashline
				\cite{ref_ShuaifengJiang} & Null           & ASU      & \xmark & \xmark & \unk   & \unk   & \unk                & \xmark & \cmark & \begin{tabular}[c]{@{}c@{}}3D Object Reconstruction,\\Signal Coverage Prediction\end{tabular}  \\ \hdashline
				\cite{ref_RFDT} & {RFDT} & {UCSD} & \cmark & \cmark & \unk & {\cmark} & {\begin{tabular}[c]{@{}c@{}}C++/CUDA, PyTorch,\\ Custom Python SDK~\cite{ref_WiTwin}\end{tabular}} & \cmark & \cmark & {\begin{tabular}[c]{@{}c@{}}General purpose: 3D RF twin\\ reconstruction, communication\\ optimization\end{tabular}} \\ \hdashline
				\cite{ref_DirichletSplat} & {\begin{tabular}[c]{@{}c@{}}Dirichlet\\ Splatting\end{tabular}} & {UCSD} & \cmark & \cmark & \xmark & {\xmark} & {PyTorch, Slang/CUDA} & \xmark & \cmark & {\begin{tabular}[c]{@{}c@{}}Reflector geometry\\ reconstruction (THz tomography)\end{tabular}} \\
				\hline
			\end{tabular}
		}
		\footnotesize{
			\begin{itemize}
				\item PT: PyTorch, WI: Wireless Insite, TF: TensorFlow. \unk denotes uncertainty.
\item {RFDT uses Dr.JIT for differentiation; its \href{https://github.com/Asixa/Mini-Differentiable-RF-Digital-Twin}{Mitsuba demo} is separate from the main C++/CUDA renderer.}
		\end{itemize}}
	\end{table*}	
	
	\section{DRT/NeRT-Enabled Wireless Digital Twinning for TURING}\label{sec_NeRT} 
	
	Building on the research gaps identified in Section~\ref{sec_TURING_work_data} and the recent promising studies summarized in Table~\ref{tab:related_work}, {this section investigates DRT/NeRT as a prospective enabling technology for wireless digital twinning in TURING.} At the system level, TURING remains the overall framework, while DRT/NeRT, by making the ray-tracing pipeline learnable and differentiable, serves as an enabling module supporting both forward wireless rendering (e.g., channel/echo generation) and inverse inference (e.g., scene perception, state estimation, and digital-twin updating). Within TURING, forward NeRT mainly serves the communication and countermeasure side by rendering beamforming-related channels and echoes, whereas inverse NeRT mainly serves the perception side by inferring scene and UAV states from real measurements. {Therefore, DRT/NeRT may provide a physically grounded interface for LSS UAV perception and subsequent countermeasure design.}
	
	\subsection{Motivation for DRT/NeRT and Representative Studies}\label{sec_motivation} 
	
	LSS UAV perception in low-altitude environments remains challenging because target echoes are usually weak, highly time-varying, and easily submerged by severe non-stationary clutter generated by ground reflections, buildings, vegetation, moving vehicles, and even birds \cite{ref_AESM_CounterUAV,ref_LSSKu10,ref_LSSFMCWR20}. Although traditional clutter suppression and detection methods, such as {moving target indication (MTI), moving target detection (MTD), space-time adaptive processing (STAP), Doppler filtering, constant false alarm rate (CFAR),} and micro-Doppler-based recognition, can work well in relatively simple and stable scenarios, they usually rely on handcrafted features or simplified assumptions on clutter statistics, propagation, and target scattering~\cite{ref_MTIMTDSTAP,ref_LZR_Network,ref_LZR_TWC,ref_CST_detection}. In realistic low-altitude scenes with dense scatterers, multi-path propagation, blockage, and material-dependent electromagnetic interactions, these assumptions are often violated, which makes robust localization and state estimation much more difficult~\cite{ref_LowAltitude,ref_CST_detection}. These limitations motivate a technical route that more tightly couples physically grounded propagation modeling with learnable perception modules.
	
	In this context, a promising direction is DRT and its neural extension, namely NeRT~\cite{ref_WiNeRT}.
	{DRT/NeRT-based wireless digital twinning links forward rendering and inverse inference through a scene-conditioned propagation model. Reusing the propagation rules with updated geometry and RF properties supports channel prediction from new BS viewpoints and offers a route to cross-scene transfer when the new scene is described or calibrated.}
	In low-altitude TURING deployment, even within the same physical scene, the BS elevation and azimuth angles may vary, which can significantly change the raw channel or delay-angle representation seen by the learning model.
	A simple geometric compensation in the signal domain is generally insufficient in practice, because the antenna pattern and propagation response are themselves viewpoint dependent.
	What remains more invariant, however, is the underlying interaction between the environment and the rays, including the scene geometry, material properties, and the reflection, scattering, transmission, and diffraction mechanisms associated with the same physical scene.
	Across different frequency bands, the dominant ray-tracing paths are often governed by the same underlying scene geometry and are therefore largely shared. The main band dependence is then reflected in the electromagnetic responses of the involved scatterers, such as their scattering coefficients.
	Therefore, compared with directly learning on raw channel representations, a ray-tracing (RT)-aware representation provides a more physically grounded path to distinguish viewpoint variation from true scene change. This also foreshadows why DRT/NeRT is promising not only for inverse perception itself, but also for same-scene robustness and cross-scene transferability, which will be discussed in Section~\ref{sec_generaliztion}. 

\begin{table*}[t]
\centering\small
\setlength{\tabcolsep}{4pt}
\caption{Comparison of scene-aware approaches to RF rendering and inverse {perception}.}
\label{tab:rendering_routes}
\renewcommand{\arraystretch}{1.15}
\setlength{\dashlinedash}{1.2pt}
\setlength{\dashlinegap}{1.2pt}
\begin{tabularx}{\textwidth}{@{}>{\raggedright\arraybackslash}p{2.0cm} >{\raggedright\arraybackslash}p{2.7cm} >{\raggedright\arraybackslash}p{3.6cm} >{\raggedright\arraybackslash}p{2.7cm} >{\raggedright\arraybackslash}X@{}}
\toprule
Route & Forward RF model & Inverse interface & Forward-query cost & Transfer mechanism and potential \\
\midrule
CKM / radio map & Location-indexed channel estimates & Match observations to map locations; no explicit 3D scene reconstruction & Fast lookup after map construction & Site-specific map; new sites require construction or adaptation \\
\hdashline
Conventional RT & Scene geometry and materials to paths and channels & Search over candidate states requires an external optimizer & Ray tracing for each candidate & Physical rules reusable when the new scene model is supplied \\
\hdashline
DRT / NeRT & Differentiable propagation model; learned interactions optional & Minimize RF mismatch over represented position, geometry, or material parameters & Ray/path tracing per query; learned interactions may add cost & Physical rules reusable with new scene inputs; learned interactions may need calibration \\
\hdashline
RF-NeRF & Learned volumetric RF field & Minimize RF mismatch over represented position, geometry, or material parameters & Volumetric neural queries after fitting & Scene-level RF fields typically require site-specific refitting or adaptation \\
\hdashline
RF-GS & Gaussian scene representation with an RF renderer & Minimize RF mismatch over represented position, geometry, or material parameters & Gaussian-primitives processing; RF path calculations may add cost & Explicit object Gaussians can be reused; scene-dependent RF attributes may require recalibration \\
\hdashline
Dirichlet Splatting & Coherent spectral-domain rendering using surfel-based Dirichlet kernels. & Fit surfel positions and complex scattering amplitudes to measured spectra via DSFW$^{\ast}$. & Closed-form spectral splatting; cost scales with the number of surfels. & Explicit object surfels can be reused; scene-dependent RF scattering parameters may require refitting. \\
\bottomrule
\end{tabularx}
\par\smallskip
{\footnotesize $^{\ast}$DSFW denotes Dirichlet Sliding Frank--Wolfe, an off-the-grid solver that places and replaces primitives using residual certificates and refines them with variable projection. {CKM: channel knowledge map.}}
\end{table*}

{Table~\ref{tab:rendering_routes} compares channel knowledge maps (CKMs)/radio maps, conventional RT, DRT/NeRT, RF-NeRF, RF-GS, and Dirichlet splatting in terms of their forward models, inverse interfaces, query costs, and transfer mechanisms. DRT/NeRT, RF-NeRF, RF-GS, and Dirichlet splatting can all support inverse fitting by minimizing a residual such as $\|\mathbf y-\mathcal R(\mathbf z)\|^2$, where $\mathbf y$ denotes measured RF observations and $\mathcal R(\mathbf z)$ is the corresponding prediction from the forward renderer. The fitted position, geometry, or material parameters must be represented in $\mathbf z$, and the renderer must be differentiable with respect to them. If different target or scene parameters produce similar RF observations, the inverse problem is ambiguous; additional measurements or well-founded scene priors are needed to constrain the estimates. Forward-query cost refers to evaluation after map construction or model fitting; gradient evaluation and repeated optimization are additional costs for all gradient-based inverse methods. For learned routes, this query cost excludes data acquisition and model training, which are separate costs.}

{Concrete implementations illustrate different uses of these interfaces. CKMs can support localization~\cite{ref_CKM_Localization}, while differentiable RT enables RF-based localization and scene fitting~\cite{ref_RayLoc,ref_InverTwin}. GeRaF reconstructs near-range 3D object geometry from RF measurements~\cite{ref_GeRaF}; the localization application in NeRF2 instead uses generated RF data to train or populate downstream localization methods~\cite{ref_NeRF2}. URF-GS first obtains geometry from visual observations and then fixes that geometry while fitting material-related attributes to RF spectra~\cite{ref_URFGS}. These studies optimize different variables, such as target position, object geometry, or radio material properties. Agreement between a fitted radio field and measured RF signals alone does not demonstrate accurate localization or physical 3D reconstruction.}

{DRT/NeRT offers a common propagation model for both directions, with physical rules that can be reused when a new scene description is supplied. The explicit Gaussian representation also offers potential for moving and reusing object components, provided that geometry and reusable material attributes are separated from the incident RF field; interactions with the new environment must then be recomputed. Scene-level RF-NeRF models generally require refitting or adaptation, although scene-conditioned variants have demonstrated cross-scene forward spectrum prediction~\cite{ref_GRaF}. Site-specific RF-3DGS reports millisecond-scale rendering after fitting~\cite{ref_RF3DGS}, and URF-GS rendered faster than Sionna RT and NeRF2 in its matched RF-spectrum experiment~\cite{ref_URFGS}. A recent splatting method makes a related point from the measurement side: because the point response of a coherent sensor in band-limited Fourier space is oscillatory rather than Gaussian, it replaces the learned Gaussian footprint with the closed-form Dirichlet kernel of the finite-window DFT and fits oriented surfels with an off-the-grid solver~\cite{ref_DirichletSplat}. On terahertz tomography it recovers reflector geometry with fewer parameters and higher accuracy than Gaussian splatting. This is a different sensing modality and does not evaluate UAV-scale deployment, but it shows that a splat-based route can also be physically grounded. These examples motivate the mechanisms and potential in Table~\ref{tab:rendering_routes}, while quantitative comparison requires matched tasks, scene information, and hardware.}

{Table~\ref{tab:related_work} covers both RF modeling tools and studies that fit scene variables to RF observations. DiffeRT is an open-source JAX toolbox for differentiable radio ray tracing and network optimization; the demonstration reported in~\cite{ref_DiffeRT} does not establish localization from measured RF data. Stereo-Fi combines inverse RF rendering with a generative model to reconstruct free-form 3D objects and refine the handheld sensor trajectory from RF measurements~\cite{ref_StereoFi}. RFDT fits scene geometry and RF properties to measurements and uses its differentiable simulator for communication-system optimization~\cite{ref_RFDT}. Its implementation uses a C++/CUDA renderer with PyTorch support, and the WiTwin Platform exposes Python interfaces for radio modeling~\cite{ref_WiTwin}. The vision indicator in Table~\ref{tab:related_work} reflects the camera-derived scene mesh used in RFDT's evaluated communication setup. These examples distinguish a differentiable forward tool from an inverse task that has been demonstrated with measurements. The reviewed implementations use Blender~\cite{ref_blender}, Dr.JIT and Mitsuba~\cite{ref_DrJIT,ref_Mitsuba3}, TensorFlow~\cite{ref_TensorFlow}, PyTorch~\cite{ref_PyTorch}, Sionna~\cite{ref_sionna}, OptiX~\cite{ref_OptiX}, Wireless InSite~\cite{ref_WirelessInSite}, and custom Python software~\cite{ref_WiTwin}. Their different tools help explain why the available scene parameters and supported inverse tasks vary across studies.

Sionna RT supports derivatives of channel predictions with respect to selected material and antenna parameters~\cite{ref_NVIDIA_TMLCN}. Its developers note that changes in path visibility are not included in those derivatives. An earlier discussion described transmitter and receiver positions as unavailable for direct optimization in that configuration.\footnote{\url{https://github.com/NVlabs/sionna/discussions/602}} A later discussion clarifies that position gradients can be computed, but may be incorrect when paths appear or disappear as devices move.\footnote{\url{https://github.com/NVlabs/sionna/discussions/1032}} Thus, differentiability of selected channel parameters does not by itself establish accurate gradients for every geometric change.

The uniform theory of diffraction (UTD) describes a continuous physical field at diffraction and shadow boundaries and is implemented for wedge diffraction in Sionna RT.\footnote{\url{https://nvlabs.github.io/sionna/rt/tech-report/A1.html}} RFDT uses the UTD transition function in a different computational role: it replaces a binary path-validity test with a continuous weight when differentiating the rendered field with respect to geometry~\cite{ref_RFDT}. This distinction matters when inverse rendering must update target position or scene shape rather than only a fixed set of existing paths.}

{Table~\ref{tab:technical_rendering} complements the route-level comparison in Table~\ref{tab:rendering_routes} with the underlying scene representations, rendering mechanisms, supported transceiver/view changes, transfer mechanisms, and inverse-fit variables. The visual NeRF and 3DGS rows describe image-based formulations; their inverse fits use image observations. RF-based position or geometry estimates require the corresponding variables to be represented and sufficiently constrained by RF measurements.}
\begin{sidewaystable*}[p]
\centering
\begin{minipage}{23cm}
\centering
\caption{Technical comparison of scene representations, forward rendering, transfer mechanisms, and inverse-fit variables.}
\label{tab:technical_rendering}
\vspace{0.5em}
\begingroup\small
\setlength{\tabcolsep}{3pt}\renewcommand{\arraystretch}{1.0}
\begin{tabularx}{\linewidth}{@{}>{\raggedright\arraybackslash}p{2.2cm}*{6}{>{\raggedright\arraybackslash}X}@{}}
\toprule
\textbf{Method} & \textbf{Scene / geometry representation} & \textbf{Propagation / renderer} & \textbf{Interaction / attribute representation} & \textbf{Tx/Rx or view changes} & \textbf{Transfer to new scenes} & \textbf{Natural inverse-fit variables} \\
\midrule
\textbf{DRT/NeRT}~\cite{ref_RFDT,ref_WiNeRT} & {\fontsize{6}{7}\selectfont Explicit physical geometry (meshes, object poses, and surface normals)} & {\fontsize{6}{7}\selectfont Electromagnetic ray tracing recomputes paths from the scene and Tx/Rx.} & {\fontsize{6}{7}\selectfont DRT uses explicit interaction physics; NeRT uses a neural network to replace or augment wave-object interactions within the RT framework.} & {\fontsize{6}{7}\selectfont A change in Tx/Rx triggers new tracing/rendering, within the model's supported range.} & {\fontsize{6}{7}\selectfont Propagation rules can be reused after geometry/material updates; learned interactions may need recalibration or adaptation.} & {\fontsize{6}{7}\selectfont Position, pose, geometry, and material/scattering parameters fitted to RF observations.} \\
\hdashline
\textbf{Visual NeRF}~\cite{ref_NeRF,ref_pixelNeRF} & {\fontsize{6}{7}\selectfont Implicit neural field; geometry is mainly encoded by density/occupancy.} & {\fontsize{6}{7}\selectfont Camera-ray sampling followed by volume rendering.} & {\fontsize{6}{7}\selectfont Geometry and view-dependent radiance/appearance are jointly encoded in the neural field.} & {\fontsize{6}{7}\selectfont Novel camera views are supported within the represented scene; arbitrary lighting changes are not native to the standard formulation.} & {\fontsize{6}{7}\selectfont Scene-specific fitting is typical; generalizable variants add conditioning and training.} & {\fontsize{6}{7}\selectfont Neural-field density/appearance fitted to image residuals; geometry may be extracted from density or an SDF.} \\
\hdashline
\textbf{\mbox{RF-NeRF}}~\cite{ref_NeRF2,ref_GRaF} & {\fontsize{6}{7}\selectfont Neural field represents RF quantities rather than optical radiance.} & {\fontsize{6}{7}\selectfont Neural-field queries/rendering predict channels, spectra, or radio fields; details are method-dependent.} & {\fontsize{6}{7}\selectfont The field may encode RF amplitude/phase, attenuation, directionality, and multipath features.} & {\fontsize{6}{7}\selectfont Tx/Rx changes depend on explicit conditioning and training coverage; arbitrary configurations are not guaranteed to be physically accurate.} & {\fontsize{6}{7}\selectfont Site-specific fields often require refitting/adaptation; scene-conditioned designs may support transfer within their evaluated range.} & {\fontsize{6}{7}\selectfont RF-field variables; position/geometry only when explicitly parameterized and constrained by RF observations.} \\
\hdashline
\textbf{Visual 3DGS}~\cite{ref_3DGS,ref_pixelSplat} & {\fontsize{6}{7}\selectfont Explicit anisotropic Gaussian primitives (centers, scales, rotations, and opacity), often concentrated near surfaces but not themselves surface primitives.} & {\fontsize{6}{7}\selectfont Project Gaussians, sort by depth, and alpha-composite.} & {\fontsize{6}{7}\selectfont Color, spherical-harmonic coefficients, and other appearance attributes are stored on the Gaussians.} & {\fontsize{6}{7}\selectfont Novel camera views are supported within the represented scene; arbitrary relighting is not native to the standard appearance model.} & {\fontsize{6}{7}\selectfont Scene-specific Gaussians are usually optimized; object-centric variants can reuse a represented object at a new pose.} & {\fontsize{6}{7}\selectfont Gaussian centers, scales, rotations, opacity, and appearance fitted to image residuals.} \\
\hdashline
\textbf{\mbox{RF-GS}}~\cite{ref_RF3DGS,ref_URFGS} & {\fontsize{6}{7}\selectfont Gaussian primitives carry RF attributes; geometry may be visually derived or physically grounded.} & {\fontsize{6}{7}\selectfont RF rendering can produce spatial spectra/channels/radio maps; implementations range from RF-field rendering to ray tracing with propagation interactions.} & {\fontsize{6}{7}\selectfont Attributes may include RF amplitude/phase, directionality, and material-related responses.} & {\fontsize{6}{7}\selectfont Supported Tx/Rx changes depend on the RF renderer's conditioning and propagation model.} & {\fontsize{6}{7}\selectfont Site-specific models may need adaptation; reusable geometry can help, but RF interactions must be updated for a new environment.} & {\fontsize{6}{7}\selectfont Gaussian/RF attributes; position and shape have physical meaning when Gaussian geometry is tied to scene parameters.} \\
\hdashline
\textbf{Dirichlet Splatting}~\cite{ref_DirichletSplat} & {\fontsize{6}{7}\selectfont Oriented planar surfels (centers, normals, and areas).} & {\fontsize{6}{7}\selectfont Closed-form Dirichlet-kernel spectral splatting with coherent summation of reflected signals.} & {\fontsize{6}{7}\selectfont Complex reflectivity, material-dependent Fresnel response, and view-dependent scattering amplitudes.} & {\fontsize{6}{7}\selectfont New calibrated viewpoints are supported through sensor-dependent projection and spectral rendering.} & {\fontsize{6}{7}\selectfont Object surfels can potentially be reused; scene-dependent scattering attributes may require recalibration or refitting.} & {\fontsize{6}{7}\selectfont Surfel positions and complex amplitudes fitted to coherent RF measurements; radial velocity in Doppler-enabled settings.} \\
\bottomrule
\end{tabularx}
\par\smallskip
{\footnotesize\textit{Note:} Visual rows use image observations; RF localization or geometry fitting requires RF data and explicit, identifiable physical variables.}
\endgroup
\end{minipage}
\end{sidewaystable*}

\Needspace{8\baselineskip}
{The remainder of this section develops this route in four steps. Section~\ref{sec_DRTNeRT} defines forward RF rendering; Section~\ref{sec_inverse_DRTNeRT} formulates inverse estimation from measurements. Section~\ref{sec_generaliztion} examines reuse across viewpoints and scenes, and Section~\ref{sec_beamforming_observation} explains how controlled probing improves observation diversity and supports region-wise calibration.}

	{\subsection{Forward Differentiable/Neural Ray-Tracing}\label{sec_DRTNeRT}} 
	
	This subsection focuses on the forward problem of DRT/NeRT, namely rendering RF observations from a known digital-twin. The inverse problem will be discussed separately in the next subsection.
	This line of research is inspired by computer graphics, where rendering refers to generating an image from a known scene through optical ray-tracing. 
	Similarly, in wireless {perception} and communication, rendering can be interpreted as generating the received RF signal, channel response, or delay-Doppler-angle spectrum from a known physical environment through electromagnetic ray-tracing.
	In practice, the 3D geometric scaffold of the physical environment can be reconstructed using vision-based 3D modeling tools such as Polycam~\cite{ref_polycam}, while the material properties of objects in the scene can be incorporated by leveraging existing material calibration methods~\cite{ref_NVIDIA_TMLCN,ref_RFScape,ref_RFCanvas,ref_LWDT}.
	{The forward renderer is differentiable with respect to modeled scene geometry, material properties, antenna patterns, and transceiver locations~\cite{ref_RayLoc,ref_RFDT}. Its derivatives support the inverse parameter update in Section~\ref{sec_inverse_DRTNeRT}.}

{For clarity, let $\mathbf q$ denote UAV positions and states, $\boldsymbol\eta$ the scene, material, and antenna parameters, and $\mathbf x_b$ the known probing signal and transceiver configuration in band $b$. The current twin is represented by the estimates of $(\mathbf q,\boldsymbol\eta)$ together with the propagation model. A forward renderer can be represented abstractly as $\widehat{\mathbf y}_b=\mathcal R_b(\mathbf q,\boldsymbol\eta;\mathbf x_b)$ and $\widehat{\mathbf H}_b=\mathcal H_b(\mathbf q,\boldsymbol\eta)$, where the outputs are predicted RF observations and channels. When the target and scene state is given, $\mathcal H_b$ renders a band-specific channel for communication or authorized countermeasure design.}
	
	Instead of explicitly modeling all complicated electromagnetic interactions between rays and objects by fully hand crafted physical rules, NeRT uses neural networks to learn the input output relationship of wave object interactions. 
	For a given object or scatterer, the input of NeRT is the incident wave, and the output is the outgoing wave after its interaction with the object, such as reflection, transmission, scattering, or diffraction. In this way, NeRT learns a compact surrogate model for the object's electromagnetic response, {which changes how the cost of modeling is distributed rather than removing it. Handcrafted interaction rules are replaced by a learned surrogate, which reduces manual modeling effort but introduces data acquisition and training cost, and the surrogate must be re-calibrated when objects or bands change. Query-time inference may be cheaper than evaluating the corresponding electromagnetic interaction explicitly, yet it adds computation on top of the ray/path tracing that is still required for the rest of the scene. Whether the total cost is lower therefore depends on the object and scene complexity, the available training data, and the hardware, and it should be reported for a specified renderer, scene, and platform.}
	For complex low-altitude environments with rich clutter, diverse materials, and intricate target scatterer interactions, DRT provides a differentiable physics based rendering backbone, while NeRT further improves flexibility and scalability by learning the incident to outgoing wave transformation from data.
	
	One important role of forward DRT/NeRT in low-altitude UAV perception is physics-guided clutter rendering and cancellation. Traditional LSS UAV detection is severely affected by strong clutter from buildings, the ground, vegetation, and other surrounding objects. If the digital twin contains sufficiently accurate environmental geometry and material information, then the dominant clutter echoes produced by static objects can be explicitly rendered in the forward process. By subtracting these rendered clutter components from the real received signal, the residual signal becomes much more favorable for LSS UAV detection. From this perspective, forward DRT/NeRT provides a physics-guided clutter cancellation tool that assists target detection.
	\begin{figure*}[!t]
		\centering
		\color{black}
		\includegraphics[width=6in]{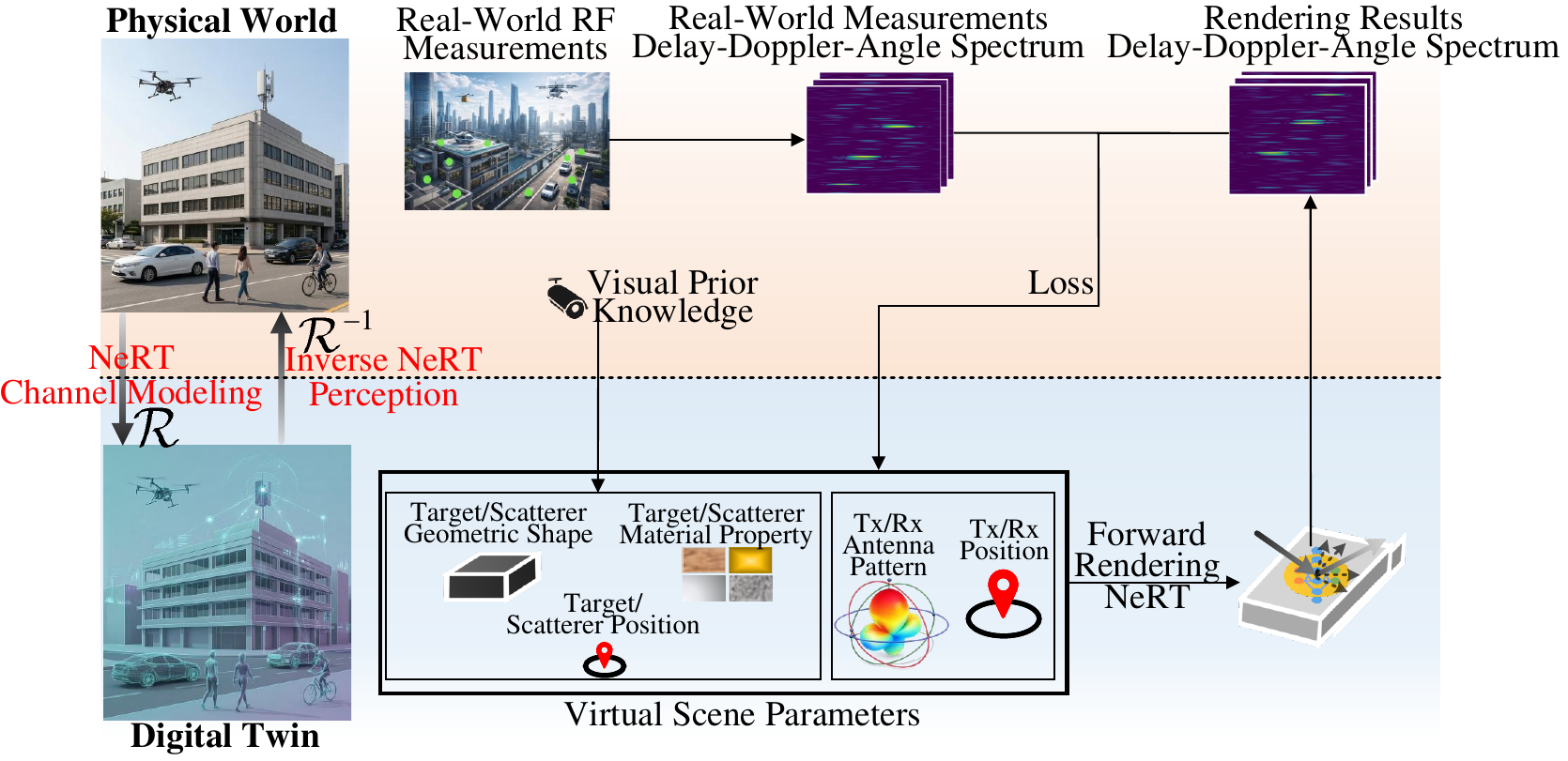}
		\caption{\color{black}Illustration of differentiable/neural ray-tracing and inverse neural ray-tracing for wireless digital twins within the TURING pipeline. The forward rendering process uses the digital twin, including target/scatterer geometry, material properties, transceiver positions, and antenna patterns, to generate rendered delay-Doppler-angle spectra and enable channel modeling. The inverse process compares rendered spectra with real-world RF measurements and updates the virtual scene parameters through back propagation, thereby supporting perception and environment reconstruction.}
		\label{fig_NeRT} 
	\end{figure*}
	\subsection{Inverse Differentiable/Neural Ray-Tracing}\label{sec_inverse_DRTNeRT} 
	
	Inverse DRT/NeRT aims to solve the inverse problem of wireless rendering. While forward DRT/NeRT synthesizes the received signal from a known digital twin, inverse DRT/NeRT starts from real measurements and infers the unknown {target and} scene parameters that best explain the observed signal.

{Given measured $\mathbf y_b$ and available geometric or visual priors, inverse DRT/NeRT estimates unknown components of $(\mathbf q,\boldsymbol\eta)$ through
\begin{equation}
(\widehat{\mathbf q},\widehat{\boldsymbol\eta})\in\arg\min_{\mathbf q,\boldsymbol\eta}\sum_b\left\|\mathbf y_b-\mathcal R_b(\mathbf q,\boldsymbol\eta;\mathbf x_b)\right\|_{\mathbf W_b}^{2}+\mathcal P(\mathbf q,\boldsymbol\eta),
\label{eq:inverse_rendering_route}
\end{equation}
where $\mathbf W_b$ weights measurement mismatch and $\mathcal P$ encodes priors or regularization. Known parameters are held fixed during the inverse update. In sequential operation, new observations update the twin, whose predictions then inform subsequent beam and power choices. Equation~\eqref{eq:inverse_rendering_route} defines this inference-and-prediction interface; its identifiability, update rate, and computational cost depend on the observations, model fidelity, and initialization.}
	{Figure~\ref{fig_NeRT} shows how forward DRT/NeRT renders channels and echoes for communication and countermeasure design, while inverse DRT/NeRT supports perception and scene/state inference.}
	\Needspace{6\baselineskip}
	In addition to real RF measurements, the inverse module can also exploit visual or light detection and ranging (LiDAR) priors, as indicated in Figure~\ref{fig_NeRT}, to provide coarse target/scatterer locations and scene-related side information. Such non-RF modalities are not intended to replace RF-centered inverse DRT/NeRT; rather, they help narrow the search space of inverse inference and improve calibration robustness under cluttered low-altitude environments. 
	Specifically, the received delay-Doppler-angle spectrum in the physical world is compared with the rendered spectrum generated by the digital twin. The mismatch between the two is then minimized through back propagation, so that virtual scene parameters, such as target positions, scatterer geometry, material properties, and even antenna related parameters, can be iteratively updated. In this way, inverse DRT/NeRT establishes a closed loop between the physical world and the digital twin, enabling scene aware perception rather than purely feature based detection. 

{The choice of observation representation trades state identifiability against optimization conditioning. Phase-bearing raw RF samples or complex-valued CSI matrices can provide fine sensitivity to path-length changes, but their phase varies rapidly with sub-wavelength changes and is sensitive to calibration. Magnitude/power or coarsened spectral features may reduce phase sensitivity, but discard information and can make distinct scene states harder to distinguish. The inverse representation should therefore balance these effects rather than simply maximize observation detail.}
	
	{Inverse DRT/NeRT uses the forward clutter model described in Section~\ref{sec_DRTNeRT} to interpret measurements jointly, without first subtracting a rendered clutter signal.}
	When the digital twin accurately captures the static environment, the inverse optimization process tends to attribute the measured signal components that cannot be explained by the known environment to newly introduced objects or changed scene parameters. As a result, the position, geometry, and material related characteristics of an LSS UAV can be directly inferred by fitting the received measurements, without requiring a separate and explicit clutter removal stage. In other words, instead of first performing clutter suppression and then target detection, inverse DRT/NeRT treats target perception as a scene reconstruction problem under a differentiable rendering model. This offers a more unified framework, in which clutter, multi-path, and target echoes are interpreted jointly through the digital twin.
	\subsection{Generalization and Reusability of Inverse Differentiable/Neural Ray-Tracing}\label{sec_generaliztion} 

	The above discussion suggests that the value of inverse DRT/NeRT is tied not only to perception, but also to its potential for generalization and reusability in practical TURING deployment. A practical TURING BS cannot rely on a perception method that works only for one fixed deployment condition. Instead, it should remain effective under changing viewpoints within the same scene and should also be transferable across different deployment environments, as illustrated in Figure~\ref{fig_Generalization}.

	\begin{figure*}[!t]
		\centering
		\color{black}
		\includegraphics[width=6in]{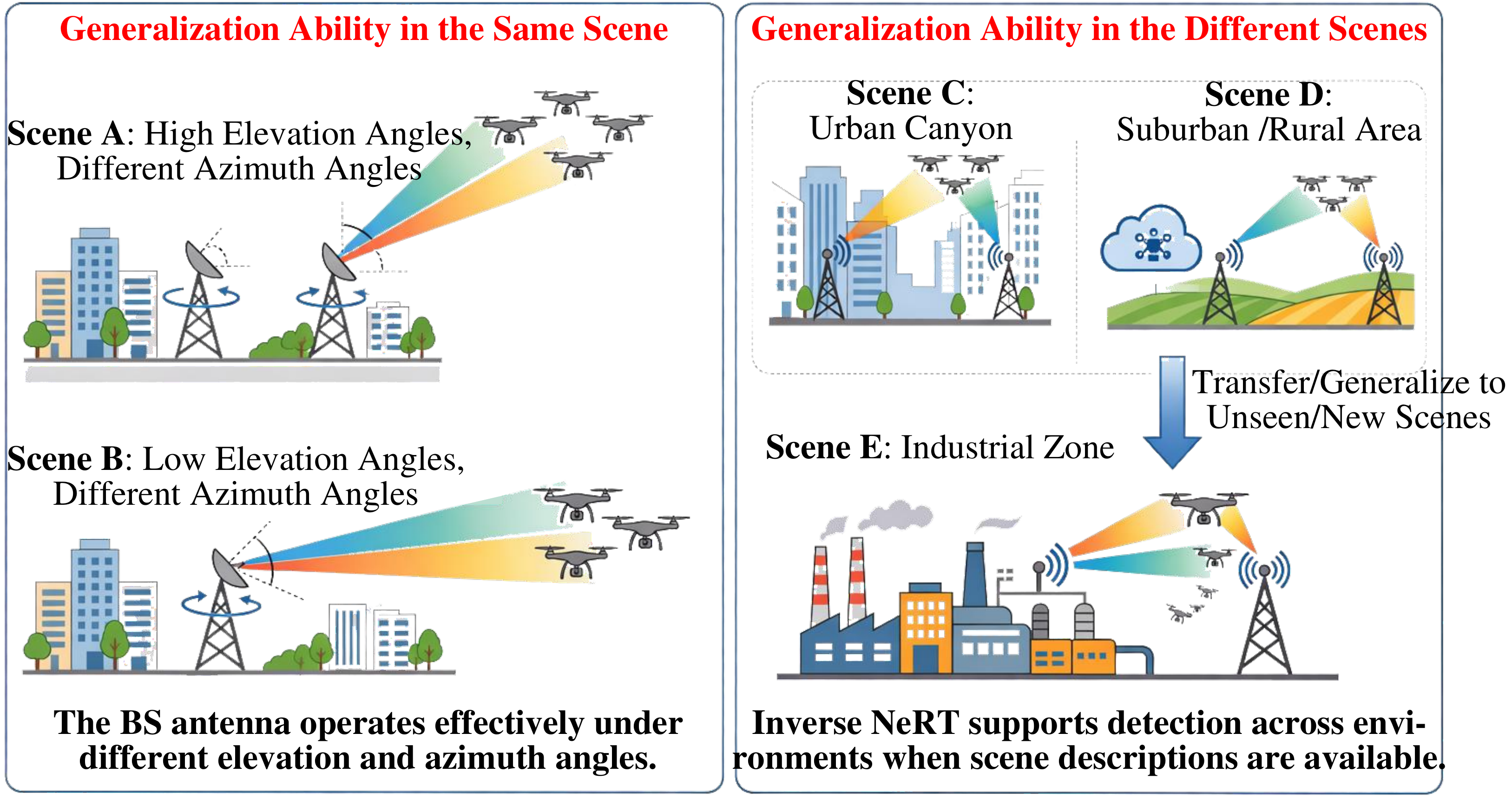}
		\caption{\color{black}Generalization capability of inverse differentiable/neural ray-tracing. In the same scene, the proposed framework can adapt to different BS elevation and azimuth angles. {Across urban-canyon, suburban/rural, and industrial scenes, the physical propagation rules can be reused when the new geometry, materials, and antenna configuration are available; achieved perception accuracy depends on the fidelity of this information and the RF measurements.}}
		\label{fig_Generalization} 
	\end{figure*}
	
	For same-scene generalization, the key point is that a change in BS viewpoint does not necessarily imply a change in the underlying physical scene, as discussed in Section~\ref{sec_motivation}.
	Therefore, once perception is expressed in a RT-aware manner rather than purely in terms of raw channel observations, inverse DRT/NeRT becomes better suited to separate viewpoint-induced variation from true scene change.
	This gives a more physically grounded route to robustness under different deployment elevation and azimuth angles within the same environment.
	
	For cross-scene generalization, the problem is more challenging because the underlying environment itself changes. However, cross scene generalization should not be interpreted only as transferring a neural model from one site to another. An important and physically grounded form of generalization is plug-and-play reusability at the object level. Specifically, once the scattering characteristics of a certain object have been calibrated, its geometric and electromagnetic response can be preserved as a reusable component in the wireless digital twin. Then, regardless of the deployment scene, this object can be inserted into the digital twin and modeled without re-learning its scattering behavior from scratch. Building on this object level reusability, if the geometric and material information of a scene is available at some earlier time instant, then the corresponding digital twin can serve as a prior state of the environment. When new objects, such as vehicles or UAVs, enter the scene, the current received signal can be compared with the previously known digital-twin state, and the discrepancy can be explained through inverse rendering. In this way, the current digital-twin state can be inferred from the previous state together with the newly observed measurements, thereby enabling the detection and localization of newly appeared UAVs. {Thus, the same physical propagation rules can be reused at a new site when its geometry, material properties, and antenna configuration are available. Reusable calibrated object primitives may reduce further site-specific work, while errors in scene information and learned scattering components still affect inverse-inference accuracy.}
	
	\subsection{Beamforming-Controllable Observation Diversity and Region-Wise Calibration}\label{sec_beamforming_observation} 
	
	{The inverse problem in Section~\ref{sec_inverse_DRTNeRT} can be ambiguous when available RF observations do not distinguish different target or scene states. Controllable probing beams can improve observation diversity and help constrain the inverse estimate.} In particular, a TURING BS can actively control how the scene is illuminated and sensed through adaptive beamforming. {This provides a controllable RF illumination mechanism that complements optical {perception}.} Although cameras usually provide much higher spatial resolution and richer texture details, they are essentially {passive sensors} that mainly rely on naturally available or externally provided illumination. By contrast, as illustrated in Figure~\ref{fig:beam_obs_diversity}, a TURING BS can actively synthesize directional probing beams and thus selectively decide which angular sectors, propagation paths, or dominant scattering components should be emphasized or suppressed during the perception process.
	
	This beamforming controllability can significantly improve the diversity of observations available to the perception and digital-twin pipeline.
	By steering different beams toward different angular regions or dominant paths, the TURING BS can selectively enhance informative echoes while attenuating less relevant or interfering components. As a result, the collected RF measurements become more diverse, more controllable, and more informative for scene understanding, inverse inference, and digital-twin updating. In this sense, beamforming should be viewed not only as a downstream tool for communication and countermeasure design, but also as an upstream mechanism for perception enhancement and electromagnetic scene exploration.
	
	Moreover, Figure~\ref{fig:beam_obs_diversity} further shows that beamforming naturally enables a region-wise calibration mechanism for wireless digital twins. Instead of calibrating the entire scene in a single monolithic optimization, the TURING BS can use a sequence of beams with different pointings to progressively focus on different spatial regions and complete local calibration in a divide-and-conquer manner. For each region, the corresponding local geometry, dominant scatterers, and material-related electromagnetic responses can be refined using region-targeted observations. The locally calibrated components can then be fused from local to global, thereby constructing a scene-level electromagnetic digital twin in a more efficient and scalable way. Such a beamforming-enabled local-to-global calibration strategy is expected to provide a more comprehensive environment model while reducing the difficulty of full-scene calibration in cluttered low-altitude scenarios.
	
}
\begin{figure*}[!t]
	\centering
	\color{black}
	\includegraphics[width=6in]{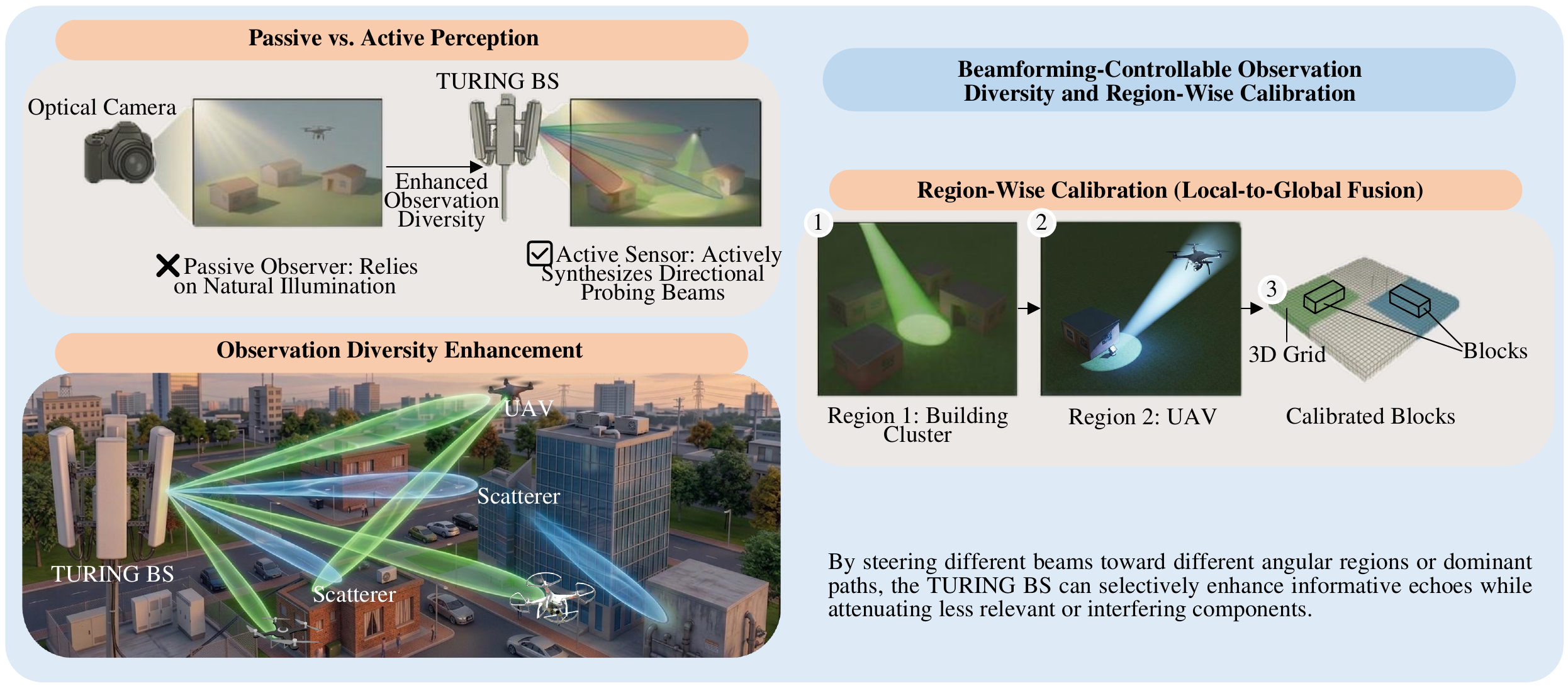}
	\caption{\color{black}Beamforming-controllable observation diversity and region-wise calibration for TURING. Compared with passive optical {perception}, a TURING BS can actively synthesize directional probing beams to improve observation diversity. By steering beams toward different angular regions and dominant propagation paths, the BS can selectively enhance informative echoes and support a local-to-global region-wise calibration process for scalable electromagnetic digital-twin construction.}
	\label{fig:beam_obs_diversity} 
\end{figure*}
\section{Challenges of TURING for Low-Altitude Economy}\label{sec_challenge} 

Several significant challenges arise when developing TURING BSs for low-altitude scenarios. These challenges come from two tightly coupled perspectives. On the one hand, TURING requires the system-level integration of communication, perception, and jamming, which raises fundamental challenges in multi-band processing, joint optimization, cross-functional trade-offs, and state estimation of unauthorized UAVs.
On the other hand, as discussed in Section~\ref{sec_NeRT}, the introduction of DRT/NeRT and inverse DRT/NeRT opens a new route toward clutter-aware and digital-twin-assisted perception, yet it also poses additional challenges for TURING in scene modeling, target modeling, inverse problem solving, model generalization, and data support.
Therefore, the challenges of TURING should be understood not only from the perspective of system realization, but also from the perspective of emerging TURING methodologies.
Table~\ref{tab:turing_challenges} summarizes the challenges of TURING for LAE.

\subsection{System-Level Challenges} 

\subsubsection{Joint Processing in Multi-Band} 

A critical limitation inherent in current JCJ systems stems from the unrealistic assumption that jamming signals and communication signals share the same frequency band.
This oversight leads to significant discrepancies between theoretical models and practical implementation, which have been largely overlooked in previous studies.
The communication frequencies for UAVs often fall within the ISM bands at $2.4$~GHz and $5.8$~GHz~\cite{ref_24_TIM_LAE_FreqBand}, whereas BSs always use licensed bands.
Therefore, the communication and jamming frequency bands do not overlap.
Without hardware modifications to existing BSs, it is not possible to effectively jam unauthorized UAVs using the current communication infrastructure.

To address this issue, the RF components of BSs must be capable of operating across multiple frequency bands simultaneously.
The antennas in existing BSs are typically optimized for the associated licensed frequency bands, which may result in poor performance when extended to ISM bands.
Some ultra wideband antennas may provide a solution to this problem~\cite{ref_23_APM_WidebandAnte, ref_20_APM_WidebandAnte}, but this would increase the complexity and cost of the BS hardware.
Therefore, hardware modifications should be carefully designed to balance cost and performance while ensuring future upgradability.

Beyond the hardware challenges, signal processing also presents significant hurdles.
Multi-band information fusion introduces a new dimension, namely the frequency band itself, alongside the traditional dimensions of space, time, and frequency, significantly increasing the complexity of fusion algorithms.
During perception, estimation results across different frequency bands may vary in resolution and accuracy. 
Lower frequency signals typically provide greater coverage and reliability, whereas higher frequency signals often provide finer resolution.
The challenge lies in effectively leveraging the complementarity of these signals while minimizing redundancy during fusion.

\begin{table*}[!t]
	\centering
	\color{black}
	\caption{\color{black}Summary of the challenges of TURING for low-altitude economy.}
	\label{tab:turing_challenges} 
	\renewcommand{\arraystretch}{1.15}
	\setlength{\tabcolsep}{4pt}
	\scriptsize
	\begin{tabularx}{\textwidth}{|p{2.7cm}|Y|Y|}
		\hline
		\multicolumn{3}{|l|}{\textbf{A. System-Level Challenges}} \\
		\hline
		\textbf{Aspect} & \textbf{Key Issue} & \textbf{Impact on TURING BSs} \\
		\hline
		Joint processing in multi-band
		& Communication for legitimate UAVs and countermeasures for unauthorized UAVs generally lie in different bands, requiring multi-band RF chains, shared/wideband antennas, and cross-band information fusion.
		& Increases hardware complexity, cost, and fusion difficulty; poor coordination across bands degrades communication, perception, and jamming performance. \\
		\hline
		Joint optimization of multiple variables
		& Communication, perception, and jamming are strongly coupled over space, time, frequency, energy, and computation. Large MIMO arrays and multi-band operation make the optimization problem highly coupled and large scale.
		& Efficient structure-aware optimization is needed; otherwise real-time TURING control becomes computationally prohibitive. \\
		\hline
		Estimation of unauthorized UAV states
		& Unauthorized UAVs are non-cooperative and may adopt anti-jamming or deceptive behaviors, so jamming effectiveness is difficult to evaluate by active {perception} alone.
		& TURING needs active plus passive {perception}, adaptive decision making, and a closed loop from {perception} to suppression. \\
		\hline		
		Joint trade-off across multiple dimensions
		& TURING must balance communication rate, jamming effectiveness, perception accuracy (e.g., CRLB), transmit power, deployment constraints, and separate/joint/cooperative designs.
		& Better perception or stronger jamming usually consumes more resources and may hurt communication, so the system must operate on a carefully managed performance{-}resource trade-off. \\
		\hline
		
		\multicolumn{3}{|l|}{\textbf{B. DRT/NeRT-Enabled Challenges}} \\
		\hline
		\textbf{Aspect} & \textbf{Key Issue} & \textbf{Impact on TURING BSs} \\
		\hline
		Clutter and scene modeling
		& DRT/NeRT can render dominant static clutter in a digital twin, but realistic low-altitude scenes contain vegetation, moving vehicles, birds, and other non-stationary scatterers that are hard to model accurately.
		& Incomplete scene models leave strong residual clutter and may mislead inverse inference, harming localization, tracking, and discrimination. \\
		\hline
		UAV/bird motion and target modeling
		& Reliable perception requires joint modeling of geometry, material, motion, and scattering behaviors. Existing models and public datasets are still limited, especially for UAV{-}bird coexistence.
		& Oversimplified target models may detect an aerial object but cannot reliably distinguish a UAV from a bird, which undermines selective countermeasures. \\
		\hline
		Physical interpretability and generalization of neural scattering models
		& Neural scattering models improve flexibility but still lack sufficient physical interpretability and strong cross-scene generalization.
		& A model calibrated in one environment may degrade after deployment elsewhere, limiting trustworthy large-scale rollout of TURING BSs. \\
		\hline
		Difficulty of inverse problem solving
		& Inverse NeRT involves strongly coupled latent variables and non-convex optimization under multipath, blockage, partial observability, noise, and calibration mismatch.
		& Slow or unstable inference is unsuitable for real-time UAV detection and tracking, and may lead to missed detection or mistargeted jamming. \\
		\hline
		Multi-modal assistance, benchmarks, and data support
		& Although RF, radar, vision, LiDAR, audio, and communication data are increasingly available, realistic joint datasets and standardized benchmarks for digital-twin-assisted TURING are still scarce.
		& This limits reproducibility, simulation-to-real validation, fair comparison, and deployment readiness of DRT/NeRT-based TURING methods. \\
		\hline
	\end{tabularx}
\end{table*}

\subsubsection{Joint Optimization of Multiple Variables}\label{sec_challenge_DataMod} 

TURING BS systems exhibit a complex interplay of resources, namely space, time, frequency, energy, and computation, across their communication, perception, and jamming functions. 
Optimizing beamforming for one function can inadvertently affect the performance of the others.
Thus, a joint optimization framework is essential to exploit task synergies and enhance overall system performance.  
A key challenge is how to exploit inherent problem structures, such as sparsity and channel characteristics, so as to reduce computational complexity and improve efficiency.

\begin{figure*}[!t]
	\centering
	\includegraphics[width=7in]{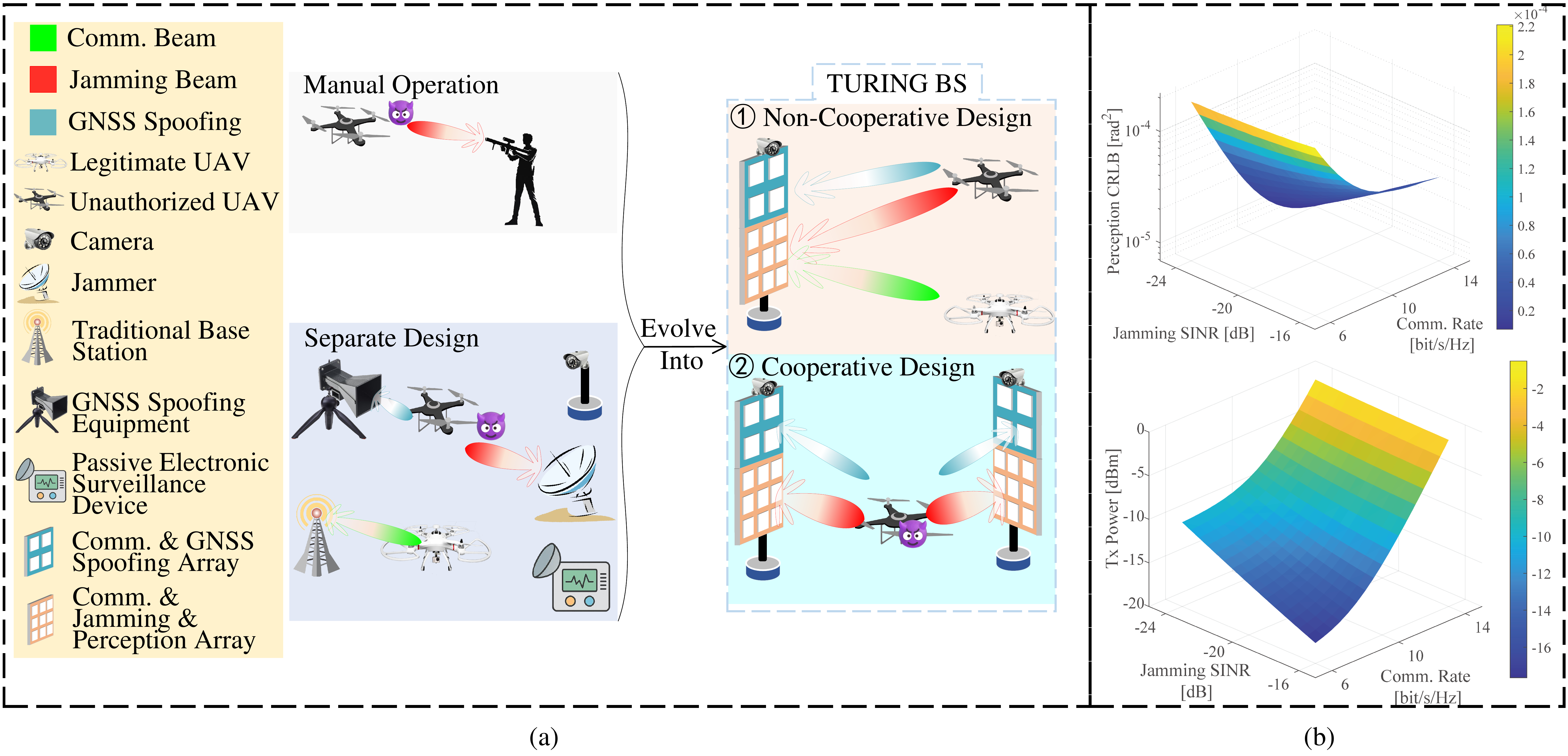}
	\caption{(a) Evolution from manual jamming systems and separate communication, perception, and jamming systems to the proposed multi-functional TURING BS;
		{(b) perception CRLB and transmit power versus the jamming-SINR and communication-rate thresholds.}
		``Comm. \& GNSS Spoofing Array" refers to adding GNSS spoofing capability to the existing 1~GHz$\sim$2~GHz communication array.
		``Comm. \& Jamming \& Perception Array" refers to adding jamming and perception capabilities to the existing communication array around 5.8~GHz.
		The TURING BS design involves balancing trade-offs among communication, perception, and jamming functions.
		{Within the simulated setting, stricter jamming-SINR and communication-rate requirements reduce the perception CRLB at the cost of higher transmit power.}
	}
	\label{fig_Sum} 
\end{figure*}
\subsubsection{Estimation of Unauthorized UAVs' States} 

The communication performance can be assessed through users' feedback, while the performance of perception can be evaluated using metrics like Cram\'er--Rao lower bound (CRLB).
However, assessing jamming effectiveness is challenging due to the non-cooperative nature of unauthorized UAVs.
Unauthorized UAVs with anti-jamming capability can even take advantage of the TURING BS's limitations for deception.
Therefore, in addition to active {perception}, passive {perception} is essential for determining unauthorized UAVs' states, thereby enabling the evaluation of jamming effectiveness.
A key open challenge is how to integrate passive {perception} and adaptive decision-making into a verifiable closed-loop countermeasure process.

\subsubsection{Joint Trade-off Across Multiple Dimensions} 

As illustrated in Figure~\ref{fig_Sum}(a), current UAV countermeasures primarily rely on ``Manual Operation", despite its relatively low efficiency~\cite{ref_AESM_CounterUAV}.
``Separate Design", with independent equipment, simplifies hardware development and deployment.
In contrast, TURING BS, using a unified array, provides higher integration gains but adds hardware complexity.
TURING BS can leverage existing BSs for wide airspace coverage, yet ``Manual Design" and ``Separate Design" remain essential in scenarios with limited or no network availability.
Moreover, the ``Cooperative Design" of TURING BS enables continuous and robust countermeasures through multi-BS collaboration, but demands more stringent BS synchronization and coordination.

The design of algorithms, hardware, and architectures for the TURING BS requires balancing three key functions.
Accurate estimation of target parameters demands high echo power.
Consequently, higher rate requirements for the legitimate UAVs and lower SINR constraints for unauthorized UAVs can lead to a lower CRLB, thereby enhancing perception performance.

{The introduction of jamming can affect communication performance through shared resources, imperfect isolation, or incidental interference.}
Therefore, new algorithms, hardware, and architectures are required to better exploit additional resources or strategically trade off communication performance for enhanced jamming capability.
The triple trade-off among communication, perception, and jamming is shown in Figure~\ref{fig_Sum}(b), whose specific parameters and optimization problem formulation are deferred to Section~\ref{sec_scheme}.
The TURING BS operates under constraints from limited resources, which are factored into the algorithms implementation. 
Optimal locations for TURING BS deployment are limited.
If the optimal location is unavailable, alternative sites should be selected, or existing conventional BSs should be upgraded to TURING BSs.
Although precise perception demands additional time and frequency resources, it can help prevent resource waste in communication and jamming.
For example, inaccurate localization of users or unauthorized UAVs may cause beam misalignment, leading to energy inefficiency, increased error rates, and ineffective jamming performance against unauthorized UAVs.

{\color{black}
	\subsection{DRT/NeRT-Related TURING Challenges} 
	
	\subsubsection{Clutter and Scene Modeling} 
	
	DRT/NeRT enables environmental geometry and material properties to be embedded into a wireless digital twin, allowing dominant static clutter echoes to be explicitly rendered in the forward process. 
	However, a major gap remains. Real low-altitude environments include not only static clutter but also vegetation, moving vehicles, birds, and other non-stationary scatterers. Wind-driven trees, dynamic background objects, and time-varying material responses are hard to capture with a stable digital twin. In addition, most inverse DRT/NeRT studies focus on channel modeling, localization, reconstruction, or controlled scenes, rather than clutter-aware UAV detection in realistic outdoor settings.
	
	If the scene model is incomplete or inaccurate, clutter rendering becomes biased, residuals remain strong, and inverse inference may wrongly attribute background mismatch to UAV-related parameters, harming localization, tracking, and discrimination.
	
	\subsubsection{UAV/Bird Motion and Target Modeling} 
	
	DRT/NeRT-enabled perception could model UAVs and other aerial objects as dynamic entities in a digital twin, jointly capturing geometry, material properties, and motion. With accurate models, TURING BSs could move beyond simple detection to infer position, shape, motion, and even object type, which is especially valuable for distinguishing LSS UAVs from birds and other confusing aerial targets.
	
	The main gap is that target modeling is still immature.
	Existing kinematic models capture only coarse trajectories, while the coupling between motion dynamics and neural or differentiable scattering models remains largely undeveloped for low-altitude TURING scenarios. UAVs and birds may look similar in coarse motion but differ in micro motion, body structure, rotor or wing dynamics, and scattering behavior. Meanwhile, public datasets that support such joint modeling remain scarce, particularly in realistic low-altitude environments where both coexist.
	
	For TURING, oversimplified target models may allow detection of an aerial object but not reliable discrimination between a UAV and a bird.
	This uncertainty can undermine communication support, warning, and jamming decisions, making accurate target modeling essential for safe and selective countermeasures.
	
	\subsubsection{Physical Interpretability and Generalization of Neural Scattering Models} 
	
	NeRT extends DRT by replacing handcrafted wave object interaction rules with learnable incident to outgoing wave transformations. This improves flexibility and scalability in complex environments with diverse materials, irregular objects, and complicated scattering behavior. It also enables calibrated object primitives to be reused across scenes in a plug-and-play digital-twin framework.
	
	The main limitation is that current neural scattering models still lack physical interpretability and strong generalization. Because the mapping is often represented by a neural network, it can serve as an effective surrogate without clearly revealing which scattering mechanisms are captured and which are missed.
	
	For TURING, this means a model trained or calibrated at one site may not remain reliable after deployment to another site, or even after moderate environmental changes. Such fragility is a serious issue for BS scale infrastructure that must operate continuously across urban, suburban, rural, and industrial settings. Therefore, the key challenge is not only achieving accuracy, but also improving interpretability for failure diagnosis and generalization for large scale deployment.
	
	\subsubsection{Difficulty of Inverse Problem Solving} 
	
	Inverse NeRT provides a framework in which real measurements are compared with rendered delay-Doppler-angle spectra, and the mismatch is minimized through backpropagation to infer scene parameters. This turns perception into inverse scene inference rather than a sequence of handcrafted detection stages.
	
	The challenge is that the inverse problem is inherently difficult. Optimization variables can include target positions, scatterer geometry, material properties, antenna parameters, and other latent factors, all of which are strongly coupled. The loss surface may be non-convex, ill conditioned, and sensitive to initialization. In cluttered low-altitude scenes with multi-path, blockage, and partial observability, different parameter combinations can produce similar observations. Noise, modeling mismatch, and calibration errors further reduce stability.
	{Phase-sensitive losses can vary sharply with sub-wavelength path changes, whereas magnitude/power losses may be smoother but less discriminative. Thus, the observation representation affects both the conditioning of inverse optimization and the scene information retained. For sparse-reflector scenes, Dirichlet Splatting employs a sliding Frank--Wolfe solver that combines variable projection and residual dual certificates to mitigate initialization sensitivity and sidelobe-induced local minima in coherent spectral inverse reconstruction~\cite{ref_DirichletSplat}.}
	
	For TURING, this means that slow or unstable inverse optimization may be challenging to apply in real-time UAV detection and tracking.
	At the same time, this computational burden should be viewed primarily as a practical deployment challenge rather than a fundamental limitation of the methodology.
	If inverse DRT/NeRT can provide clear advantages in physical consistency, clutter-aware modeling, and scene-level inference, then the additional computational cost may be justified, especially for offline calibration, digital-twin updating, or semi-real-time operation.
	Moreover, with continued advances in parallel hardware, dedicated accelerators, and algorithmic acceleration, some of the computational bottlenecks that currently hinder real-time deployment may become progressively less prohibitive.

	{The route should therefore be assessed by what a calibrated twin can provide before its current computational cost is counted against it. A physics-based twin is limited by scene fidelity and identifiability rather than by the expressive capacity of the model, and a representation that is fundamentally accuracy-limited would not be rescued by faster processors. Computation is, instead, the cost of approaching this limit, and that cost has been falling as accelerators and algorithmic methods improve; the recent history of deep learning, where accelerator performance made already expressive models practical at scale, is a familiar instance of this pattern~\cite{ref_LeCun_Nature2015,ref_Krizhevsky_NeurIPS2012}. Hardware progress alone does not remove the accuracy and identifiability limits, and calibration, scene freshness, and uncertainty propagation therefore remain separate requirements in the deployment stages below.}

	{Offline site calibration, periodic scene updates, and online target inference have different latency budgets. The reliability of time-critical TURING decisions depends on calibration accuracy, the freshness of scene updates, and the accuracy and latency of online inference.}
	{A stale or miscalibrated twin can bias inferred UAV position and the rendered channel; these errors can then alter beam placement, {perception} confidence, and incidental interference. An implementation therefore needs uncertainty propagation and a policy for withholding countermeasure action when confidence is inadequate.}
	In countermeasure settings, unreliable inference can cause missed detections, localization errors, or mistargeted jamming. Thus, practical use of inverse DRT/NeRT in TURING depends not only on expressive modeling, but also on optimization stability, computational efficiency, and robustness under imperfect real-world conditions.

	{A practical deployment can be organized into three stages. During site commissioning, scene geometry and visual or LiDAR priors are assembled, and antenna and RF-chain responses are calibrated against band-specific RF measurements. During operation, slowly changing scene geometry and material parameters are refreshed periodically, while target states are inferred from new RF measurements at a rate determined by scene dynamics and available computation. The inverse stage should update only parameters identifiable from the available observations and propagate state uncertainty to predicted channels and echoes. Implementation studies should report commissioning effort, scene-update time, online inference latency, state and channel errors, and their effects on beamforming and countermeasure decisions.}
	
	\subsubsection{Multi-Modal Assistance, Benchmarks, and Data Support} 
	
	Despite the growing availability of multi-modal and multi-band resources reviewed in Section~\ref{sec_TURING_work_data}, the current data ecosystem remains inadequate for DRT/NeRT-enabled TURING.
	
	Public datasets that jointly capture communication, perception, and countermeasure related signals in realistic low-altitude environments are still scarce. Datasets containing both UAVs and birds in realistic outdoor scenes are especially limited. Benchmarks for digital-twin-assisted perception, inverse rendering, scene generalization, and countermeasure oriented evaluation are also lacking. As a result, fair algorithm comparison, simulation-to-real assessment, and robustness verification remain difficult.
	
	This directly limits TURING development. Without suitable datasets and standardized benchmarks, DRT/NeRT based methods may look promising in isolated experiments but still lack reproducibility, robustness, and deployment readiness. Limited multi-modal supervision also weakens the use of visual priors and cross-modal consistency, making data support a foundational requirement rather than a secondary issue.}
\begin{figure*}[!t]
	\centering
	\color{black}
	\includegraphics[width=7in]{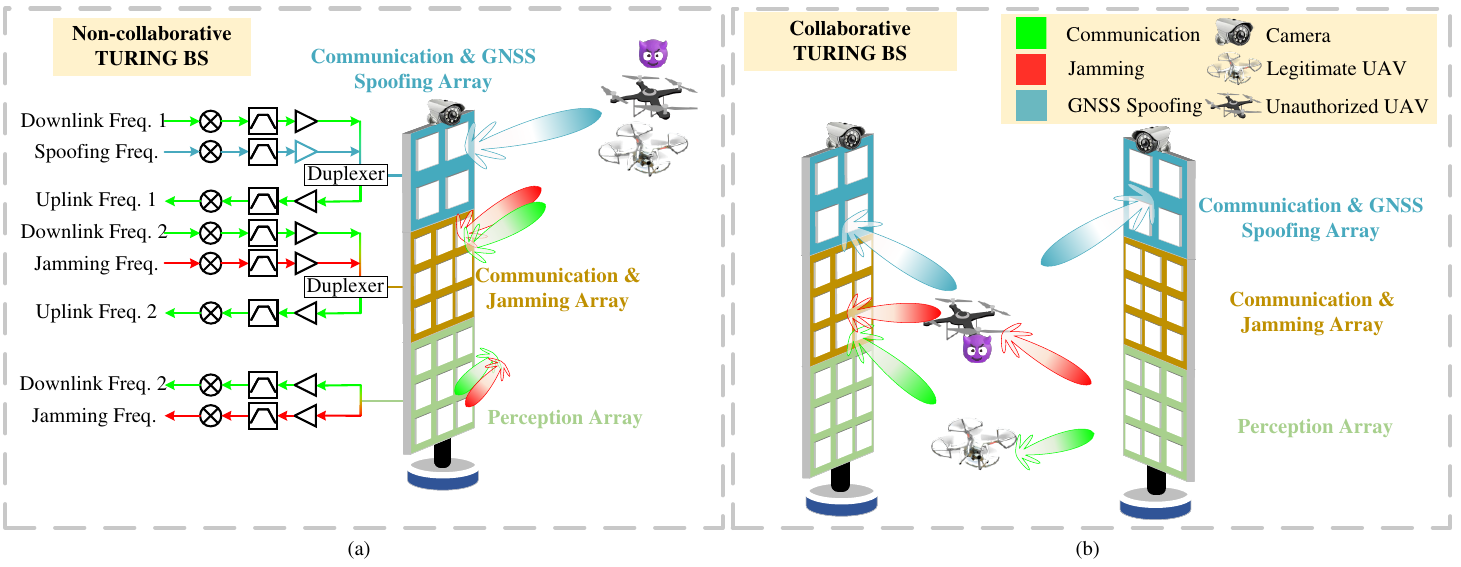}
	\caption{FDD TURING BSs enabled by wideband antennas:
		(a) non-collaborative TURING BS;
		(b) collaborative TURING BS.
		Each antenna element supports both communication and jamming (spoofing) frequency bands simultaneously, with separate RF chains dedicated to each function.
		{The shared aperture can reduce duplicated antenna panels and ease their geometric alignment; dedicated RF chains, filtering, isolation, synchronization, and band-specific calibration remain necessary.}}
	\label{fig_hardware} 
\end{figure*}	
\section{A Case Study of TURING: Wideband Antenna Enabled TURING Systems}\label{sec_scheme} 

Figure~\ref{fig_hardware} shows the conceived non-collaborative and collaborative frequency division duplexing (FDD) TURING BSs enabled by wideband antennas.
For the collaborative TURING BSs illustrated in Figure~\ref{fig_hardware}\,(b), the signals transmitted by one TURING BS can be received by another TURING BS, thereby enabling cooperative target perception.
	{This paper uses the non-collaborative TURING BS architecture in Figure~\ref{fig_hardware}\,(a) for an illustrative study of communication{-}perception{-}jamming coupling under LoS channels; the DRT/NeRT digital-twin framework provides the broader context for this numerical example.}
The communication \& jamming array simultaneously transmits downlink communication signals to legitimate UAVs and jamming signals to unauthorized UAVs.
TURING BSs can also be equipped with GNSS spoofing equipment to deceive unauthorized UAVs and misdirect them away from restricted areas.
A dedicated receive array is introduced to capture echo signals reflected from targets for perception purposes, and it also supports passive electronic surveillance functionalities.
In addition, during the uplink phase, the same communication \& jamming array and communication \& GNSS spoofing array also receive uplink communication signals transmitted by legitimate UAVs.

{In a possible implementation, the radiating aperture can be shared after appropriate BS hardware upgrades, while each band retains its own RF chain and filtering.
{Aperture sharing therefore requires an RF-chain design that addresses band filtering, duplexing and isolation, receiver desensitization, power-amplifier linearity, passive intermodulation, mutual coupling, out-of-band emission and equivalent isotropically radiated power (EIRP), synchronization, and cross-band calibration. These requirements are outside the idealized simulation. Sharing one radiating panel can reduce duplicated antenna hardware and installation space. Its elements provide a common mechanical reference for communication and countermeasure beams, which can reduce the geometric alignment work required by separate panels. Frequency-dependent antenna responses and separate RF chains still require calibration and isolation.}}
Since the frequency bands used by the BS for communication differ from those used by unauthorized UAVs, we modify the RF components following the transceiver antennas to enhance jamming and spoofing capabilities.
Specifically, we select a BS operating at a frequency band close to, but slightly higher than, that of the unauthorized UAVs.
This approach enables the BS to perform TURING while reducing the requirements for wideband antenna design~\cite{ref_23_APM_WidebandAnte, ref_20_APM_WidebandAnte}. 
Additionally, this approach ensures that the antenna spacing remains below half the wavelength corresponding to the unauthorized UAVs' operating frequency, effectively suppressing the formation of grating lobes.
{Motivated by UAV links operating in the ISM bands, particularly at $2.4$~GHz and $5.8$~GHz~\cite{ref_24_TIM_LAE_FreqBand},} this section considers a BS operating in the U6G band (centered at $6.8$~GHz) to jam unauthorized UAVs in the $5.8$~GHz band.
The existing GNSS frequencies are mostly between 1~GHz and 2~GHz, and therefore in this paper, the spoofing RF chain shares the antenna with the 5G n1 band (centered at 2.1~GHz).

{The communication and countermeasure bands may share a geometric scene prior, but band-specific visibility, diffraction, material response, target radar cross section (RCS), and antenna pattern still require separate modeling and calibration. Neither a common geometry nor a common antenna aperture implies identical channels across bands. Any active countermeasure would additionally require competent authorization, limits on incidental interference and emissions, confidence thresholds before action, a fail-safe stop mechanism, and auditable event records. The simulated SINR reduction is a technical design metric, not evidence of permission to deploy or of operational effectiveness against all UAVs.}

\subsection{Closed Loop TURING Operation} 

{The following description outlines a prospective closed-loop TURING operation, which is conceptually distinct from the numerical implementation in Section~\ref{sec_ToyModel}.}

{In a future deployment, inverse DRT/NeRT could use RF measurements and available scene priors to estimate the states of legitimate and unauthorized UAVs. Based on these estimates, forward DRT/NeRT could predict band-specific channels and echoes for subsequent communication, perception, and authorized countermeasure decisions. New observations could then be incorporated to update the digital twin, forming a measurement-to-estimation-to-decision feedback loop.}

{The simplified numerical case study in Section~\ref{sec_ToyModel} does not implement this forward/inverse DRT/NeRT workflow or its sequential updates. Instead, it directly specifies the simulated UAV positions, constructs analytical line-of-sight channels, and evaluates the coupling among communication requirements, jamming constraints, transmit power, and angular perception bounds under several zero-forcing beamforming schemes. Accordingly, the numerical results should not be interpreted as evidence of DRT/NeRT-based estimation accuracy, channel-prediction improvement, or closed-loop performance gains.}

{After the state-estimation and channel-prediction steps above}, the system enters a closed loop TURING operation stage.
Communication signals are transmitted to serve legitimate UAVs, while jamming signals are transmitted to suppress unauthorized UAVs.
{Under the assumed ideal band separation,} the jamming signal falls outside the passband of legitimate UAVs, and the communication signal falls outside the passband of unauthorized UAVs, {so each band is modeled without interference from the other. In practice, finite receiver selectivity, spurious emissions, and users in adjacent bands require additional filtering, isolation, and interference control.}
{\color{black}Meanwhile, the echoes of the transmitted signals, together with available {perception} observations, are used to continuously refine the states of both legitimate UAVs and unauthorized UAVs. In practice, such auxiliary observations may come from cameras, passive electronic surveillance, or user/network feedback when available. These heterogeneous information sources do not replace the RF/digital-twin loop, but rather provide semantic, geometric, or behavioral side information for state refinement. The updated state estimates are then further fed back to communication and jamming beamforming design.}

Under this closed loop operation, the echoes of both communication and jamming signals carry perception related parameters associated with both legitimate UAVs and unauthorized UAVs, introducing an interdependence that complicates the perception process.
While the communication and jamming signals can be designed independently, they jointly affect the final parameter estimation accuracy. 
Furthermore, the BS's finite transmit power constrains the power allocation between the two signals, resulting in an inherent trade-off between communication and jamming functions.

{\color{black}
	\subsection{A Simplified Model of Communication-Perception-Jamming Coupling}\label{sec_ToyModel} 
	
	To make the relation among communication, perception and countermeasure functions explicit, in this section, we consider a simplified model of a TURING system consisting of small numbers of legitimate and unauthorized UAVs. In this sense, the DRT/NeRT framework introduced in Section~\ref{sec_NeRT} should be understood as an upstream perception and initialization layer, whereas the simplified model below focuses on the downstream communication-perception-jamming trade-off under simplified channel assumptions.
	
	The superscript ``(J)" denotes the jamming frequency band used by the BS, while ``(C)" indicates the communication band.
	The subscript ``u" refers to unauthorized UAVs, and ``l" refers to legitimate UAVs.
	In the communication band, let $\mathbf{H}^{\mathrm{(C)}}_{\mathrm{l}}$ denote the channels between the legitimate UAVs and the BS, and let $\mathbf{H}^{\mathrm{(C)}}$ denote the channels between all UAVs, i.e., both legitimate and unauthorized UAVs, and the BS. In the jamming band, let $\mathbf{H}^{\mathrm{(J)}}_{\mathrm{u}}$ denote the channels between the unauthorized UAVs and the BS, and let $\mathbf{H}^{\mathrm{(J)}}$ denote the channels between all UAVs and the BS. Moreover, $\mathbf{F}^{\mathrm{(C)}}$ and $\mathbf{F}^{\mathrm{(J)}}$ denote the communication beamformer and the jamming beamformer, respectively, whereas $\mathbf{F}$ represents both the communication beamformer matrix and the jamming beamformer matrix. Furthermore, identical rate constraints are imposed on all legitimate UAVs, and identical SINR constraints are imposed on all unauthorized UAVs.
	
	\begin{table*}[!t]
		\caption{System parameters and beamforming schemes.}
		\label{tab_params_schemes}
		\centering
		\small
		\begin{tabular}{|c|c|c|c|}
			\hline
			\multicolumn{2}{|c|}{\textbf{System Parameters}} & \multicolumn{2}{c|}{\textbf{Beamforming Schemes}} \\ \hline
			\textbf{Description} & \textbf{Symbol and Value} & \textbf{Scheme} & \textbf{Implementation Method} \\ \hline
			
			Tx Antennas & $N^{\text{(C)}}_{\text{tx}} = N^{\text{(J)}}_{\text{tx}}=N_{\text{tx}}=128$ & \multirow{2}{*}{{Scheme 1}} & $\mathbf{F}^{\text{(J)}} = (\mathbf{H}^{\text{(J)}})^{\dagger}\mathbf{\Lambda}^{\text{(J)}}$ \\ \cline{1-2} 
			
			Rx Antennas & $N^{\text{(C)}}_{\text{rx}} = N^{\text{(J)}}_{\text{rx}}=N_{\text{rx}}=128$ &  & $\mathbf{F}^{\text{(C)}} = (\mathbf{H}^{\text{(C)}})^{\dagger}\mathbf{\Lambda}^{\text{(C)}}$ \\ \hline
			
			Communication Carrier Frequency & $f^{\text{(C)}}_c = 6.8$ GHz & \multirow{2}{*}{{Scheme 2}} & $\mathbf{F}^{\text{(J)}} = (\mathbf{H}^{\text{(J)}})^{\dagger}\mathbf{\Lambda}^{\text{(J)}}$ \\ \cline{1-2}
			
			Jamming Carrier Frequency & $f^{\text{(J)}}_c = 5.8$ GHz &  & $\mathbf{F}^{\text{(C)}} = (\mathbf{H}^{\text{(C)}}_{\text{l}})^{\dagger}\mathbf{\Lambda}^{\text{(C)}}_{\text{l}}$ \\ \hline
			
			Communication Bandwidth & $B^{\text{(C)}} = 1$ MHz & \multirow{2}{*}{{Scheme 3}} & $\mathbf{F}^{\text{(J)}} = (\mathbf{H}^{\text{(J)}}_{\text{u}})^{\dagger}\mathbf{\Lambda}^{\text{(J)}}_{\text{u}}$ \\ \cline{1-2}
			
			Jamming Bandwidth & $B^{\text{(J)}} = 1 $ MHz &  & $\mathbf{F}^{\text{(C)}} = (\mathbf{H}^{\text{(C)}})^{\dagger}\mathbf{\Lambda}^{\text{(C)}}$ \\ \hline
			
			Legitimate UAV Distance, Unauthorized UAV Distance & $r_{\text{l}}, r_{\text{u}} = 100 \sim 400$ m & \multirow{2}{*}{{Scheme 4}} & $\mathbf{F}^{\text{(J)}} = (\mathbf{H}^{\text{(J)}}_\text{u})^{\dagger}\mathbf{\Lambda}^{\text{(J)}}_\text{u}$ \\ \cline{1-2}
			
			Legitimate UAV Angle, Unauthorized UAV Angle & $\theta_{\text{l}}, \theta_{\text{u}} = -60^\circ \sim 60^\circ$ &  & $\mathbf{F}^{\text{(C)}} = (\mathbf{H}^{\text{(C)}}_{\text{l}})^{\dagger}\mathbf{\Lambda}^{\text{(C)}}_{\text{l}}$ \\ \hline
			
			SINR Threshold for Unauthorized UAV & SINR$_{\text{th}} = -20$ dB & \multirow{2}{*}{{Scheme 5}} & $\mathbf{F}^{\text{(J)}} = \sqrt{2}(\mathbf{H}^{\text{(J)}}_\text{u})^{\dagger}\mathbf{\Lambda}^{\text{(J)}}_\text{u}$ \\ \cline{1-2}
			
			Rate Threshold for Legitimate UAV & $R_{\text{th}} = 10$ bits/s/Hz &  & $\mathbf{F}^{\text{(C)}} = \sqrt{2}(\mathbf{H}^{\text{(C)}}_{\text{l}})^{\dagger}\mathbf{\Lambda}^{\text{(C)}}_{\text{l}}$ \\ \hline
			
			Number of Legitimate UAVs & $N_{\text{l}} = 2$ &  &  \\ 
			
			Number of Unauthorized UAVs & $N_{\text{u}} = 2$ &  &  \\ \hline
			
		\end{tabular}
	\end{table*}
	
	In principle, the coupled TURING design can be formulated in at least two natural ways. One is to minimize the {perception} error metric, represented here by the CRLB, under a total transmit power budget while guaranteeing the communication requirements of legitimate UAVs and the suppression requirements of unauthorized UAVs. The other is to minimize the total transmit power under a prescribed {perception} accuracy requirement together with the same communication and jamming constraints. These two formulations can be written as
	\begin{equation}\begin{aligned}
		\arg \mathop {\min }\limits_{\mathbf{F}}\  &{\overline{\mathrm{CRLB}}_{\theta}(\mathbf F)}, \hfill \\
		{\text{s}}{\text{.t}}{\text{. }}&{P_{\mathrm C}(\mathbf F)+P_{\mathrm J}(\mathbf F)} \leqslant {P_{{\text{th}}}}, \hfill \\
		&{\mathrm{SINR}_n(\mathbf F)} \leqslant {\text{SINR}_{{\text{th}}}},\;n = 1, \ldots ,{N_{\text{u}}}, \hfill \\
		&{R_m(\mathbf F)} \geqslant {R_{{\text{th}}}},\;m = 1, \ldots ,{N_{\text{l}}},
	\end{aligned}\label{eq:crlb_minimization}\end{equation}
	and 
	\begin{equation}\begin{aligned}
		\arg \mathop {\min }\limits_{\mathbf{F}}\ & {P_{\mathrm C}(\mathbf F)+P_{\mathrm J}(\mathbf F)}, \hfill \\
		{\text{s}}{\text{.t}}{\text{. }}\ &{\overline{\mathrm{CRLB}}_{\theta}(\mathbf F)} \leqslant {\text{CRLB}_{{\text{th}}}}, \hfill \\
		&{\mathrm{SINR}_n(\mathbf F)} \leqslant {\text{SINR}_{{\text{th}}}},\;n = 1, \ldots ,{N_{\text{u}}}, \hfill \\
		&{R_m(\mathbf F)} \geqslant {R_{{\text{th}}}},\;m = 1, \ldots ,{N_{\text{l}}}.
	\end{aligned}\label{eq:power_minimization}\end{equation}
	{Here $\mathbf F=\{\mathbf F^{(\mathrm C)},\mathbf F^{(\mathrm J)}\}$ is the design variable, and the quantities in both formulations are functions of $\mathbf F$: the per-band transmit powers are $P_b(\mathbf F)=\|\mathbf F^{(b)}\|_{\mathrm F}^{2}$ for $b\in\{\mathrm C,\mathrm J\}$, the mean angular bound $\overline{\mathrm{CRLB}}_{\theta}(\mathbf F)$ is defined below from the conditional Fisher information matrix (FIM), and $\mathrm{SINR}_n(\mathbf F)$ and $R_m(\mathbf F)$ follow from the corresponding channels.}
	{\color{black}However, directly solving the above formulations is still complicated, and more importantly it may obscure the key coupling engineering insight that we would like to highlight in this section. Therefore, we describe the same trade-off in the bicriteria form below and evaluate it with the widely adopted zero-forcing precoding structure, which satisfies the rate and SINR constraints in a simple engineering manner, so as to obtain an initial view of how communication and jamming jointly affect perception:
	\begin{equation}\begin{aligned}
		\mathop{\mathrm{minimize}}_{\mathbf F}\quad&
		\left(\overline{\mathrm{CRLB}}_{\theta}(\mathbf F),\,
		P_{\mathrm C}(\mathbf F)+P_{\mathrm J}(\mathbf F)\right),\\
		\mathrm{subject\ to}\quad&
		\mathrm{SINR}_n\leq\mathrm{SINR}_{\mathrm{th}},\quad n=1,\ldots,N_{\mathrm u},\\
		& R_m\geq R_{\mathrm{th}},\quad m=1,\ldots,N_{\mathrm l}.
	\end{aligned}\label{eq:bicriteria_tradeoff}\end{equation}
	The two objectives have different units; no weighting parameter or unique optimizer is claimed. The five zero-forcing (ZF) schemes in Table~\ref{tab_params_schemes} are illustrative designs used to examine the trade-off, rather than solutions proven globally optimal or Pareto optimal. The general formulations above remain open; structural large-scale optimization over the beamformers is revisited in Section~\ref{sec_future}.}}

Furthermore, we assume a narrowband system, where both legitimate UAVs and unauthorized UAVs are equipped with a single antenna.
While the analysis in this paper focuses on a narrowband scenario, the proposed methodology remains applicable to wideband systems, as a wideband orthogonal frequency-division multiplexing (OFDM) system can be effectively treated as a collection of narrowband subchannels.
The specific parameter settings are shown in Table \ref{tab_params_schemes}.
Unless otherwise specified, the parameters in Table \ref{tab_params_schemes} are the default values.
The noise power spectral density is set to $-174$ dBm/Hz~\cite{ref_LZR_JSAC}.
In the absence of external interference, the signal power from the rogue operator to the unauthorized UAV is configured to achieve a 10~dB SNR at the unauthorized UAV.
``tx" and ``rx" denote ``transmit" and ``receive", respectively.
We consider five beamforming schemes (Schemes 1 to 5) as shown in Table~\ref{tab_params_schemes}.
Here $\boldsymbol{\Lambda}$ is a diagonal matrix designed to satisfy the rate constraints of the legitimate UAVs and the SINR constraints of the unauthorized UAVs, and $\dag$ denotes the pseudoinverse operator. 
For simplicity, the diagonal elements of $\boldsymbol{\Lambda}$ are identical.
All channels are assumed to consist of line-of-sight (LoS) paths only, characterized by large-scale fading gains and steering vectors.
The values of $r_{\text{u}}$ and $r_{\text{l}}$ are the same in the paper.
	{The simulation assumes a nominal target radar cross section of $0.01$~m$^2$ for the echo strength and omits environmental clutter and multipath. Each band uses $N_{\rm pilot}=100$ independent complex Gaussian pilot symbols, known at the BS, with unit symbol covariance. The receive bands have independent circular complex Gaussian noise, whose per-sample physical variance $\sigma_b^2$ follows from the stated noise density and bandwidth. The total transmit power is $P_{\rm J}+P_{\rm C}=\|\mathbf F^{(\rm J)}\|_F^2+\|\mathbf F^{(\rm C)}\|_F^2$ in watts, and the corresponding value in dBm is $10\log_{10}[(P_{\rm J}+P_{\rm C})/(1\,\mathrm{mW})]$.

	For band $b\in\{\mathrm J,\mathrm C\}$, the transmitted pilot block and received echo are
	\begin{equation}
	\mathbf X_b=\mathbf F^{(b)}\mathbf S_b,\qquad
	\mathbf Y_b=\sum_{k=1}^{N_{\rm u}+N_{\rm l}}\beta_{b,k}
	\mathbf a_{r,b}(\theta_k)\mathbf a_{t,b}^{\mathrm H}(\theta_k)
	\mathbf X_b+\mathbf W_b,
	\label{eq:case_echo}
	\end{equation}
	where $\mathbf a_{r,b}$ and $\mathbf a_{t,b}$ are the receive and transmit array responses. The unknown complex coefficient $\beta_{b,k}$ includes the two-way range loss, nominal RCS-dependent echo magnitude, and a realization-specific phase. The receive-noise entries are independent with distribution $\mathcal{CN}(0,\sigma_b^2)$.

	The geometric parameters of interest are the angles of departure $\boldsymbol\theta=(\theta_1,\ldots,\theta_{N_{\rm l}+N_{\rm u}})^{\mathrm T}$. The unknown complex echo coefficients in both bands are nuisance parameters, even though the nominal RCS is fixed for data generation. Let $\boldsymbol\xi$ contain their real and imaginary parts and let $\mathbf D_b$ collect the derivatives of the vectorized noise-free receive mean with respect to the real parameter vector $(\boldsymbol\theta,\boldsymbol\xi)$. Conditional on one realization of the pilots and channel phases, the receive-noise-expected Fisher information matrix is
	\begin{equation}
	\mathbf J=\sum_{b\in\{\rm J,C\}}\frac{2}{\sigma_b^2}\operatorname{Re}(\mathbf D_b^{\mathrm H}\mathbf D_b),
	\label{eq:conditional_fim}
	\end{equation}
	where the independent bands contribute additively. Partitioning $\mathbf J$ into angle and nuisance blocks gives $\mathbf J_{\theta|\xi}=\mathbf J_{\theta\theta}-\mathbf J_{\theta\xi}\mathbf J_{\xi\xi}^{-1}\mathbf J_{\xi\theta}$. The reported per-target angular CRLBs are the diagonal entries of $\mathbf J_{\theta|\xi}^{-1}$ in rad$^2$. We first take the expectation over receive noise to form $\mathbf J$, then invert for each fixed pilot and phase realization, average the $N_{\rm l}+N_{\rm u}$ target bounds, and finally average over 1000 independently redrawn pilot and phase realizations. Angles remain fixed in each parameter sweep; only Fig.~\ref{fig_bar} redraws the $N_{\rm l}+N_{\rm u}$ angles for each realization with pairwise separation above $10^\circ$.}

\subsection{Performance Evaluations} 

\begin{figure*}[!t]
	\centering
	\color{black}
	
	\subfloat[]{\includegraphics[width=0.31\textwidth]{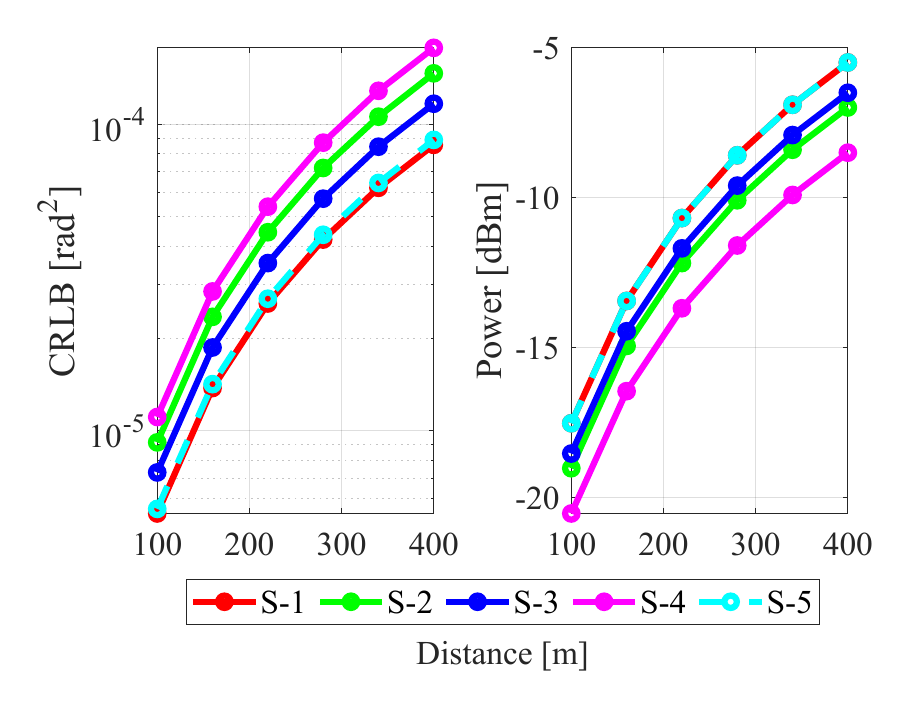}\label{fig_distance}}
	\hfill
	\subfloat[]{\includegraphics[width=0.31\textwidth]{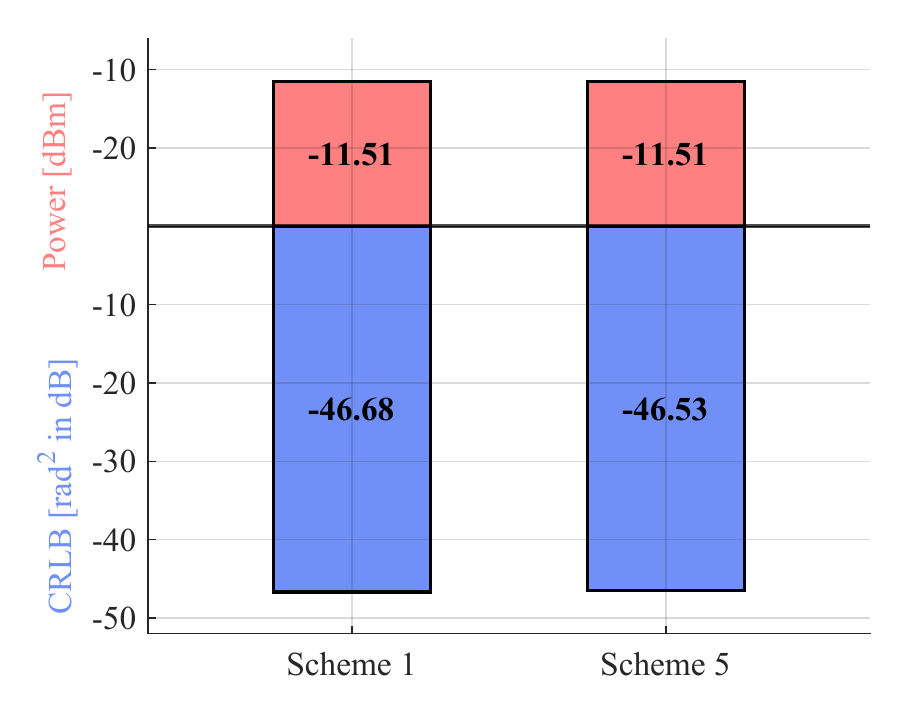}\label{fig_bar}}
	\hfill
	\subfloat[]{\includegraphics[width=0.31\textwidth]{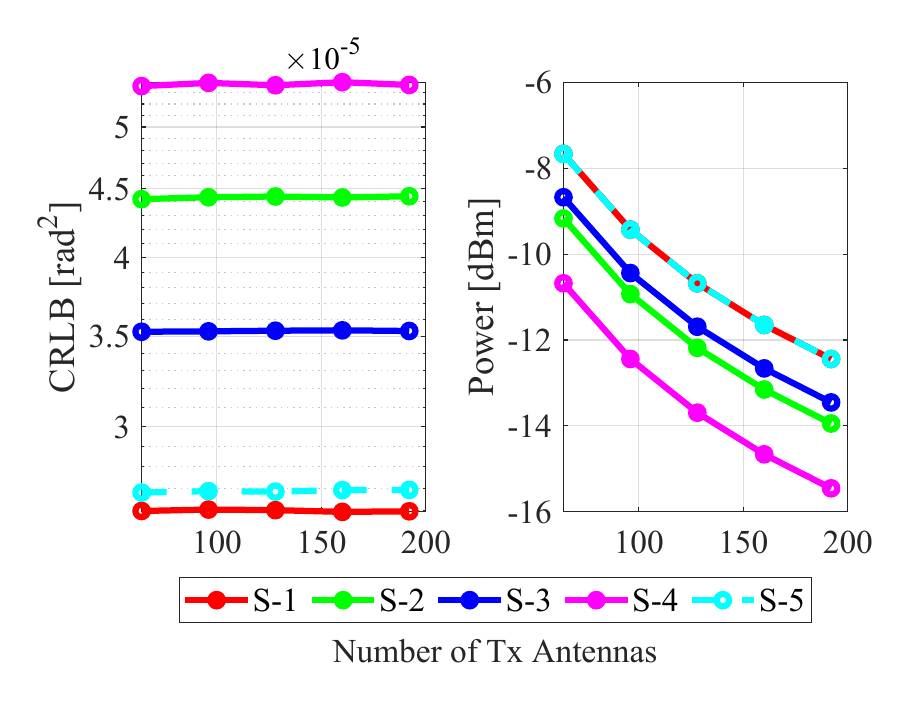}\label{fig_tx}}
	
	\vspace{1mm}
	
	\subfloat[]{\includegraphics[width=0.31\textwidth]{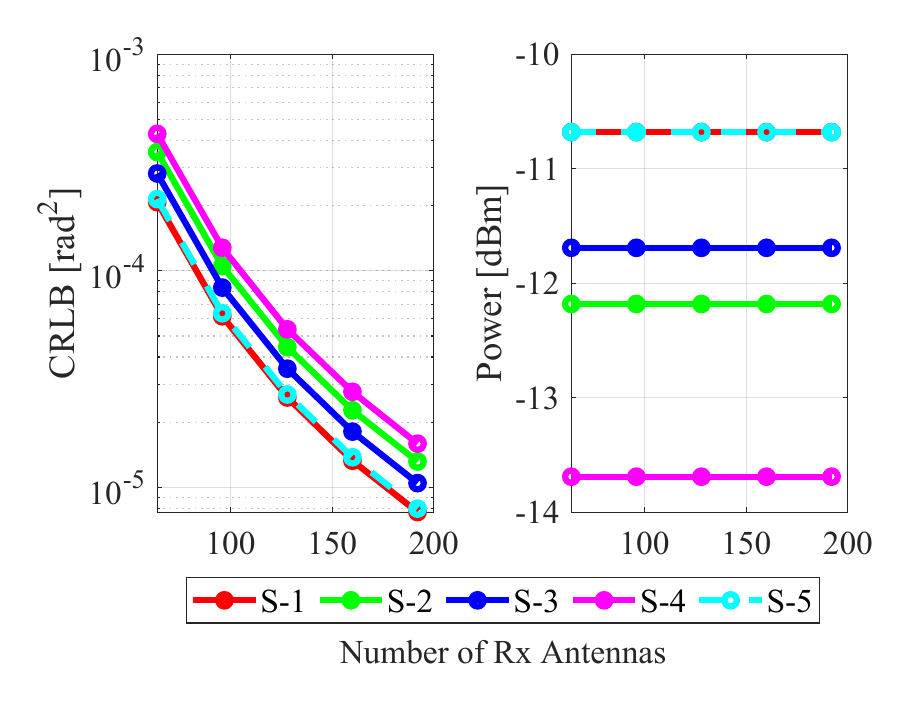}\label{fig_rx}}
	\hfill
	\subfloat[]{\includegraphics[width=0.31\textwidth]{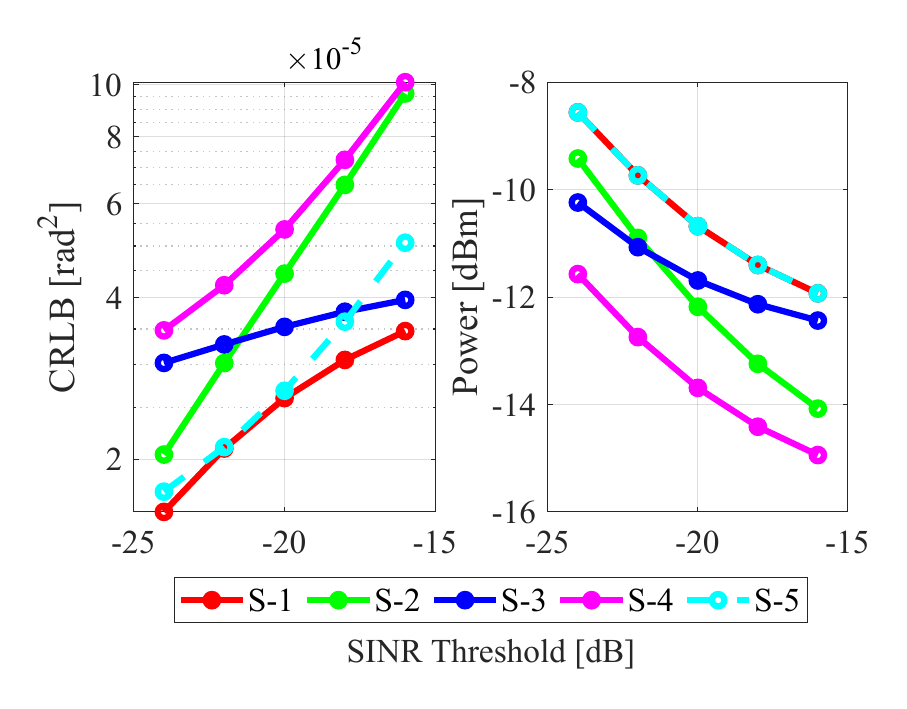}\label{fig_sinr}}
	\hfill
	\subfloat[]{\includegraphics[width=0.31\textwidth]{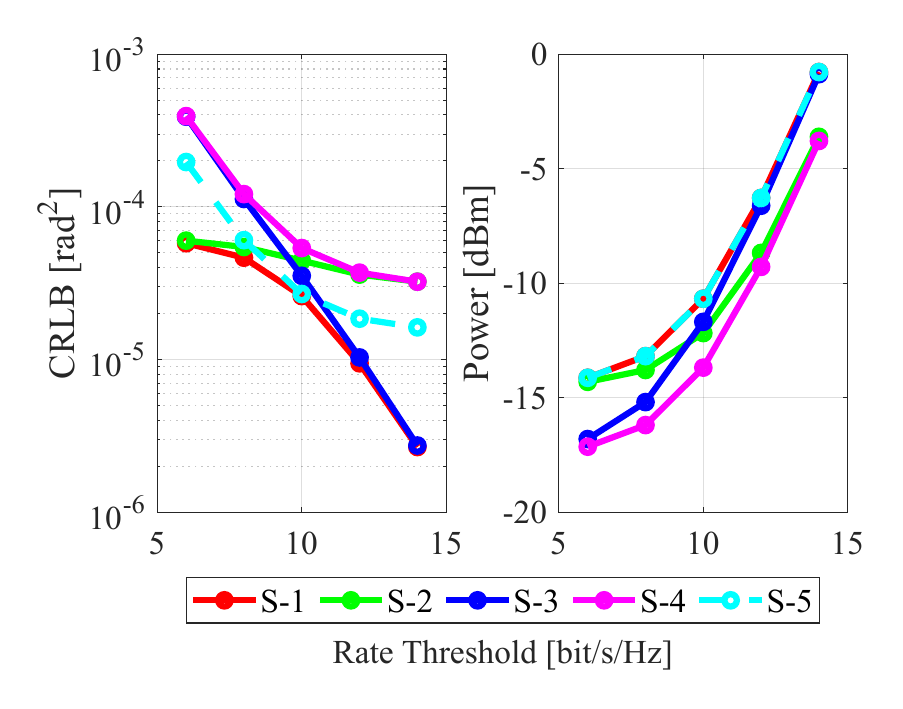}\label{fig_rate}}
	
	\caption{
		CRLB and transmit power performance under different system configurations:
		(a) relationship between CRLB and distance, as well as between transmit power and distance, where $r_{\text{l}}=r_{\text{u}}$;
		{(b) comparison between Schemes 1 and 5 at 200~m for all $N_{\rm l}+N_{\rm u}$ targets, with angles independently redrawn within $[-60^\circ,60^\circ]$ and separated by more than $10^\circ$ in each of 1000 realizations; the upper power bars and lower CRLB bars use separately relabeled scales, and their annotations give the physical values;}
		(c) relationship between CRLB and $N_{\text{tx}}$, as well as between transmit power and $N_{\text{tx}}$;
		(d) relationship between CRLB and $N_{\text{rx}}$, as well as between transmit power and $N_{\text{rx}}$;
		(e) relationship between CRLB and $\text{SINR}_{\text{th}}$, as well as between transmit power and $\text{SINR}_{\text{th}}$;
		(f) relationship between CRLB and $R_{\text{th}}$, as well as between transmit power and $R_{\text{th}}$.
	}
	\label{fig_sim1} 
\end{figure*}

Based on the above simplified model and the corresponding zero-forcing-based beamforming design, we next provide numerical results to illustrate the trade-off among communication, jamming/countermeasure, and perception.{\footnote{Simulation codes will be made available upon acceptance.}}
Schemes~1 through 5 are designed to investigate whether using signals intended for legitimate UAV communication to perceive unauthorized UAVs, or using jamming signals targeting unauthorized UAVs to perceive legitimate UAVs, can be more effective than relying solely on communication signals for legitimate UAV perception and solely on jamming signals for unauthorized UAV perception.
Scheme~5 is introduced to compare Scheme~1 and Scheme~4 under the same transmit power conditions.
Schemes~1 to 4 satisfy both the rate and SINR constraints for the legitimate UAVs and unauthorized UAVs.
In Scheme~5, the rate achieved by the legitimate UAVs is slightly higher than the rate thresholds in Schemes~1 to 4, and the SINR at the unauthorized UAVs is slightly lower than the SINR thresholds in Schemes~1 to 4.

{In Figure~\ref{fig_distance}, the higher-power schemes generally achieve a lower angular CRLB at a fixed target distance. Scheme~4 uses less power than Scheme~1 at the cost of a higher CRLB, whereas Scheme~5 achieves nearly the same CRLB and total transmit power as Scheme~1 under the baseline rate and SINR thresholds.}
{Figure~\ref{fig_bar} further illustrates this comparison at 200~m with randomized target angles. The mean total powers of Schemes~1 and 5 are $-11.508$ and $-11.509$~dBm, and their mean angular CRLBs are $-48.788$ and $-48.641$~dB relative to 1~rad$^2$, respectively. At these nearly matched {perception} and power levels, Scheme~5 achieves a lower unauthorized-UAV SINR of approximately $-23.0$~dB and a higher legitimate-UAV rate of approximately $11.0$~bits/s/Hz. Its target-specific beamformers therefore provide an attractive operating point in this benchmark.}
{Compared with Scheme~4, Scheme~5 increases the transmit power by $3$~dB and approximately halves the mean angular CRLB.}

Figure~\ref{fig_tx} shows that increasing the number of transmit antennas does not improve the targets' perception accuracy.
However, as the number of transmit antennas increases, the beam narrows, reducing the energy wasted in the sidelobes, thereby allowing lower transmit power.
Although a higher number of antennas implies more power-intensive RF chains, the counter-intuitive observation of lower power consumption in this case arises from the fact that our simulation does not account for the static power consumption of the RF chains, as this factor does not affect the performance comparison.
Figure~\ref{fig_rx} demonstrates that increasing the number of receive antennas does not affect the transmit power (as expected), but it reduces the CRLB.
This reduction is due to the enhanced perception resolution and improved SINR afforded by more receive antennas and multi-channel observation.

In Figure~\ref{fig_sinr}, at low SINR thresholds, the CRLBs of Schemes~3 and 4 are close, as are those of Schemes~1 and 2.
At high SINR thresholds, the CRLBs of Schemes~2 and 4 are close, as are those of Schemes~1 and 3.
This behavior arises because, at low SINR thresholds, the jamming echo contributes more significantly to the CRLB, whereas at high SINR thresholds, the communication echo becomes the dominant contributor.

In Figure~\ref{fig_rate}, at high rate thresholds, Schemes~2 and 4 are close, as are those of Schemes~1 and 3.
At low rate thresholds, Schemes~3 and 4 are close, as are those of Schemes~1 and 2.
This is because, at high rate thresholds, the communication echo has a greater impact on the CRLB, while at low rate thresholds, the jamming echo contributes more to the CRLB.

The CRLB performance of Scheme~1 and Scheme~5 in Figures~\ref{fig_distance}, \ref{fig_tx}, and \ref{fig_rx} is similar.
{In the simulated sweeps, Schemes~1 and 5 have close CRLBs near $\text{SINR}_{\text{th}}=-22$ to $-20$~dB in Figure~\ref{fig_sinr} and near $R_{\text{th}}=10$~bits/s/Hz in Figure~\ref{fig_rate}.}
{For Scheme~5, varying the SINR threshold mainly changes the unauthorized-UAV CRLB, whereas varying the rate threshold mainly changes the legitimate-UAV CRLB.}
Since the CRLB performance shown in Figure~\ref{fig_sim1} denotes the average performance for both unauthorized UAVs and legitimate UAVs, Scheme~5 in Figure~\ref{fig_sinr} is hindered by the legitimate UAVs' CRLBs, and Scheme~5 in Figure~\ref{fig_rate} is hindered by the unauthorized UAVs' CRLBs.

{Across the rate and SINR sweeps, the relative {perception} performance therefore depends on how the communication and jamming echoes contribute to the target-averaged CRLB.}
{When the {perception} bounds are close, Scheme~5 offers additional communication-rate and jamming-SINR benefits at nearly the same transmit power.}
Moreover, Figure~\ref{fig_Sum}(b) summarizes the trade-off obtained by varying the SINR constraint for unauthorized UAVs and the rate constraint for legitimate UAVs in the {bicriteria case study}. Stricter communication and jamming requirements lead to different transmit powers, and the resulting power allocation further determines the CRLB.

{\color{black}
	\section{Open Problems and Future Directions}\label{sec_future} 
	
	This section discusses several open problems and future directions for TURING. Some of them naturally extend the system-level issues discussed earlier, such as multi-band co-design, large-scale optimization, closed-loop state estimation, and multi-BS cooperation. Others are more specifically motivated by the DRT/NeRT-enabled methodology introduced in Section~\ref{sec_NeRT}, including clutter and scene modeling, UAV/bird modeling, uncertainty-aware inverse rendering, and beamforming policy design.
	In addition, practical TURING also requires supporting infrastructure and enabling technologies, such as multi-modal priors, standardized benchmarks, data support, and task-specific artificial intelligence (AI).
	For clarity, the main open problems and future research directions are briefly summarized in Table~\ref{tab:turing_future}.
	\begin{table*}[!t]
		\centering
		\color{black}
		\caption{\color{black}Summary of open problems and future directions for TURING BS.}
		\label{tab:turing_future}
		\renewcommand{\arraystretch}{1.15}
		\setlength{\tabcolsep}{4pt}
		\scriptsize
		\begin{tabularx}{\textwidth}{|p{3.0cm}|Y|Y|}
			\hline
			\multicolumn{3}{|l|}{\textbf{A. System-Level Future Directions}} \\
			\hline
			\textbf{Direction} & \textbf{Main Idea} & \textbf{Strategic Significance} \\
			\hline
			Multi-band co-design and robust optimization
			& Future TURING BSs should jointly design multi-band hardware, signal processing, and robust beamforming, rather than treating communication, {perception}, and countermeasures in isolated bands.
			& Enables full-stack coordination across heterogeneous frequency resources and improves reliability under uncertainty, hardware constraints, and mission-critical security requirements. \\
			\hline
			Structure-aware large-scale optimization
			& Future designs should exploit sparsity, task structure, and decomposition to solve coupled multi-objective problems over space, time, frequency, energy, and computation.
			& Provides a practical path toward near-real-time deployment without sacrificing physical consistency, safety, or system efficiency. \\
			\hline
			Closed-loop state estimation
			& Active {perception} should be integrated with passive electronic surveillance and user/network feedback to infer target status, intent, and anti-jamming response in real time.
			& Moves TURING from one-shot detection to closed-loop perception{-}decision{-}evaluation, making countermeasures more adaptive, observable, and resource-efficient. \\
			\hline
			Cooperative multi-BS TURING
			& Multiple BSs should share heterogeneous observations for persistent tracking, velocity estimation, and coordinated countermeasures over wide areas.
			& Extends TURING from single-station operation to network-level intelligence, reducing blind spots while improving robustness and coverage continuity. \\
			\hline
			
			\multicolumn{3}{|l|}{\textbf{B. DRT/NeRT-Specific Future Directions}} \\
			\hline
			\textbf{Direction} & \textbf{Main Idea} & \textbf{Strategic Significance} \\
			\hline
			Clutter and scene modeling
			& Digital-twins should explicitly model both static structures and dynamic clutter, and clarify when explicit clutter cancellation is necessary versus when unified inverse inference is sufficient.
			& Establishes a more realistic scene foundation for low-altitude perception, improving target recovery in clutter-rich and time-varying environments. \\
			\hline
			High-fidelity UAV/bird modeling
			& Future twins should jointly capture geometry, material properties, rigid-body motion, and micro-motions of UAVs and birds.
			& Supports more reliable discrimination, tracking, and selective countermeasures, while reducing dependence on costly field data collection. \\
			\hline
			Physics-guided and uncertainty-aware inverse NeRT
			& Inverse NeRT should incorporate physical priors, uncertainty quantification, lightweight calibration, and parsimonious scattering parameterization.
			& Improves interpretability, stability, and cross-scene transferability, making digital-twin-assisted inference more trustworthy for practical deployment. \\
			\hline
			Beamforming policy design and task-oriented electromagnetic digital-twinning
			& Future work should jointly optimize beamforming weights, scheduling, and multi-step probing under practical constraints, while constructing task-oriented electromagnetic twins that preserve dominant scatterers and critical propagation structures rather than pursuing unnecessary vision-level geometric detail.
			& Connects observation control with digital-twin updating, improves scene identifiability and calibration efficiency, and provides a scalable route toward robust TURING deployment in realistic low-altitude environments. \\
			\hline
			
			\multicolumn{3}{|l|}{\textbf{C. Supporting Infrastructure and Enabling Technologies}} \\
			\hline
			\textbf{Direction} & \textbf{Main Idea} & \textbf{Strategic Significance} \\
			\hline
			Multi-modal priors, data support, and benchmarks
			& Future research should use vision, LiDAR, radar, and audio in a task-aware manner, while developing transferable datasets and benchmark protocols beyond static accuracy evaluation.
			& Provides the experimental foundation for calibration, inverse rendering, uncertainty assessment, and fair evaluation across diverse deployment scenarios. \\
			\hline
			Task-specific AI and large-model assistance
			& AI should serve as a physically grounded decision-and-control layer for perception enhancement, trajectory prediction, resource allocation, and multi-modal representation learning.
			& Accelerates adaptive optimization and scene transfer, while complementing rather than replacing digital-twins, physical priors, and inverse inference. \\
			\hline
		\end{tabularx}
	\end{table*}
	\subsection{System-Level Future Directions} 
	
	\subsubsection{Multi-Band Hardware/Software Co-Design and Robust Optimization} 
	
	Future TURING BSs should move beyond isolated robust beamformer design and address the broader problem of multi-band hardware/software co-design. In practical LAE scenarios, communication, {perception}, jamming, and GNSS spoofing often operate over different frequency bands. Therefore, future work should jointly design shared or wideband antennas, multi-band RF chains, cross-band calibration mechanisms, and signal processing pipelines that can exploit the complementary coverage-resolution trade-off across bands.
	
	In this context, robust beamforming remains essential because inevitable estimation errors directly affect communication, perception, and countermeasure performance. Compared with conventional ISAC, TURING systems require enhanced robustness, since delayed or inaccurate countermeasures against unauthorized UAVs may directly threaten the safety and security of restricted areas. Accurately evaluating uncertainty is therefore critical. Underestimating errors may lead to ineffective communication and jamming, whereas overestimating them may waste resources over irrelevant spatial regions and degrade the overall system performance under limited power, bandwidth, and hardware constraints.
	
	\subsubsection{Structure-Aware Large-Scale Multi-Objective Optimization} 
	
	Another key direction is structure-aware large-scale multi-objective optimization for TURING. Achieving high angular, delay, and velocity resolutions requires a large number of antennas, subcarriers, and time slots. Meanwhile, TURING optimization must simultaneously consider communication performance, perception accuracy, jamming effectiveness, power consumption, waveform and beam allocation, and even band-specific hardware constraints. This leads to a highly coupled large-scale problem over space, time, frequency, energy, and computation. Generalized formulations are often computationally prohibitive and difficult to deploy in practice. Therefore, practical TURING requires algorithms that exploit sparsity, task structure, and problem decomposition, so that near-real-time operation can be achieved without losing physical consistency or safety guarantees.
	This line of research is important since the trade-off among communication, perception, and jamming directly determines the feasibility and efficiency of future TURING deployments.
	
	\subsubsection{Closed-Loop State Estimation with Joint Active \texorpdfstring{{Perception}}{Perception} and Passive Electronic Surveillance} 
	
	Reliable suppression of unauthorized UAVs requires more than one-shot detection{;} it requires a closed loop from {perception} to decision making to countermeasure evaluation. In addition to actively transmitting probing signals, TURING BSs can also intercept signals transmitted by unauthorized UAVs, such as telemetry/control signals and data transmission signals. By leveraging these intercepted signals, TURING BSs can transform potentially harmful interference into valuable information, thereby improving detection capability and enabling the monitoring of the target's operational status.
	
	Future research should therefore jointly integrate active {perception}, passive electronic surveillance, and available user or network feedback to infer the target's communication status, navigation status, intent, and anti-jamming response in real time. Such a closed-loop design can make jamming effectiveness more observable and verifiable, and can further support adaptive countermeasure policies with lower resource consumption and higher operational safety.
	
	\subsubsection{Cooperative Multi-BS TURING for Persistent Tracking and Countermeasure Coordination} 
	
	A natural extension of closed-loop TURING is cooperative multi-BS operation. A practical region is usually covered by multiple BSs, each of which may have the capability to detect and jam unauthorized UAVs. By sharing heterogeneous observations across geographically distributed stations, TURING systems can reduce blind spots, alleviate the {perception} burden of individual BSs, and maintain persistent tracking over large airspaces. This is particularly important for velocity estimation. Existing UAV velocity perception methods mainly rely on the Doppler effect, and accurate estimation becomes difficult when a UAV moves tangentially with respect to a BS. With multiple BSs jointly monitoring the same airspace, the likelihood that the UAV moves tangentially to all BSs simultaneously is significantly reduced.
	
	At the same time, future research should clarify when the performance gain of cooperation justifies the additional synchronization, fronthaul, and latency overhead. The spatial deployment of BSs must also be carefully studied, since proper deployment may create not only power aggregation, but also geometric and informational gains through constructive signal superposition, whereas poor deployment may introduce inter-BS interference and even degrade the fundamental communication function.
	
	\subsection{DRT/NeRT-Specific Future Directions} 
	
	\subsubsection{Clutter and Scene Modeling for DRT/NeRT-Enabled TURING} 
	
	One central future direction is clutter and scene modeling for DRT/NeRT-enabled TURING. For static scatterers such as buildings, ground, and other persistent objects, future digital twins should explicitly construct high-fidelity replicas so that their dominant echoes can be forward rendered and cancelled, or jointly explained, during inverse inference. For dynamic clutter, such as wind-driven trees, moving vehicles, and other non-stationary background objects, future work should characterize their statistical, kinematic, and Doppler structures so that they can be separated from LSS UAV echoes rather than being treated as generic noise. This is particularly important because realistic low-altitude environments are clutter-rich, time-varying, and far more complicated than the simplified scenes commonly assumed in existing perception algorithms. 
	
	At the same time, an important open question is whether explicit clutter cancellation is always necessary. If forward rendering becomes sufficiently accurate and fully differentiable, inverse NeRT may directly recover target-related parameters from raw measurements without a standalone clutter-removal stage. Clarifying when explicit cancellation is beneficial, and when unified inverse inference is sufficient, is therefore a meaningful future research direction.
	
	\begin{figure*}[!t]
		\centering
		\color{black}
	\includegraphics[width=6in]{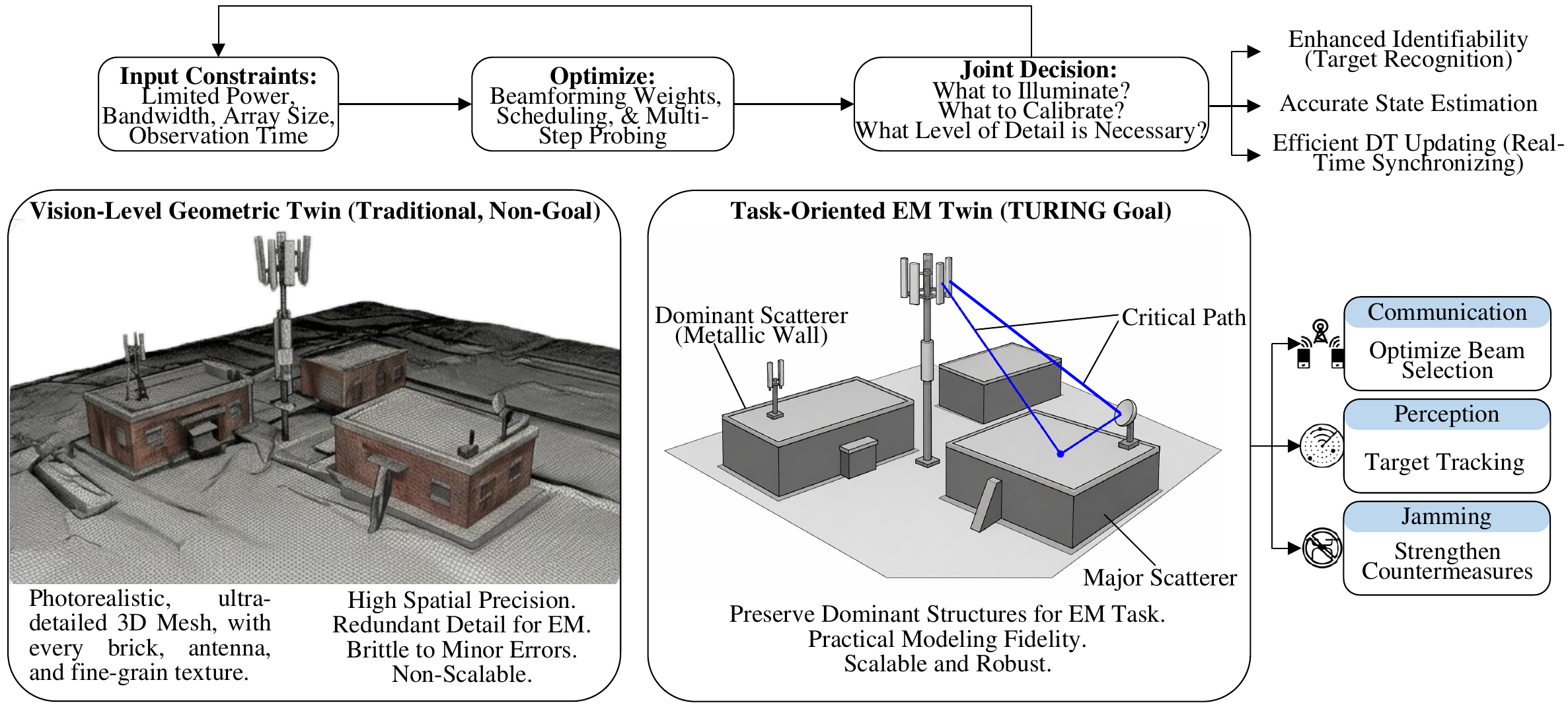}
		\caption{\color{black}Beamforming policy design and task-oriented electromagnetic digital-twinning for TURING. Under practical constraints such as limited power, bandwidth, array size, and observation time, beamforming weights, scheduling, and multi-step probing jointly determine what to illuminate, what to calibrate, and what level of scene detail is necessary. Instead of pursuing vision-level geometric fidelity, the task-oriented electromagnetic twin preserves dominant scatterers and critical propagation structures that matter most for downstream communication, perception, and jamming tasks.}
		\label{fig:task_oriented_em_twin} 
	\end{figure*}
	\subsubsection{High-Fidelity UAV/Bird Motion and Scattering Modeling} 
	
	Another important direction is high-fidelity UAV/bird motion and scattering modeling in wireless digital twins. Future TURING systems should jointly capture geometry, material properties, rigid-body motion, and rotor- or wing-induced micro-motions, so that the digital twin can support not only coarse detection, but also reliable discrimination, tracking, and selective countermeasures. This is particularly important because UAVs and birds may look similar at the trajectory level, while differing significantly in micro-Doppler, structural dynamics, and electromagnetic scattering behavior. At present, progress in this direction is still constrained by limited data and insufficiently realistic models. If the motion characteristics and material properties of UAVs and birds can be modeled with high fidelity, then training, simulation, and validation can be performed directly in the digital twin, thereby reducing dependence on costly real-world data collection and narrowing the simulation-to-real gap.
	
	\subsubsection{Physics-Guided, Uncertainty-Aware, and Generalizable Inverse DRT/NeRT} 
	
	For practical TURING deployment, inverse NeRT must become more physics-guided, uncertainty-aware, and generalizable. First, future methods should support rapid calibration with only a small amount of site-specific data, so that changes in environment geometry, material properties, antenna responses, and deployment conditions can be adapted online rather than requiring full retraining. Second, because the inverse problem is often ill-posed under limited observations, TURING perception should quantify uncertainty instead of always producing a single deterministic estimate. In particular, sparse observations should lead to flatter posterior distributions, whereas richer observations should lead to sharper ones that are closer to single-point estimates. Such probabilistic outputs can provide a softer and more informative description of perception uncertainty. Third, the optimization landscape should be regularized through physical priors, feasible shape and material constraints, and better parameterizations, so that implausible solutions are excluded and convergence becomes more stable. Since perceived targets must obey physical laws and their shapes and materials are not arbitrary, incorporating such constraints can remove many impossible solutions. Finally, neural scattering models should follow an Occam's-razor principle. If an object's scattering behavior can be adequately characterized by a small set of simple electromagnetic parameters, those parameters should be preferred, rather than invoking an unnecessarily rich and fully general parameterization for every object. Meanwhile, the network model should not be chosen arbitrarily, but should incorporate appropriate inductive biases suited to the underlying physical structure. In this way, inverse NeRT can become not only more accurate, but also more interpretable, more stable, and more transferable across different deployment scenes.
	
	\subsubsection{Beamforming Policy Design and Task-Oriented Electromagnetic Digital Twinning} 
	
	Another important future direction lies in beamforming policy design for TURING. Although the case study in Section~\ref{sec_scheme} shows that beamforming can significantly affect the communication-perception-jamming trade-off, how to optimally design beamforming weights, beam scheduling policies, and multi-step probing strategies is still largely open. In particular, as illustrated in Figure~\ref{fig:task_oriented_em_twin}, future work should clarify how different beamforming policies influence scene identifiability, state estimation accuracy, and digital-twin updating efficiency under practical constraints such as limited power, bandwidth, array size, and observation time. More fundamentally, the theoretical upper bound on the {perception} performance improvement enabled by beamforming remains unclear and deserves systematic investigation.
	
	At the same time, the modeling objective of electromagnetic digital twins should also be reconsidered. Compared with laser- or vision-dominated geometric {reconstruction}, wireless electromagnetic signals usually have lower spatial resolution and weaker sensitivity to fine-grained geometric details. On the one hand, this limits their ability to resolve very small structural differences. On the other hand, it also makes the system less brittle to subtle modeling errors and less dependent on visually precise geometric reconstruction. Therefore, an electromagnetic digital twin may not need to pursue vision-level geometric accuracy. Instead, as shown in Figure~\ref{fig:task_oriented_em_twin}, it may be more suitable to pursue task-oriented modeling fidelity, namely, to accurately capture the dominant structures that matter most for propagation, scattering, clutter formation, and downstream communication, perception, and countermeasure decisions.
	
	From this perspective, future beamforming-aware digital twins should jointly answer three coupled questions: what to illuminate, what to calibrate, and what level of scene detail is actually necessary for the target task. Rather than reconstructing every visually meaningful detail, the twin should focus on preserving the dominant electromagnetic structures that govern effective system operation. This task-oriented perspective may provide a more practical route toward scalable and robust TURING deployment in realistic low-altitude environments.
	
	\subsection{Supporting Infrastructure and Enabling Technologies} 

	{Interoperability and authorization must be considered alongside the physical-layer design. The Third Generation Partnership Project (3GPP) specification TS~23.256 supports unmanned aircraft system (UAS) connectivity, identification, and tracking in cellular systems~\cite{ref_3gpp_23256}; it does not itself authorize radio countermeasures. The International Civil Aviation Organization (ICAO) provides guidance on unmanned aircraft systems traffic management (UTM)~\cite{ref_icao_utm}, whereas local operational and spectrum rules determine what can be deployed. As one jurisdictional example, the Civil Aviation Administration of China (CAAC) reports mandatory Chinese standards for civil-UAV registration/activation and operational identification~\cite{ref_caac_standards,ref_caac_operational_id}. Future TURING interfaces should therefore separate network identification, airspace management, and any specifically authorized countermeasure action, with explicit responsibility and audit records.}
	
	\subsubsection{Multi-Modal Priors, Data Support, and Benchmarks} 
	{
		\renewcommand\tabularxcolumn[1]{>{\centering\arraybackslash}m{#1}}
		
		\begin{table*}[t]
			\caption{\color{black}Task-aware roles of heterogeneous information sources in TURING.}
			\label{tab:multimodal_roles} 
			\centering
			\color{black}
			\footnotesize
			\setlength{\tabcolsep}{4pt}
			\renewcommand{\arraystretch}{1.15}
			\setlength{\dashlinedash}{1.2pt}
			\setlength{\dashlinegap}{1.2pt}
			
			\begin{tabularx}{\textwidth}{|>{\centering\arraybackslash}m{2.2cm}|
					X|
					>{\centering\arraybackslash}m{3.0cm}|
					X|}
				\hline
				\textbf{Source} & \textbf{Main Role} & \textbf{Application Stage} & \textbf{Main Value for TURING} \\
				\hdashline
				
				RF signals (Comm., Radar, etc.)
				& Propagation-aware {perception}, delay-Doppler-angle inference, and digital-twin-consistent state estimation
				& Inverse NeRT, online tracking, beamforming design
				& Remains the main carrier of communication-perception-jamming coupling \\
				\hdashline
				
				Vision / Camera
				& Semantic cue, coarse localization, scene geometry prior, and target category cue
				& Initialization, ambiguity reduction, closed-loop verification
				& Narrows the search space of inverse inference and improves interpretability \\
				\hdashline
				
				LiDAR
				& Local 3D geometry prior, structure recovery, and clutter map construction
				& Digital-twin initialization and local calibration
				& Improves scene reconstruction accuracy in complex environments \\
				\hdashline

				Audio
				& Rotor/propeller acoustic cue and suspicious-target triggering
				& Auxiliary detection and target confirmation
				& Helps distinguish UAVs from birds or background activities in some scenarios \\
				\hdashline
				
				Passive Electronic Surveillance
				& Telemetry/control/data-link interception and target-status inference
				& Closed-loop countermeasure evaluation
				& Makes jamming effectiveness more observable and verifiable \\
				\hdashline
				
				User / Network Feedback
				& Legitimate-user status feedback and cooperative state confirmation
				& Closed-loop refinement
				& Reduces unnecessary probing and supports reliable system adaptation \\
				\hline
			\end{tabularx}
		\end{table*}
	}
	Future work should move beyond generic multi-modal fusion and investigate how different modalities can be used in a task-aware and prior-guided manner for TURING. In particular, visual {perception} should not only be treated as an additional observation stream, but also as a source of strong priors on scene geometry, material categories, and target location, thereby narrowing the search space of inverse NeRT and improving calibration robustness. At the same time, the role of each modality should be studied more explicitly. RF {perception} is closely tied to communication and jamming functions, vision provides rich semantic and geometric cues, while LiDAR, radar, and audio may offer complementary evidence under specific operating conditions.
	To make the above discussion more concrete, Table~\ref{tab:multimodal_roles} summarizes the task-aware roles of the main heterogeneous information sources in TURING.
	
	Another open problem is how to jointly leverage simulated and real-world data for multi-modal TURING. Since realistic large-scale data collection is costly, simulation should be used not merely for pre-training, but also for controlled analysis of modality contribution, cross-modal consistency, failure cases, and scene transferability. In parallel, real-world measurements are still indispensable for validating whether priors learned from simulation remain effective under practical propagation, clutter, and deployment conditions. A particularly important future direction is to develop learning and calibration strategies that can transfer across different BS sites, since large-scale deployment inevitably spans urban, suburban, rural, and industrial environments.
	
	Standardized benchmarks should also evolve from static dataset comparison to more targeted evaluation protocols for TURING. Instead of only measuring detection or fusion accuracy, future benchmarks should quantify how multi-modal priors improve inverse rendering, uncertainty calibration, cross-scene generalization, and countermeasure-oriented decision making. In this sense, data support should not be viewed merely as a resource issue, but as a way to systematically study which priors are truly useful, when different modalities help or conflict with one another, and how multi-modal intelligence can be translated into reliable TURING deployment.

\begin{table*}[t]
\centering\small
\setlength{\tabcolsep}{5pt}
\caption{Proposed task-oriented TURING benchmark protocol.}
\label{tab:benchmark_protocol}
\renewcommand{\arraystretch}{1.15}
\setlength{\dashlinedash}{1.2pt}
\setlength{\dashlinegap}{1.2pt}
\begin{tabularx}{\textwidth}{@{}>{\raggedright\arraybackslash}p{3.0cm}@{\hspace{0.8em}} >{\raggedright\arraybackslash}X >{\raggedright\arraybackslash}X@{}}
\toprule
Task & Evaluation metrics & Data and annotations needed \\
\midrule
Legitimate communication & Rate, outage, transmit and RF-chain power & Time-aligned channels, traffic demand, BS configuration and emitted power \\
\hdashline
UAV {perception} and localization & Detection, missed-detection and false-alarm rates, angular or position error, uncertainty calibration and latency & RF echoes, clutter, trajectories, UAV/bird labels, antenna calibration and synchronized ground truth \\
\hdashline
Authorized countermeasures & Target-link impact, incidental interference, emission limits, decision errors and latency & Authorized action logs, target and bystander receiver status, spectrum measurements and operator decisions \\
\hdashline
Digital-twin transfer & Channel or echo error, calibration cost, cross-site degradation and update latency & Multi-band measurements, geometry and material priors, site changes, calibration time and held-out sites \\
\bottomrule
\end{tabularx}
\end{table*}
	
	\subsubsection{Task-Specific AI and Large-Model Assistance for TURING} 

	{Task-specific artificial intelligence (AI) can assist TURING through perception, prediction, and resource allocation. Its role connects to the broader integration of AI into wireless network optimization~\cite{ref_SCIS_Cui_AI6G}, while the wireless digital twin supplies scene and propagation constraints for the decisions.} On the perception side, communication targets can be sensed not only through active echoes but also through feedback from communication users, and combining these two sources of information may improve both perception and communication performance while reducing pilot overhead~\cite{ref_zyf}. AI can also improve environmental perception and predict the trajectories of unauthorized UAVs in complex environments with multipath propagation and LoS blockages, thereby enabling more precise tracking and countermeasures. Moreover, by integrating computer vision with electromagnetic {perception}, AI can further improve the tracking and jamming efficiency of unauthorized UAVs~\cite{ref_WC}. On the optimization side, AI can help address multi-objective resource allocation by learning adaptive strategies that balance communication quality, perception accuracy, and jamming effectiveness, thereby improving resource utilization.
	
	Large models may provide an additional level of assistance by learning unified multi-modal representations from raw RF In-phase/Quadrature (I/Q) signals, channel state information, radar, LiDAR, and camera streams~\cite{ref_CJE}. {For UAV tasks, large-model deployment must account for the computing resources available on the aircraft and in ground infrastructure~\cite{ref_reviewer_1}.} The next generation of TURING BSs can mirror the leap from modular pipelines to end-to-end large models in autonomous driving. A foundation model style backbone pre-trained on diverse data and then fine-tuned for different deployment scenarios may accelerate adaptation across urban, rural, industrial, and port environments. Such models may also support more direct mappings from fused observations to beam indices, power allocation, and nulling strategies under safety constraints. {Large language models can further assist in interpreting task requirements and coordinating candidate decisions; wireless decision-making research examines the reasoning mechanisms and deployment constraints needed for this role~\cite{ref_reviewer_2}.}
	{In addition, RF Genesis combines cross-modal diffusion models with physics-based simulation to synthesize RF sensing data and improve generalization~\cite{ref_RFGenesis}. Building on this direction, diffusion-based wireless world generators may synthesize rare corner cases for closed-loop self-play and robustness improvement without relying exclusively on costly field trials.} Important enabling techniques include parameter-efficient fine-tuning through low-rank adaptation, sparse expert activation through mixture-of-experts routing, split inference across edge digital signal processors (DSPs), edge graphics processing units (GPUs), and the cloud, and federated learning across BSs to exploit spatial diversity while preserving data privacy~\cite{ref_CJE}. {Reinforcement learning for mobile edge computing offers methods for selecting offloading and scheduling actions under communication, latency, and compute constraints~\cite{ref_reviewer_3}; these constraints are directly relevant when distributing TURING inference and twin updates across BSs and the cloud.} Nevertheless, the value of large models should be assessed together with digital twins, physical priors, and benchmarked deployment scenarios. In this sense, AI and large-model assistance should be viewed as an enabling decision-and-control layer on top of DRT/NeRT-enabled perception and system optimization, rather than as a substitute for scene modeling and inverse inference.}

\section{Conclusion}\label{sec_Conclusion} 

{\color{black}
	This paper has presented TURING, a unified framework for low-altitude wireless networks that integrates communication, perception, and jamming over existing cellular infrastructure. 
	Beyond summarizing the evolution from ISAC and JCJ toward triple-functional BSs, the paper has reviewed representative studies and datasets/platforms, and highlighted why practical deployment remains constrained by multi-band hardware compatibility, realistic low-altitude clutter, limited data support, and strongly coupled resource allocation. 
	It has further introduced a DRT/NeRT-enabled wireless digital-twin route, in which inverse DRT/NeRT supports scene and UAV-state inference from measurements, while forward DRT/NeRT supports channel and echo rendering for downstream beamforming and countermeasure design. 
	The wideband-antenna-enabled case study and simplified model of {a} small TURING system have {shown} that communication, perception, and jamming are inherently coupled and should be optimized jointly rather than in isolation.
	Looking ahead, progress will depend on multi-band hardware/software co-design, closed-loop state estimation with joint active {perception} and passive electronic surveillance, structure-aware large-scale optimization, cooperative multi-BS coordination, improved clutter and motion modeling, physics-guided and uncertainty-aware inverse DRT/NeRT, stronger data and benchmark support, and task-specific AI and large-model assistance.
	Overall, TURING offers a promising path toward practical, secure, and intelligent low-altitude wireless infrastructure for the 6G era. 
}

\Acknowledgements{This work was supported in part by the Natural Science Foundation of China (NSFC) under Grant 62471036, in part by Beijing Natural Science Foundation under Grant L242011,  in part by the Natural Science Foundation of Shandong Province under Grant ZR2025QA30,  and in part by the Fundamental Research Funds for the Central Universities.}
\DeclarationofAI{During the preparation of this manuscript, the authors used ChatGPT (OpenAI) and DeepSeek for language editing, reference formatting, and LaTeX manuscript preparation assistance. The authors take full responsibility for the accuracy, completeness, and originality of the manuscript.}

\par\Needspace{5\baselineskip}
\section*{\centering Appendix ~~ Glossary}
{\small
\setlength{\tabcolsep}{3pt}
\renewcommand{\arraystretch}{1.0}
\setlength{\LTleft}{0pt plus 1fil}
\setlength{\LTright}{0pt plus 1fil}
\setlength{\LTpre}{0pt}
\setlength{\LTpost}{4pt}
\begin{longtable}{@{}
  >{\raggedright\arraybackslash}p{.115\linewidth}
  >{\raggedright\arraybackslash}p{\dimexpr.385\linewidth-2\tabcolsep-.5em\relax}
  @{\hspace{1em}}
  >{\raggedright\arraybackslash}p{.115\linewidth}
  >{\raggedright\arraybackslash}p{\dimexpr.385\linewidth-2\tabcolsep-.5em\relax}@{}}
\hline
Abbreviation & Full Description & Abbreviation & Full Description \\
\hline
\endfirsthead
\hline
Abbreviation & Full Description & Abbreviation & Full Description \\
\hline
\endhead
\hline
\endfoot
\hline
\endlastfoot
3D & three-dimensional & JCJ & joint communication and jamming \\
4G LTE & fourth-generation Long Term Evolution & LAE & low-altitude economy \\
5G & fifth-generation & LiDAR & {light detection and ranging} \\
6G & {sixth-generation} & LoS & line-of-sight \\
AI & artificial intelligence & LSS & low-slow-small \\
BS & base station & MEC & mobile edge computing \\
CFAR & {constant false alarm rate} & MIMO & multiple-input multiple-output \\
CKM & {channel knowledge map} & MTD & {moving target detection} \\
CRLB & Cram\'er--Rao lower bound & MTI & {moving target indication} \\
CSI & channel state information & NR & New Radio \\
DRT/NeRT & differentiable ray-tracing/neural ray-tracing & OFDM & orthogonal frequency-division multiplexing \\
DSP & digital signal processor & PBCH & physical broadcast channel \\
EIRP & {equivalent isotropically radiated power} & RCS & {radar cross section} \\
FDD & frequency division duplexing & RF & radio frequency \\
FHSS & frequency-hopping spread spectrum & RT & ray-tracing \\
FIM & {Fisher information matrix} & SDR & software-defined radio \\
FMCW & frequency-modulated continuous-wave & SINR & {signal-to-interference-plus-noise ratio} \\
GNSS & global navigation satellite system & SNR & signal-to-noise ratio \\
GPS & global positioning system & SSB & synchronization signal block \\
GPU & {graphics processing unit} & STAP & {space-time adaptive processing} \\
I/Q & in-phase/quadrature & TRPO & trust region policy optimization \\
ICAJ & integrated communication and jamming & TURING & Trinity of commUnication, peRceptIon, aNd jamminG \\
IMU & inertial measurement unit & UAV & uncrewed aerial vehicle \\
ISAC & integrated sensing and communication & UTD & {uniform theory of diffraction} \\
ISM & industrial, scientific, and medical & ZF & {zero-forcing} \\
\end{longtable}
}

\newif\ifSCISUseBibTeX
\SCISUseBibTeXtrue
\begingroup
\ifSCISUseBibTeX
\bibliographystyle{scis}
\bibliography{refs}

\begin{thebibliography}{10}
\providecommand{\url}[1]{\texttt{#1}}
\providecommand{\urlprefix}{URL }
\providecommand{\bibinfo}[2]{#2}

\bibitem{ref_CJE}
Li Z, Gao Z, Liu X,  et~al.
\newblock Large model enabled embodied intelligence for {6G} integrated
  perception, communication, and computation network.
\newblock Chin J Electron, 2026, 35: 1--25

\bibitem{ref_LXH}
Liu X, Gao Z, Wan Z,  et~al.
\newblock Toward near-space communication network in the {6G} and beyond era.
\newblock Space Sci Technol, 2025, 5: 0337

\bibitem{ref_LZR_JSTSP}
Li Z, Gao Z,  Li T.
\newblock Sensing user's channel and location with terahertz extra-large
  reconfigurable intelligent surface under hybrid-field beam squint effect.
\newblock IEEE J Sel Top Signal Process, 2023, 17: 893--911

\bibitem{ref_AESM_CounterUAV}
Wang J, Liu Y,  Song H.
\newblock Counter-unmanned aircraft system(s) ({C-UAS}): State of the art,
  challenges, and future trends.
\newblock IEEE Aerosp Electron Syst Mag, 2021, 36: 4--29

\bibitem{ref_LZR_IoTJ}
Li Z, Gao Z, Wang K,  et~al.
\newblock Unauthorized {UAV} countermeasure for low-altitude economy: Joint
  communications and jamming based on {MIMO} cellular systems.
\newblock IEEE Internet Things J, 2025, 12: 6659--6672

\bibitem{ref_WC}
Kim S, Moon J, Kim J,  et~al.
\newblock Role of sensing and computer vision in {6G} wireless communications.
\newblock IEEE Wireless Commun, 2024, 31: 264--271

\bibitem{ref_SCIS_Zhang_ISAC}
Zhang J, Lu W, Xing C,  et~al.
\newblock Intelligent integrated sensing and communication: A survey.
\newblock Sci China Inf Sci, 2025, 68: 131301

\bibitem{refCST}
Pirayesh H,  Zeng H.
\newblock Jamming attacks and anti-jamming strategies in wireless networks: A
  comprehensive survey.
\newblock IEEE Commun Surv Tutorials, 2022, 24: 767--809

\bibitem{ref_RFDT}
Chen X, Zhang X, Zheng K,  et~al.
\newblock Physically accurate differentiable inverse rendering for radio
  frequency digital twin.
\newblock In: Proceedings of the 32nd Annual International Conference on Mobile
  Computing and Networking (MobiCom), Austin, TX, USA: ACM, 2026.
\newblock 23 pages

\bibitem{ref_TWC_NanChiSu}
Su N, Liu F,  Masouros C.
\newblock Secure radar-communication systems with malicious targets:
  Integrating radar, communications and jamming functionalities.
\newblock IEEE Trans Wireless Commun, 2021, 20: 83--95

\bibitem{ref_ChinaComm_ICAJ}
Gu J, Ding G, Yin Y,  et~al.
\newblock Cognitive {J2SAC}: Joint jamming, sensing, and communication under
  antagonistic environment.
\newblock China Commun, 2023, 20: 78--95

\bibitem{ref_23_APM_WidebandAnte}
Shome P~P, Khan T, Kanaujia B~K,  et~al.
\newblock Unidirective miniaturized ultrawideband antenna for sensing buried
  objects in handheld ground-penetrating radar systems: A design approach.
\newblock IEEE Antennas Propag Mag, 2023, 65: 46--55

\bibitem{ref_20_APM_WidebandAnte}
Darimireddy N~K, Reddy R~R,  Prasad A~M.
\newblock Wideband circularly polarized cylindrical dielectric resonator
  antennas with rectangular curved slots [antenna applications corner].
\newblock IEEE Antennas Propag Mag, 2020, 62: 65--73

\bibitem{ref_ICRA}
Yuan S, Yang Y, Nguyen T~H,  et~al.
\newblock {MMAUD}: A comprehensive multi-modal anti-{UAV} dataset for modern
  miniature drone threats.
\newblock In: Proceedings of 2024 IEEE International Conference on Robotics and
  Automation (ICRA), Yokohama, Japan: IEEE, 2024.
\newblock 2745--2751

\bibitem{ref_k_radar}
Paek D~H, Kong S~H,  Wijaya K~T.
\newblock {K-Radar}: {4D} radar object detection for autonomous driving in
  various weather conditions.
\newblock In: Koyejo S, Mohamed S, Agarwal A, et~al., eds. Advances in Neural Information Processing Systems 35, New Orleans, LA, USA: Neural Information Processing Systems Foundation, 2022.
\newblock 3819--3829

\bibitem{yang2024v2x}
Yang L, Zhang X, Li J,  et~al.
\newblock {V2X-Radar}: A multi-modal dataset with {4D} radar for cooperative
  perception.
\newblock In: Belgrave D, Zhang C, Montoya L~N, et~al., eds. Advances in Neural Information Processing Systems 38, San Diego, CA, USA and Mexico City, Mexico: Neural Information Processing Systems Foundation, 2025.
\newblock 126058--126078

\bibitem{ref_CM_ICAJ}
Gu J, Ding G, Wang H,  et~al.
\newblock Integrated communications and jamming: Toward dual-functional
  wireless networks under antagonistic environment.
\newblock IEEE Commun Mag, 2023, 61: 181--187

\bibitem{ref_SAJA}
Cao Y,  Duan L.
\newblock Sensing for jamming in {ISAC}: Beam scanning and beamforming
  optimization.
\newblock IEEE Trans Inf Forensics Secur, 2025, 20: 6502--6514

\bibitem{ref_RSMA_GuoruDing}
Gu J, Ding G, Wang H,  et~al.
\newblock Sensing assisted integrated communication and jamming systems with
  {RSMA} for dynamic suspicious communications.
\newblock IEEE Trans Veh Technol, 2024, 73: 5965--5970

\bibitem{ref_Lure_GuoruDing}
Liu W, Xu Y, Ding G,  et~al.
\newblock Lure communicators to self-exposure: Jamming effectiveness evaluation
  in cognitive {UAV} jamming systems.
\newblock IEEE Trans Veh Technol, 2026, 75: 8153--8167

\bibitem{ref_Stoica_TSP}
Tang B,  Stoica P.
\newblock {MIMO} multifunction {RF} systems: Detection performance and waveform
  design.
\newblock IEEE Trans Signal Process, 2022, 70: 4381--4394

\bibitem{ref_JammingResourceAllocation}
Rao N, Xu H, Qi Z,  et~al.
\newblock Fast adaptive jamming resource allocation against frequency-hopping
  spread spectrum in wireless sensor networks via
  meta-deep-reinforcement-learning.
\newblock IEEE Trans Aerosp Electron Syst, 2024, 60: 7676--7693

\bibitem{ref_robust_ICAJ_GuoruDing}
Gu J, Ding G, Wang H,  et~al.
\newblock Robust beamforming for sensing assisted integrated communication and
  jamming systems.
\newblock IEEE Trans Veh Technol, 2023, 72: 13649--13654

\bibitem{ref_CL_XinyiWang}
Wang X, Fei Z, Zhang J~A,  et~al.
\newblock Sensing-assisted secure uplink communications with full-duplex base
  station.
\newblock IEEE Commun Lett, 2022, 26: 249--253

\bibitem{ref_TVT_PengLiu}
Liu P, Fei Z, Wang X,  et~al.
\newblock Securing multi-user uplink communications against mobile aerial
  eavesdropper via sensing.
\newblock IEEE Trans Veh Technol, 2023, 72: 9608--9613

\bibitem{ref_WCL_PengLiu}
Liu P, Wang X, Tang S,  et~al.
\newblock Latency minimization for sensing-assisted secure mobile edge
  computing systems.
\newblock IEEE Wireless Commun Lett, 2025, 14: 1767--1771

\bibitem{ref_ICMCIS}
P{\"a}rlin K, Alam M~M,  Le~Moullec Y.
\newblock Jamming of {UAV} remote control systems using software defined radio.
\newblock In: Proceedings of 2018 International Conference on Military
  Communications and Information Systems (ICMCIS), Warsaw, Poland: IEEE, 2018.
\newblock 1--6

\bibitem{ref_DAV_SmartDroneNeutralization}
Nanayakkara S, Sumathipala S, Karunanayake N,  et~al.
\newblock Smart drone neutralization: {AI} driven {RF} jamming and modulation
  detection with software defined radio.
\newblock Drones Auton Veh, 2025, 2: 10019

\bibitem{ref_MAPCON}
Deshmukh S,  Sharma V.
\newblock An {SDR}-based anti-drone system with detection, tracking, jamming,
  and spoofing capabilities.
\newblock In: Proceedings of 2022 IEEE Microwaves, Antennas, and Propagation
  Conference (MAPCON), Bangalore, India: IEEE, 2022.
\newblock 388--393

\bibitem{ref_JATM}
Perotoni M~B, Gaspar R,  Campos A.
\newblock Electronic {Global Positioning System} jammer using software defined
  radios.
\newblock J Aerosp Technol Manag, 2025, 17: e3125

\bibitem{ref_MDPI_Sensors_SDR}
Ferreira R, Gaspar J, Sebasti{\~a}o P,  et~al.
\newblock A software defined radio based anti-{UAV} mobile system with jamming
  and spoofing capabilities.
\newblock Sensors, 2022, 22: 1487

\bibitem{ref_SDR}
Xiao W, Gao F,  Hu E.
\newblock Signal processing in counter-{UAS}: An {SDR}-based spectrum
  localization analysis and jamming noise generation system.
\newblock In: Proceedings of 2025 2nd International Conference on Virtual
  Reality, Image and Signal Processing, New York, NY, USA: Association for
  Computing Machinery, 2025.
\newblock 201--205

\bibitem{ref_SDR_2}
Mykytyn P, Chitauro R, Yener O,  et~al.
\newblock Mobility induced sensitivity of {UAV} based nodes to jamming in
  private {5G} airfield networks an experimental study.
\newblock 2025. ArXiv:2512.03536

\bibitem{ref_SDR_3}
Zidane Y, Silva J~S,  Tavares G.
\newblock Jamming and spoofing techniques for drone neutralization: An
  experimental study.
\newblock Drones, 2024, 8: 743

\bibitem{ref_24_JEIT_DroneRFa}
Yu N, Mao S, Zhou C,  et~al.
\newblock {DroneRFa}: A large-scale dataset of drone radio frequency signals
  for detecting low-altitude drones.
\newblock J Electron Inf Technol, 2024, 46: 1147--1156.
\newblock (in Chinese)

\bibitem{ref_DroneRFb}
Ren J, Yu N, Zhou C,  et~al.
\newblock {DroneRFb-DIR}: An {RF} signal dataset for non-cooperative drone
  individual identification.
\newblock J Electron Inf Technol, 2025, 47: 573--581.
\newblock (in Chinese)

\bibitem{ref_RFSig}
Zhao T, Domae B~W, Steigerwald C,  et~al.
\newblock Drone {RF} signal detection and fingerprinting: {UAVSig} dataset and
  deep learning approach.
\newblock In: Proceedings of 2024 IEEE Military Communications Conference
  (MILCOM), Washington, DC, USA: IEEE, 2024.
\newblock 431--436

\bibitem{ref_RFUAV}
Shi R, Yu X, Wang S,  et~al.
\newblock {RFUAV}: A benchmark dataset for unmanned aerial vehicle detection
  and identification.
\newblock 2025. ArXiv:2503.09033

\bibitem{ref_USCDroneChannelData}
Choi T, Gomez-Ponce J,  Molisch A~F.
\newblock {USC} drone-based channel measurement data.
\newblock IEEE DataPort, 2025.
\newblock DOI: 10.21227/CYX3-3713

\bibitem{ref_MaMIMOUAVCSI}
Colpaert A, Thys C, Cui Z,  et~al.
\newblock {MaMIMO-UAV 3D} channel state information dataset.
\newblock KU Leuven RDR, 2023.
\newblock Version 2.0. DOI: 10.48804/0IMQDF

\bibitem{ref_LSSKu10}
Cheng Y, Zou R, Chen J,  et~al.
\newblock Radar detection dataset of low-slow-small {UAV} under ground clutter
  ({LSS-Ku-1.0}).
\newblock J Signal Process, 2025, 41: 807--820.
\newblock (in Chinese)

\bibitem{ref_LSSFMCWR20}
Chen X, Yuan W, Du X,  et~al.
\newblock Multi-band multi-angle {FMCW} radar low-slow-small target detection
  dataset ({LSS-FMCWR-2.0}) and feature fusion classification methods.
\newblock J Radars, 2025, 14: 1276--1293.
\newblock (in Chinese)

\bibitem{ref_Unreal}
Huang K, Mu S, Jiang J,  et~al.
\newblock Unreal is all you need: Multimodal {ISAC} data simulation with only
  one engine.
\newblock 2025. ArXiv:2507.08716

\bibitem{ref_LAMBDA}
Zhou L, Rao P, Zhang C,  et~al.
\newblock {LAMBDA}: A low-altitude multimodal base dataset for {UAV} sensing
  and communication.
\newblock 2026. ArXiv:2607.03826

\bibitem{ref_AERPAW}
Raouf A~H~F, Lee D, Rahman M,  et~al.
\newblock Wireless datasets for aerial networks.
\newblock 2025. ArXiv:2510.08752

\bibitem{ref_DeepSense}
Alkhateeb A, Charan G, Osman T,  et~al.
\newblock {DeepSense 6G}: A large-scale real-world multi-modal sensing and
  communication dataset.
\newblock IEEE Commun Mag, 2023, 61: 122--128

\bibitem{ref_SCIS_Li_Coop}
Li F, Ren Z, Pan C,  et~al.
\newblock Cooperative sensing and communication beamforming design for
  low-altitude economy.
\newblock Sci China Inf Sci, 2026, 69: 122304

\bibitem{ref_WiNeRT}
Orekondy T, Kumar P, Kadambi S,  et~al.
\newblock {WiNeRT}: Towards neural ray tracing for wireless channel modelling
  and differentiable simulations.
\newblock In: Proceedings of 11th International Conference on Learning
  Representations (ICLR), Kigali, Rwanda, 2023

\bibitem{ref_NVIDIA_TMLCN}
Hoydis J, A{\"i}t~Aoudia F, Cammerer S,  et~al.
\newblock Learning radio environments by differentiable ray tracing.
\newblock IEEE Trans Mach Learn Commun Netw, 2024, 2: 1527--1539

\bibitem{ref_DiffeRT}
Eertmans J, Oestges C,  Jacques L.
\newblock Demonstrating {DiffeRT}: An open-source library for optimizing radio
  networks with differentiable ray tracing.
\newblock In: Proceedings of 2025 IEEE International Conference on Machine
  Learning for Communication and Networking (ICMLCN), Barcelona, Spain: IEEE,
  2025.
\newblock 1--2

\bibitem{ref_GeNeRT}
Bian K, Tao M, Sun S,  et~al.
\newblock {GeNeRT}: A physics-informed approach to intelligent wireless channel
  modeling via generalizable neural ray tracing.
\newblock 2025. ArXiv:2506.18295v1

\bibitem{ref_RFCanvas}
Chen X, Feng Z, Sun K,  et~al.
\newblock {RFCanvas}: Modeling {RF} channel by fusing visual priors and
  few-shot {RF} measurements.
\newblock In: Liu J, Shu Y, Chen J, et~al., eds. Proceedings of the 22nd ACM Conference on Embedded Networked Sensor Systems (SenSys), Hangzhou, China: ACM, 2024.
\newblock 464--477

\bibitem{ref_RFScape}
Chen X, Feng Z, Qian K,  et~al.
\newblock Radio frequency ray tracing with neural object representation for
  enhanced {RF} modeling.
\newblock In: Proceedings of the IEEE/CVF Conference on Computer Vision and
  Pattern Recognition, Nashville, TN, USA: IEEE, 2025.
\newblock 21339--21348

\bibitem{ref_RayLoc}
Han X, Zheng T, Hu M,  et~al.
\newblock {RayLoc}: Wireless indoor localization via fully differentiable
  ray-tracing.
\newblock Proc ACM Interact Mob Wearable Ubiquitous Technol, 2026, 10:
  42:1--42:24

\bibitem{ref_StereoFi}
Han X, Zheng T,  Luo J.
\newblock {Stereo-Fi}: Free-form {3D} reconstruction via generatively
  co-trained inverse {RF} rendering.
\newblock In: Proceedings of the ACM/IEEE International Conference on Embedded
  Artificial Intelligence and Sensing Systems (SenSys '26), Saint-Malo, France:
  ACM, 2026.
\newblock 334--346

\bibitem{ref_InverTwin}
Chen X, Ding J, Zheng K,  et~al.
\newblock {InverTwin}: Solving inverse problems via differentiable radio
  frequency digital twin.
\newblock 2025. ArXiv:2508.14204

\bibitem{ref_LWDT}
Jiang S, Qu Q, Pan X,  et~al.
\newblock Learnable wireless digital twins: Reconstructing electromagnetic
  field with neural representations.
\newblock IEEE Open J Commun Soc, 2025, 6: 1568--1590

\bibitem{ref_ShuaifengJiang}
Jiang S.
\newblock Towards next-generation wireless system: From sensing-aided
  communications to digital twin-aided integrated sensing and communications.
\newblock Dissertation for the Doctoral Degree.
\newblock Tempe, AZ, USA: Arizona State University, 2025

\bibitem{ref_WiTwin}
Chen X.
\newblock {WiTwin} platform: Differentiable wireless digital twin for {6G}
  research.
\newblock Computer software, University of California San Diego, 2026

\bibitem{ref_DirichletSplat}
Chen X, Zhao W, Zhang X,  et~al.
\newblock Dirichlet splatting: Differentiable rendering for wave-based inverse
  problems.
\newblock ACM Trans Graph, 2026, 45: 199:1--199:12

\bibitem{ref_MTIMTDSTAP}
Richards M~A.
\newblock Fundamentals of Radar Signal Processing.
\newblock New York: McGraw-Hill, 2005

\bibitem{ref_LZR_Network}
Li Z, Tan S, Gao Z,  et~al.
\newblock Chirp delay-doppler domain modulation: A new paradigm of integrated
  sensing and communication for autonomous vehicles.
\newblock IEEE Network, 2025, 39: 119--127

\bibitem{ref_LZR_TWC}
Li Z, Gao Z, Chen S,  et~al.
\newblock Chirp delay-doppler domain modulation-based joint communication and
  radar for autonomous vehicles.
\newblock IEEE Trans Wireless Commun, 2026, 25: 9128--9144

\bibitem{ref_CST_detection}
Khawaja W, Ezuma M, Semkin V,  et~al.
\newblock A survey on detection, classification, and tracking of {AAVs} using
  radar and communications systems.
\newblock IEEE Commun Surv Tutorials, 2026, 28: 3272--3310

\bibitem{ref_LowAltitude}
Khawaja W, Guvenc I, Matolak D~W,  et~al.
\newblock A survey of air-to-ground propagation channel modeling for unmanned
  aerial vehicles.
\newblock IEEE Commun Surv Tutorials, 2019, 21: 2361--2391

\bibitem{ref_CKM_Localization}
Long Y, Zeng Y, Xu X,  et~al.
\newblock Environment-aware wireless localization enabled by channel knowledge
  map.
\newblock In: Proceedings of 2022 IEEE Global Communications Conference
  (GLOBECOM), Rio de Janeiro, Brazil: IEEE, 2022.
\newblock 5354--5359

\bibitem{ref_GeRaF}
Lu J, Shanbhag H,  Al~Hassanieh H.
\newblock {GeRaF}: Neural geometry reconstruction from radio frequency signals.
\newblock In: Belgrave D, Zhang C, Montoya L~N, et~al., eds. Advances in Neural Information Processing Systems 38, San Diego, CA, USA and Mexico City, Mexico: Neural Information Processing Systems Foundation, 2025.
\newblock 104499--104529

\bibitem{ref_NeRF2}
Zhao X, An Z, Pan Q,  et~al.
\newblock {NeRF2}: Neural radio-frequency radiance fields.
\newblock In: Proceedings of the 29th Annual International Conference on Mobile
  Computing and Networking (MobiCom), Madrid, Spain: ACM, 2023.
\newblock 27:1--27:15

\bibitem{ref_URFGS}
Wen C, Tong J, Lin Z,  et~al.
\newblock Bridging visual and wireless sensing via a unified radiation field
  for {3D} radio map construction.
\newblock npj Wirel Technol, 2026, 2: 59

\bibitem{ref_GRaF}
Yang K, Chen Y,  Du W.
\newblock Generalizable radio-frequency radiance fields for spatial spectrum
  synthesis.
\newblock In: Proceedings of the IEEE/CVF Conference on Computer Vision and
  Pattern Recognition, Denver, CO, USA: IEEE, 2026.
\newblock 12533--12543

\bibitem{ref_RF3DGS}
Zhang L, Sun H, Berweger S,  et~al.
\newblock {RF-3DGS}: Wireless channel modeling with radio radiance field and
  {3D} {Gaussian} splatting.
\newblock IEEE Trans Wireless Commun, 2026, 25: 10419--10433

\bibitem{ref_blender}
{Blender Foundation}.
\newblock Blender. {Version} 4.5.
\newblock Amsterdam: Blender Foundation, 2025

\bibitem{ref_DrJIT}
Jakob W, Speierer S, Roussel N,  et~al.
\newblock {Dr.Jit}: A just-in-time compiler for differentiable rendering.
\newblock ACM Trans Graph, 2022, 41: 124:1--124:19

\bibitem{ref_Mitsuba3}
Jakob W, Speierer S, Roussel N,  et~al.
\newblock Mitsuba 3 renderer.
\newblock Computer software. Lausanne: {EPFL}, 2022

\bibitem{ref_TensorFlow}
Abadi M, Barham P, Chen J,  et~al.
\newblock {TensorFlow}: A system for large-scale machine learning.
\newblock In: Keeton K, Roscoe T, eds. Proceedings of the 12th USENIX Symposium on Operating Systems Design and Implementation (OSDI), Savannah, GA, USA: USENIX Association, 2016.
\newblock 265--283

\bibitem{ref_PyTorch}
Paszke A, Gross S, Massa F,  et~al.
\newblock {PyTorch}: An imperative style, high-performance deep learning
  library.
\newblock In: Wallach H, Larochelle H, Beygelzimer A, et~al., eds. Advances in Neural Information Processing Systems 32, Vancouver, Canada: Curran Associates, Inc., 2019.
\newblock 8024--8035

\bibitem{ref_sionna}
Hoydis J, Cammerer S, A{\"i}t~Aoudia F,  et~al.
\newblock {Sionna}: An open-source library for next-generation physical layer
  research.
\newblock 2022. ArXiv:2203.11854

\bibitem{ref_OptiX}
Parker S~G, Bigler J, Dietrich A,  et~al.
\newblock {OptiX}: A general purpose ray tracing engine.
\newblock ACM Trans Graph, 2010, 29: 66:1--66:13

\bibitem{ref_WirelessInSite}
{Remcom}.
\newblock {Wireless InSite} {3D} wireless prediction software. {Version} 4.0.
\newblock State College: Remcom, 2025

\bibitem{ref_NeRF}
Mildenhall B, Srinivasan P~P, Tancik M,  et~al.
\newblock {NeRF}: Representing scenes as neural radiance fields for view
  synthesis.
\newblock In: Vedaldi A, Bischof H, Brox T, et~al., eds. Computer Vision -- ECCV 2020, Cham: Springer International Publishing, 2020.
\newblock 405--421

\bibitem{ref_pixelNeRF}
Yu A, Ye V, Tancik M,  et~al.
\newblock {pixelNeRF}: Neural radiance fields from one or few images.
\newblock In: Proceedings of the IEEE/CVF Conference on Computer Vision and
  Pattern Recognition, Virtual: IEEE, 2021.
\newblock 4578--4587

\bibitem{ref_3DGS}
Kerbl B, Kopanas G, Leimk{\"u}hler T,  et~al.
\newblock {3D} {Gaussian} splatting for real-time radiance field rendering.
\newblock ACM Trans Graph, 2023, 42: 139:1--139:14

\bibitem{ref_pixelSplat}
Charatan D, Li S~L, Tagliasacchi A,  et~al.
\newblock {pixelSplat}: {3D} {Gaussian} splats from image pairs for scalable
  generalizable {3D} reconstruction.
\newblock In: Proceedings of the IEEE/CVF Conference on Computer Vision and
  Pattern Recognition, Seattle, WA, USA: IEEE, 2024.
\newblock 19457--19467

\bibitem{ref_polycam}
{Polycam Inc.}
\newblock Polycam {3D} scanner and modeling. {Version} 7.0.0.
\newblock San Francisco: Polycam Inc., 2026

\bibitem{ref_24_TIM_LAE_FreqBand}
Mao K, Zhu Q, Wang C~X,  et~al.
\newblock A survey on channel sounding technologies and measurements for
  {UAV}-assisted communications.
\newblock IEEE Trans Instrum Meas, 2024, 73: 8004624

\bibitem{ref_LeCun_Nature2015}
LeCun Y, Bengio Y,  Hinton G.
\newblock Deep learning.
\newblock Nature, 2015, 521: 436--444

\bibitem{ref_Krizhevsky_NeurIPS2012}
Krizhevsky A, Sutskever I,  Hinton G~E.
\newblock {ImageNet} classification with deep convolutional neural networks.
\newblock In: Bartlett P, Pereira F~C~N, Burges C~J~C, et~al., eds. Advances in Neural Information Processing Systems 25, Lake Tahoe, NV, USA: Curran Associates, Inc., 2012.
\newblock 1097--1105

\bibitem{ref_LZR_JSAC}
Li Z, Gao Z, Ning B,  et~al.
\newblock Radiation pattern reconfigurable {FAS}-empowered
  interference-resilient {UAV} communication.
\newblock IEEE J Sel Areas Commun, 2026, 44: 1110--1127

\bibitem{ref_3gpp_23256}
{3GPP}.
\newblock Support of uncrewed aerial systems ({UAS}) connectivity,
  identification and tracking; stage 2.
\newblock {3GPP TS 23.256}, Version 18.4.0, Release 18, April 2025

\bibitem{ref_icao_utm}
{International Civil Aviation Organization}.
\newblock Unmanned aircraft systems traffic management ({UTM}): A common
  framework with core principles for global harmonization.
\newblock 4th ed. Montreal: International Civil Aviation Organization, 2023

\bibitem{ref_caac_standards}
{State Administration for Market Regulation and Standardization Administration
  of China}.
\newblock Registration and activation requirements for civil unmanned aircraft.
\newblock {GB 46761-2025}, National standard (in Chinese), 2025.
\newblock Issued 2025-10-31

\bibitem{ref_caac_operational_id}
{State Administration for Market Regulation and Standardization Administration
  of China}.
\newblock Specification for civil unmanned aircraft system operational
  identification.
\newblock {GB 46750-2025}, National standard (in Chinese), 2025.
\newblock Issued 2025-10-31

\bibitem{ref_SCIS_Cui_AI6G}
Cui Q, You X, Wei N,  et~al.
\newblock Overview of {AI} and communication for {6G} network: Fundamentals,
  challenges, and future research opportunities.
\newblock Sci China Inf Sci, 2025, 68: 171301

\bibitem{ref_zyf}
Zhang Y, Gao Z, Zhao J,  et~al.
\newblock {AI} empowered channel semantic acquisition for {6G} integrated
  sensing and communication networks.
\newblock IEEE Network, 2024, 38: 45--53

\bibitem{ref_reviewer_1}
Lyu Z, Gao Y, Chen J,  et~al.
\newblock Empowering intelligent low-altitude economy with large {AI} model
  deployment.
\newblock IEEE Wireless Commun, 2026, 33: 64--72

\bibitem{ref_reviewer_2}
Yang N, Fan M, Wang W,  et~al.
\newblock Decision-making large language model for wireless communication: A
  comprehensive survey on key techniques.
\newblock IEEE Commun Surv Tutorials, 2026, 28: 3055--3088

\bibitem{ref_RFGenesis}
Chen X,  Zhang X.
\newblock {RF Genesis}: Zero-shot generalization of {mmWave} sensing through
  simulation-based data synthesis and generative diffusion models.
\newblock In: Eskicioglu M~R, Huang P, Patwari N, eds. Proceedings of the 21st ACM Conference on Embedded Networked Sensor Systems (SenSys), Istanbul, Turkiye: ACM, 2023.
\newblock 28--42

\bibitem{ref_reviewer_3}
Yang N, Chen S, Zhang H,  et~al.
\newblock Beyond the edge: An advanced exploration of reinforcement learning
  for mobile edge computing, its applications, and future research
  trajectories.
\newblock IEEE Commun Surv Tutorials, 2025, 27: 546--594

\end{thebibliography}
\else

\fi
\endgroup

\end{document}